\pdfoutput=1
\documentclass[longauth]{aa} %

\usepackage{graphicx}
\graphicspath{{img/}} %
\usepackage{txfonts}
\usepackage[colorlinks=true,
 citecolor=teal,
 linkcolor=orange,
 urlcolor=blue]{hyperref}
\usepackage{xspace}
\usepackage{xcolor}
\usepackage{amsmath}
\usepackage{booktabs}
\usepackage{longtable}
\usepackage{pdflscape}
\usepackage{float}
\usepackage{placeins} %
\usepackage{capt-of} %

\newcommand{\bloem}{BLOeM\xspace}
\newcommand{\kms}{\,km\,s$^{-1}$\xspace}

\newcommand{\Msun}{$\,M_\odot$\xspace}

\newcommand{\Zsun}{$\,Z_\odot$\xspace}

\begin{document}

 \title{Binarity at LOw Metallicity (BLOeM):\thanks{Based on observations collected at the European Southern Observatory under ESO programme ID 112.25R7.}}
 
 \subtitle{Double-lined early B-type spectroscopic binaries in the SMC}

 \author{T.\ Sayada\inst{1}
 \and T.\ Shenar\inst{1}
 \and R.\ Ovadia\inst{1}
 \and Z.\ Z.\ Katabi\inst{1}
 \and J.\ Bodensteiner\inst{7}
 \and N.\ Britavskiy\inst{2}
 \and N.\ Langer\inst{3}
 \and L.\ Mahy\inst{2}
 \and P.\ Marchant\inst{25}
 \and H.\ Sana\inst{4}
 \and F.\ R.\ N.\ Schneider\inst{5,6}
 \and S.\ Vilaza-Dallago\inst{7}
 \and J.\ I.\ Villase\~nor\inst{8}
 \and D.\ M.\ Bowman\inst{9,4}
 \and A.\ de Burgos\inst{23}
 \and K.\ Deshmukh\inst{4}
 \and M.\ Fabry\inst{22}
 \and Y.\ G\"otberg\inst{24}
 \and M.\ Gull\inst{12,13}
 \and G.\ Holgado\inst{10,11}
 \and R.\ G.\ Izzard\inst{14}
 \and J.\ Ma\'iz Apell\'aniz\inst{15}
 \and T.\ Mazeh\inst{1}
 \and L.\ M.\ Oskinova\inst{16}
 \and A.\ Parkosidis\inst{7}
 \and L.\ R.\ Patrick\inst{20}
 \and D.\ Pauli\inst{4}
 \and D.\ F.\ Rocha\inst{21}
 \and A.\ Schootemeijer\inst{3}
 \and C.\ Sch\"urmann\inst{7}
 \and K.\ Sen\inst{17}
 \and S.\ Shahaf\inst{8}
 \and M.\ Stoop\inst{7}
 \and J.\ Th.\ van Loon\inst{18}
 \and X.-T.\ Xu\inst{19}
 }

 \institute{The School of Physics and Astronomy, Tel Aviv University, Tel Aviv 6997801, Israel\\
 \email{tomsayada@mail.tau.ac.il}
 \and Royal Observatory of Belgium, Avenue Circulaire/Ringlaan 3, 1180 Brussels, Belgium
 \and Argelander-Institut f\"ur Astronomie, Universit\"at Bonn, Auf dem H\"ugel 71, 53121 Bonn, Germany
 \and Institute of Astronomy, KU Leuven, Celestijnenlaan 200D, 3001 Leuven, Belgium
 \and Heidelberger Institut f\"ur Theoretische Studien, Schloss-Wolfsbrunnenweg 35, 69118 Heidelberg, Germany
 \and Zentrum f\"ur Astronomie der Universit\"at Heidelberg, Astronomisches Rechen-Institut, M\"onchhofstr.\ 12--14, 69120 Heidelberg, Germany
 \and Anton Pannekoek Institute for Astronomy, University of Amsterdam, Science Park 904, 1098 XH Amsterdam, The Netherlands
 \and Max-Planck-Institut f\"ur Astronomie, K\"onigstuhl 17, 69117 Heidelberg, Germany
 \and School of Mathematics, Statistics and Physics, Newcastle University, Newcastle upon Tyne, NE1 7RU, UK
 \and Instituto de Astrof\'isica de Canarias, C. V\'ia L\'actea, s/n, 38205 La Laguna, Santa Cruz de Tenerife, Spain
 \and Universidad de La Laguna, Dpto.\ Astrof\'isica, Av.\ Astrof\'isico Francisco S\'anchez, 38206 La Laguna, Santa Cruz de Tenerife, Spain
 \and The Observatories of the Carnegie Institution for Science, 813 Santa Barbara Street, Pasadena, CA 91101, USA
 \and Department of Astronomy, California Institute of Technology, Pasadena, CA 91125, USA
 \and Department of Physics, University of Surrey, Guildford GU2 7XH, UK
 \and Centro de Astrobiolog\'ia (CSIC-INTA), campus ESAC, camino bajo del castillo s/n, 28692 Villanueva de la Ca\~nada, Spain
 \and Institut f\"ur Physik und Astronomie, Universit\"at Potsdam, Karl-Liebknecht-Str.\ 24/25, 14476 Potsdam, Germany
 \and Steward Observatory and Department of Astronomy, University of Arizona, 933 North Cherry Avenue, Tucson, AZ 85721, USA
 \and Lennard-Jones Laboratories, Keele University, ST5 5BG, UK
 \and
 Tsung-Dao Lee Institute, Shanghai Jiao-Tong University, 1 Lisuo Road, Shanghai 201210, People's Republic of China
 \and
 Centro de Astrobiolog\'ia (CAB), CSIC-INTA, Carretera de Ajalvir km 4, 28850 Torrej\'on de Ardoz, Madrid, Spain
 \and
 Laborat\'orio Nacional de Astrof\'isica, Rua Estados Unidos 154, 37504-364, Itajub\'a, MG, Brazil
 \and
 Villanova University, 800 E.\ Lancaster Ave., Villanova, PA 19085, USA
 \and
 European Southern Observatory, Alonso de C\'ordova 3107, Vitacura, Santiago, Chile
 \and
 Institute of Science and Technology Austria (ISTA), Am Campus 1, 3400 Klosterneuburg, Austria
 \and
 Department of Physics and Astronomy, Universiteit Gent, Proeftuinstraat 86 N3, B-9000 Gent, Belgium
 }

 \date{Received September 1, 2026; accepted --}

\abstract {Massive stars are thought to be dominant drivers of feedback in the metal-poor galaxies of the high-redshift Universe. The majority of massive stars are expected to interact with a companion prior to core collapse, yet their orbital properties remain far less constrained than at Milky Way metallicity. Double-lined spectroscopic binaries (SB2s) are particularly valuable, as they provide direct mass ratios and minimum component masses in addition to orbital parameters.}
{We aim to derive orbital solutions for the 74 early B-type SB2s (primary initial mass $8 \lesssim M_{\rm ini}/M_\odot \lesssim 15$) in the Small Magellanic Cloud (SMC, metallicity $Z \approx 0.2$\Zsun). This SB2 sample was identified among 304 early B-type dwarfs and giants observed as part of the Binarity at LOw Metallicity (BLOeM) survey, which targeted 929 massive stars in the SMC in total.}
{We analysed 25\,--\,28 epochs of VLT/FLAMES spectroscopy per target, measuring radial velocities through multi-Voigt fitting and deriving Keplerian orbital solutions.}
{We obtained orbital solutions for 67 of the 74 SB2s. Periods, eccentricities, and mass ratios ($q = M_2/M_1 \leq 1$) span $0.69 \lesssim P\,[{\rm d}] \lesssim 271.5$, $0 \leq e \lesssim 0.63$, and $0.14 \lesssim q \lesssim 1$.
Orbits are strongly skewed to short periods (median $\tilde{P} = 2.7\,$d), while mass ratios are skewed towards unity (median $\tilde{q} = 0.73$), reflecting both the intrinsic distributions and SB2 selection effects. Nine systems have mass ratios $q < 0.4$, below the nominal SB2 detection threshold for unevolved binaries at the median S/N of our data. Five of these are promising post-mass-transfer candidates. We find an indication of an excess of near-twin systems ($q > 0.95$, $12\%$). Eleven of the 67 solved systems ($16\%$) show evidence of higher-order multiplicity: nine triples and two probable 2+2 quadruples. Roughly two-thirds of the orbits are consistent with circularity ($e=0$), and the $P$--$e$ diagram suggests a tidal circularisation boundary at $P \approx 2$\,d. Rotational velocities are consistent with synchronisation below the $3$--$5$\,d transition, and at longer periods, both components typically rotate faster than synchronously, but with moderate projected rotational velocities, $\varv \sin i \approx 40$--$100$\kms.}
{This study presents the largest homogeneous set of orbital solutions for massive SB2s at sub-solar metallicity. We find no clear evidence that the orbital-parameter or mass-ratio distributions depend on stellar mass or metallicity for $8 \lesssim M/M_\odot \lesssim 30$ and $0.2 \lesssim Z/Z_\odot \lesssim 1$, apart from the short-period cut-off, which shifts to longer periods for the larger, more massive stars.}
 

 \titlerunning{\bloem: SB2 early B-type binaries in the SMC}
 \authorrunning{Sayada et al.}

 \maketitle
\section{Introduction}
\label{sec:intro}

Massive stars ($M_{\rm ini} \gtrsim 8$\Msun) play a central role in the chemical and dynamical evolution of galaxies through their feedback via ionising radiation, stellar winds, and supernova explosions \citep[e.g.][]{Maeder2000, Woosley2002, Langer2012}. Spectroscopic surveys in the Milky Way (MW) and the Large and Small Magellanic Clouds (LMC, SMC) have established that the majority of massive stars will interact with companion stars prior to core collapse 
(e.g.\ \citealt{Sana2012Science, Sana2013, Sana2014, Kobulnicky2014, Moe2017, Sana2025bloem, Villasenor2025}).
These interactions (mass transfer, common envelope evolution, and stellar mergers) fundamentally shape the evolutionary pathways of massive stars, producing a diverse array of outcomes including stripped-envelope supernovae, X-ray binaries, and gravitational wave sources \citep[e.g.][]{Langer2012, Marchant2024, Schneider2025mergers}.

Metallicity is a key factor shaping the evolution of massive stars. The radiatively driven winds of hot stars weaken with decreasing metallicity \citep{Vink2001}, altering evolutionary pathways and end products. Metal-poor massive stars serve as proxies for stellar populations in the early Universe, where they shape the ionising radiation output of young galaxies \citep{Eldridge2022}, and produce stripped-envelope stars that may have contributed significantly to cosmic reionisation \citep{Gotberg2020}.
Understanding how binary properties vary with metallicity is essential in this context. In solar-type stars, a strong anti-correlation between close-binary ($\log (P/\mathrm{d}) \lesssim 4$) fraction and metallicity has been established \citep{Moe2019}. In early-type stars, photometric surveys of eclipsing binaries in the MW, LMC, and SMC found no significant differences in the period distributions for $2 < P < 20$\,d \citep{Moe2013}. However, it remains unclear whether, and how, the orbital properties and multiplicity statistics of massive stars depend on metallicity in the period domain in which interactions occur ($P \lesssim 5$--$10$\,yr).

Spectroscopic monitoring of single- and double-lined spectroscopic binaries (SB1, SB2) enables direct measurement of the multiplicity statistics and orbital-parameter distributions.
In this context, SB2s are of particular value because both stellar components contribute significantly to the observed spectrum, unlike for SB1s. This allows direct measurement of the radial velocities (RVs) of both stars at each observed epoch. 
Throughout, the primary is the more massive component, with mass $M_1$ and RV semi-amplitude $K_1$ ($M_2$ and $K_2$ for the secondary). 
The mass ratio $q = M_2/M_1$, defined such that $0 < q \leq 1$, is given by the negative slope of $\mathrm{RV}_1$ versus $\mathrm{RV}_2$, or equivalently by the ratio of the RV semi-amplitudes, $q = K_1/K_2$. 
Combined with the orbital parameters, SB2s additionally provide the minimum masses of both components, $M \sin^3 i$ (where $i$ is the orbital inclination). Importantly, these measurements
do not rely on evolutionary tracks or atmospheric modelling. 
If the inclination is independently derived, e.g.\ via eclipses or interferometry, model-independent dynamical masses become accessible \citep[e.g.][]{Mahy2020, Fabry2021, Klement2025, Holgado2025, SanaVrancken2025}. These are key benchmarks to constrain stellar structure and evolution models at any metallicity.

Multiplicity properties of massive stars are increasingly well constrained in the MW and LMC for both O-stars \citep[e.g.][]{Sana2012Science, Sana2013, Sota2014, Kobulnicky2014, Almeida2017, MaizApellaniz2019, Barba2026} and B-stars \citep[e.g.][]{Dunstall2015, Villasenor2021, Banyard2022, Banyard2023, Nardini2025, deBurgos2025}, which constitute the bulk of core-collapse supernova progenitors \citep{Smartt2009}. However, at metallicities below that of the LMC ($Z \approx 0.5$\,\Zsun), comparable orbital solutions for massive binaries remain scarce. 
With a metallicity of $Z \approx 0.2$\Zsun \citep{Russell1992}, the SMC 
provides an excellent laboratory for studying massive binaries in a metal-poor environment, while its proximity ($d \approx 62$\,kpc; \citealt{Graczyk2020}) permits high-quality spectroscopy. 

The Binarity at LOw Metallicity (\bloem) survey \citep{Shenar2024} is a large spectroscopic monitoring campaign with the Fibre Large Array Multi Element Spectrograph (FLAMES) of the Very Large Telescope (VLT). It obtained 25\,--\,28 epochs, spanning approximately two years, for 929 massive stars in the SMC. The first multiplicity results from \bloem, relying on nine epochs covering ${\sim}2$ months, revealed an intrinsic O-star binary fraction in the SMC consistent with MW and LMC values ($\approx 70\%$, \citealt{Sana2025bloem}). The early B-type dwarfs and giants, in contrast, show a higher intrinsic binary fraction of $\approx 80\%$ \citep{Villasenor2025}, exceeding the fractions reported for the LMC and MW B-type samples of \citet{Dunstall2015} and \citet{Banyard2022}, although the MW sample spans a wider spectral range (B0\,--\,B9). Notably, a recent analysis of four young MW clusters finds a comparably high intrinsic fraction ($79^{+19}_{-16}\%$, \citealt{Nardini2025}). 
Together with accompanying 9-epoch multiplicity analyses of Oe/Be stars \citep{Bodensteiner2025}, early B-type supergiants \citep{Britavskiy2025}, and BAF-type supergiants \citep{Patrick2025}, these results provide first constraints on the multiplicity of the massive-star population in the SMC 
\citep[see][for an overview]{Shenar2026}.
While these 9-epoch \bloem analyses have characterised binary fractions, they do not provide Keplerian orbital solutions, which rely on the complete 25-epoch dataset.

\begin{figure}
 \centering
 \includegraphics[width=\columnwidth]{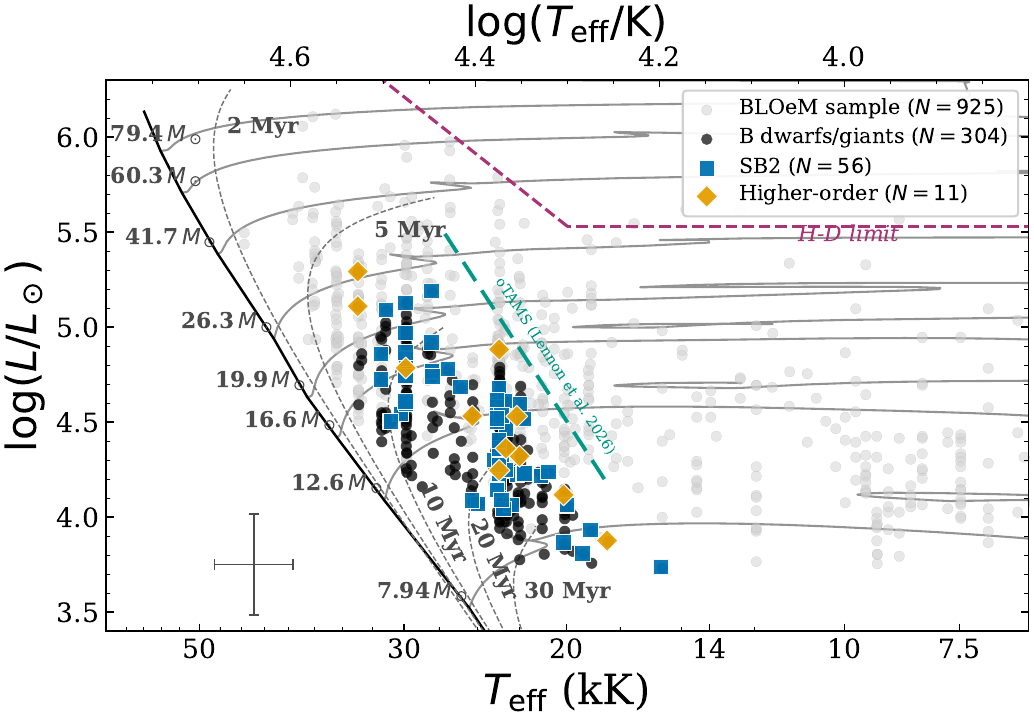}
 \caption{HRD showing the full BLOeM sample (light grey) with the early B-type sample highlighted in black. The 67 SB2s for which orbital solutions were obtained here are shown as filled blue squares, except the eleven showing evidence of higher-order multiplicity (Sect.~\ref{subsec:higher_order}), which are marked as filled orange diamonds. 
 In the densest part of the band, many unmarked B-type stars lie beneath the SB2 markers, so sample fractions follow from the quoted counts rather than the visual density.
 Evolutionary tracks from the extended grid of \citet{Schootemeijer2019}, with mass-dependent overshooting \citep[Appendix B of][]{Hastings2021}, are labelled by initial mass, and dashed curves show isochrones at 2, 5, 10, 20, and 30\,Myr. 
 The Humphreys--Davidson limit \citep{HumphreysDavidson1979, Davies2018} and 
 the notional observational terminal-age main sequence (oTAMS) proposed by \citet[their Sect.~4.2]{Lennon2026} are marked by the purple and teal dashed lines, respectively. 
 Atmospheric parameters, available for 925/929 targets, are adopted from \citet{Bestenlehner2025} and \citet{Patrick2025}, or otherwise from \citet{Shenar2024}, with the grey cross showing their median formal uncertainties. SB2 parameters were derived treating the stars as single, so their luminosities are overestimated (Sect.~\ref{sec:sample}).
 }
 \label{fig:hrd_context}
\end{figure}

In this work, we focus on the SB2 sample among early B-type dwarfs and giants
 identified within the \bloem survey (Fig.~\ref{fig:hrd_context}).
The bulk of this sample is expected to reside on the main sequence and to represent the conditions in binary evolution prior to mass transfer. Position within the main-sequence band does not by itself exclude post-interaction systems, and a few likely post-mass-transfer binaries are indeed identified within the sample (Sect.~\ref{subsubsec:PMT}).
By exploiting the full 25-epoch \bloem dataset, we aim to derive complete orbital solutions for the SB2 sample. While the SB2 population suffers from biases inherent to the unmeasured flux ratios of the two component stars (Sects.~\ref{subsec:sb2_sample} and~\ref{subsec:q_discussion}), it is unique in providing direct measurements of mass ratios and minimum masses, which serve as empirical inputs for population-synthesis predictions \citep[e.g.][]{Wang2022, Xu2025, Schuermann2025}. The analysis of the SB1 population will be the subject of a subsequent study.

This paper is organised as follows. Section~\ref{sec:sample} describes the sample and the identification of SB2 systems. Section~\ref{sec:data} presents the observations and data reduction. Section~\ref{sec:methods} details the methods for RV measurement and orbital fitting. Section~\ref{sec:results} presents the orbital solutions and derived parameters, and Sect.~\ref{sec:discussion} discusses their implications. We summarise the results and draw conclusions in Sect.~\ref{sec:conclusions}.

\section{Sample selection}\label{sec:sample}

Our sample of 74 B-type SB2s (Table~\ref{tab:sb2_list})
is drawn from the full BLOeM catalogue of 929 massive stars, described in detail in \citet{Shenar2024}. 
In total, 309 were classified as early B-type dwarfs and giants (B0--B3, V--III). 
Be stars, that is, rapidly rotating B-type stars with Balmer-line emission that are thought to be largely products of binary interaction \citep[e.g.][]{Bodensteiner2020Be, RiviniusKlement2024}, are not part of this sample. Their multiplicity is analysed by \citet{Bodensteiner2025}. 
After the initial sample definition of \citet{Shenar2024}, supplementary FLAMES data covering H$\alpha$ (programme ID: 115.28A9, PI: Mahy) were used to refine luminosity classes and to identify and remove further Be stars, leaving a final sample of 304 early B-type dwarfs and giants (Crowther et al., in prep.).
Our SB2 sample represents relatively unevolved, core-hydrogen-burning main-sequence stars with $8 \lesssim M_{\rm ini}/M_\odot \lesssim 15$. 

Among these 304 stars, SB2s were identified by detecting significant line-profile variability across all available epochs (Katabi et al., in prep.). This was done by comparing each epoch's spectrum to a co-added template using a reduced $\chi^2$ ($\chi^2_{\rm red}$ hereafter) statistic computed over diagnostic absorption lines (Table~\ref{tab:lines}). The co-added template uses the highest signal-to-noise ratio (S/N) epoch as reference, with all remaining epochs shifted to its rest frame via cross-correlation and co-added.
While SB1s closely match the co-added spectrum across all epochs (after cross-correlation to the co-add rest frame), SB2s are expected to exhibit significant deviations due to the variable Doppler shifts of both stellar components. Systems were classified as SB2 if at least three of five diagnostic lines exceeded a $\chi^2_{\rm red}$ threshold derived from the $\chi^2$ distribution at the 95\% significance level, with $(N_{\rm ep}-1)(N_\lambda-1)$ degrees of freedom for $N_{\rm ep}$ epochs and $N_\lambda$ pixels per line. Our default line set consists of the three \ion{He}{i} lines $\lambda\lambda$4026, 4388, and 4471, together with H$\gamma$ and H$\delta$. In systems flagged as nebular-contaminated, the Balmer lines were replaced with the \ion{He}{i} lines $\lambda\lambda$4121, 4144.
By following this procedure, we identified 74 B-type SB2s (hereafter the SB2 sample), which are analysed in the present study.
Of these, 59 had already been flagged as SB2 or triple-lined (SB3) systems in the 9-epoch BLOeM multiplicity analysis of \citet{Villasenor2025}. 
The remaining 15 are newly classified as SB2 in this work. 
Conversely, three systems flagged as SB2 in the 9-epoch analysis (BLOeM~5-110, 6-094, and 8-047) are not classified as SB2 here, and will be analysed in the subsequent SB1 study.

The positions of our targets along with the full BLOeM sample on the Hertzsprung--Russell diagram (HRD) are shown in 
 Fig.~\ref{fig:hrd_context}. 
 The SB2 sample spans the main-sequence band, with effective temperatures $T_{\rm eff} \approx 16$--$35$\,kK and luminosities $\log L/L_\odot \approx 3.7$--$5.4$.
 We note that each SB2 point represents the composite light of two stars, treated as a single source in the atmospheric analysis of \citet{Bestenlehner2025}. Each position is therefore only a crude approximation to that of the primary, with the luminosity typically overestimated by up to $\approx 0.3\,$dex (the equal-brightness limit, $\log_{10} 2$), with a more modest impact on $T_{\rm eff}$.
 Atmospheric analyses of the individual components are deferred to subsequent work.

\section{Observations}\label{sec:data}

Our observations and their reduction are described in detail by \citet{Shenar2024}. The spectra were obtained with the FLAMES/GIRAFFE multi-object spectrograph \citep{Pasquini2002} mounted on the VLT at ESO's Paranal Observatory, as part of the BLOeM Large Programme (ID~112.25R7; PIs: Shenar, Bodensteiner). The LR02 grating provides spectral coverage from 3960 to 4570\,\AA\ and a spectral resolving power of $R \simeq 6200$, achieving a median S/N per pixel per epoch of ${\sim}\,54$ for the SB2 sample (range ${\sim}\,30$--$100$, see Fig.~\ref{fig:flux_ratio}a).
The survey targets were distributed across eight FLAMES pointings covering the massive-star population of the SMC. Target names encode the field number and the fibre number, the latter assigned in order of ascending right ascension within each field (e.g.\ BLOeM~1-055 denotes fibre~55 of field~1). The observations analysed here comprise 25 to 28 epochs per field obtained between October~2023 and January~2026 ($\sim$27-month baseline), providing sensitivity to orbital periods from below one day up to roughly the length of the baseline (${\sim}2$\,yr). The cadence is irregular: within an observing season, consecutive epochs of a field are separated by ${\sim}\,1$--$40$\,d (median ${\sim}\,5$\,d), and the epochs are grouped into three observing seasons separated by gaps of ${\sim}\,190$--$270$\,d, with an additional ${\sim}\,3$-month gap within the final season for most fields.

\section{Methods}
\label{sec:methods}

This section describes the path from the observed spectra to orbital solutions. We first extracted per-epoch RVs via multi-component Voigt-profile fitting (Sect.~\ref{subsec:rv_extraction}), then searched for periods and fitted Keplerian orbits (Sect.~\ref{subsec:orbital}), and finally searched for and characterised higher-order multiplicity (Sect.~\ref{subsec:tertiary}).

\subsection{Radial velocity measurements}
\label{subsec:rv_extraction}

\begin{figure}
 \centering
 \includegraphics[width=\columnwidth]{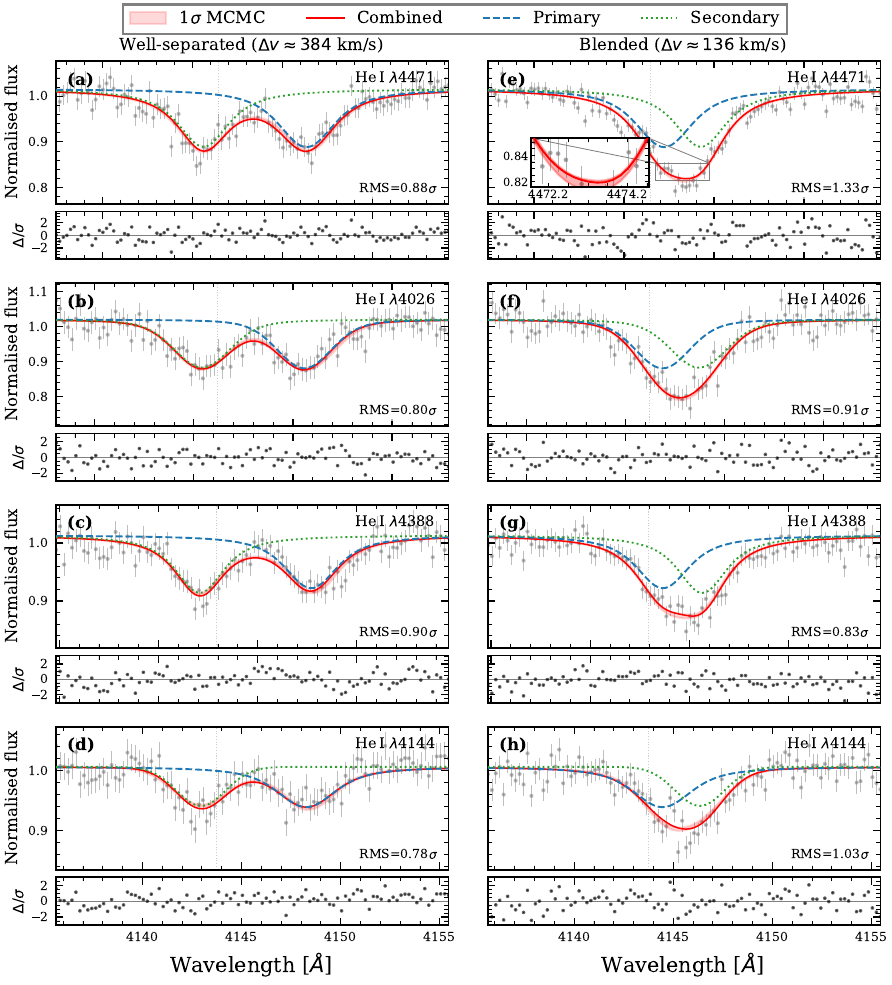}
 \caption{Double-Voigt spectral decomposition of the SB2 system BLOeM~8-110. Four \ion{He}{i} diagnostic lines (rows) are shown at two epochs with different velocity separations (columns). \emph{Left column [panels (a)--(d)]:} well-separated epoch ($\Delta{\rm RV} \approx 384$\kms). The primary (blue dashed) and secondary (green dotted) Voigt profiles are clearly resolved, and the combined model (red solid) closely follows the observed spectrum (grey points with $1\sigma$ error bars). \emph{Right column [panels (e)--(h)]:} heavily blended epoch ($\Delta{\rm RV} \approx 136$\kms). The shaded red bands show the $1\sigma$ confidence envelope on the combined model, propagated from the sampled parameter covariance of the global line fit (Sect.~\ref{subsec:rv_extraction}). The panels below each spectrum show the fit residuals in units of the measurement uncertainty.}
 \label{fig:rv_extraction}
\end{figure}

For each SB2 system, we measured RVs of both stellar components by fitting double-Voigt profiles to the absorption lines in each epoch's spectrum (see Fig.\,\ref{fig:rv_extraction} for an example). Our spectral model consists of a sum of two Voigt profiles per diagnostic line, where the Voigt function $V(\lambda; \lambda_c, \sigma, \gamma)$ is the convolution of a Gaussian (characterised by width $\sigma$, combining thermal, rotational, and micro/macroturbulent broadening) and a Lorentzian profile (pressure broadening, characterised by damping parameter $\gamma$, e.g.\ \citealp{Gray2005}). We note that neither rotational nor macroturbulent broadening is strictly Gaussian, but the Voigt approximation is adequate at the moderate resolving power of our data ($R \simeq 6200$) and across the projected rotational velocities found in the SB2 sample (see Appendix~\ref{append:vsini} caveats). We adopted the Voigt profile in preference to a pure Gaussian because the helium diagnostic lines in B-type spectra carry a non-negligible Lorentzian wing contribution from pressure (Stark) broadening that a Gaussian alone does not reproduce, most prominently in the Stark-allowed forbidden components on the blue wings of \ion{He}{i}~$\lambda\lambda 4026, 4471$. 
We confirmed this choice with dedicated simulations on synthetic SB2 spectra generated from realistic model atmospheres (Appendix~\ref{append:method_figures}, Fig.~\ref{fig:append_voigt_gauss}), 
finding that Voigt fitting recovered the input mass ratio to within $1.2\%$,
whereas Gaussian fitting was biased low by ${\approx}20\%$.

For a given line with rest wavelength $\lambda_0$, the model is
\begin{equation}
 F(\lambda) = C + a_1 V(\lambda; \lambda_1, \sigma_1, \gamma_1) + a_2 V(\lambda; \lambda_2, \sigma_2, \gamma_2),
\end{equation}
where $C \equiv 1$ (our spectra are continuum-normalised prior to fitting), $a_1$ and $a_2$ are the negative equivalent widths of the two components' absorption lines, and the Doppler-shifted line centres are $\lambda_{1,2} = \lambda_0 (1 + \varv_{1,2}/c)$ for RVs $\varv_1$ and $\varv_2$.

We performed a global fit across all selected diagnostic lines and all epochs simultaneously. The RVs $(\varv_1, \varv_2)$ are epoch-specific free parameters shared across all lines within a given epoch, while the line-profile parameters $(a, \sigma, \gamma)$ of each diagnostic line are fitted globally across all epochs. This approach leverages the full dataset to constrain the intrinsic line shapes while allowing the Doppler shifts to vary independently at each observational epoch, improving the RV precision compared to fitting individual lines separately \citep{Sana2013, Almeida2017}. As in \citet{Villasenor2025},
the primary diagnostic set (Table~\ref{tab:lines}) consists of four \ion{He}{i} absorption lines: He\,{\sc i}\,$\lambda \lambda 4026, 4144, 4388$, and $4471$.
These lines are the strongest photospheric features in the observed wavelength range that are largely free of nebular emission contamination and metallic blending at $R \simeq 6200$. 
For systems where these lines alone did not yield RVs usable for the orbital fit, e.g.\ faint or very broad-lined secondaries, additional lines were included in the global fit, most commonly H$\gamma$, \ion{He}{i}\,$\lambda 4121$, and H$\delta$. Absorption by the surrounding nebular gas is negligible in all of these lines. Because the line models are anchored to rest wavelengths (Table~\ref{tab:lines}), the measured RVs are absolute rather than differential. We neglect wind-induced line-centroid shifts at the sample level \citep[e.g.][]{MaizApellaniz2026}, given the weakness of B-type winds in general and in the SMC in particular. The two systems that require separate component systemic velocities are discussed in Sect.~\ref{subsec:orbital}.
Systems showing evidence of higher-order multiplicity are treated separately in Sect.~\ref{subsec:tertiary}.

Our fitting procedure consists of three sequential stages applied to every system.
Firstly, we applied the basin-hopping global optimisation algorithm \citep{Wales1997} to explore the high-dimensional parameter space and avoid convergence to local minima. Secondly, we refined the solution using Levenberg--Marquardt least-squares minimisation \citep{Levenberg1944, Marquardt1963}, as implemented in the \texttt{lmfit} Python package \citep{lmfit}. Thirdly, we performed a two-dimensional $\chi^2_{\rm red}$ grid search over $(\varv_1, \varv_2)$ space for each epoch independently, holding all line-profile parameters fixed at their globally fitted values. The grid search proceeded in two passes: a coarse grid with $10$\kms\ steps covering $\pm 500$\kms\ around the initial solution, followed by a fine grid with $2$\kms\ steps over $\pm 20$\kms\ around the coarse minimum. The grid minimum defines the adopted per-epoch RVs, guarding against solutions trapped in secondary $\chi^2$ minima at heavily blended epochs.
For a small number of systems, the optimisation failed to converge because one component exhibited broad spectral lines that were hard to fit. In these cases, we first fitted the narrow-lined component as an SB1 to constrain its line-profile parameters, then added the broad-lined companion, whose RVs were initialised on the opposite side of the systemic velocity, keeping the parameters of the narrow-lined component fixed. All parameters were subsequently released and refined simultaneously, yielding converged solutions.

Uncertainties in the individual RV measurements were estimated from the diagonal elements of the covariance matrix returned by the Levenberg--Marquardt fit. Per system, the median formal $1\sigma$ RV uncertainty ranges from $2.1$ to $13.0$\kms, with a sample median of $5.2$\kms. For each system we additionally constructed a $1\sigma$ envelope on the combined line-fit model by sampling the full \texttt{lmfit} covariance matrix (multivariate Gaussian centred on the best-fit values). In systems where the covariance was rank-deficient (three systems: BLOeM~\mbox{5-080}, \mbox{7-060}, \mbox{8-095}), we instead obtained the envelope from an \texttt{emcee} \citep{ForemanMackey2013} Markov chain Monte Carlo (MCMC) pass on the \texttt{lmfit} parameters.

\subsection{Period search and orbital fitting}
\label{subsec:orbital}

For each SB2 system,
we fitted a Keplerian orbital model simultaneously to the RVs of both components. The model is characterised by seven parameters: the orbital period $P$, the time of periastron passage $T_0$, the eccentricity $e$, the argument of periastron $\omega$, the systemic velocity $\gamma$ (distinct from the Voigt damping parameters of Sect.~\ref{subsec:rv_extraction}), and the RV semi-amplitudes $K_1$ and $K_2$. 
We generally adopt a single systemic velocity ($\gamma_1 = \gamma_2 \equiv \gamma$). 
Two systems, BLOeM~8-079 and BLOeM~4-056, showed systematic anti-correlation between the residuals of the two components under this single-$\gamma$ default and were therefore fitted with $\gamma_1 \neq \gamma_2$, with recovered offsets $\gamma_2 - \gamma_1 \simeq -7.5$ and $+16.8$\,\kms, respectively.
The reason for these offsets is uncertain, but could originate in 
wind infilling (e.g. \citealt{MaizApellaniz2026}) or unidentified companions. Comparable offsets are reported for 4 of 31 SB2s in 30~Doradus \citep[][Sect.~3.3.2]{Almeida2017}. In both systems the $\gamma$ of the narrow-lined component is substantially better constrained, and the tabulated $\gamma$ refers to that component.

In many cases, the double-Voigt fitting procedure does not uniquely assign the measured RVs to the two components because of severe line blending and/or similar line depths and widths. To resolve this ambiguity, we first analysed the absolute RV difference, $|\Delta {\rm RV}|(t)=|{\rm RV}_1(t)-{\rm RV}_2(t)|$, which is invariant under component exchange and varies with semi-amplitude $K_1+K_2$. Since taking the absolute value doubles the dominant frequency, circular orbits produce a peak at $P/2$ in the periodograms described below. The true orbital period is recovered by including the corresponding harmonics in the candidate-period list.

We computed Lomb--Scargle \citep{Lomb1976, Scargle1982}, phase dispersion minimisation \citep[PDM;][]{Stellingwerf1978}, and phase distance correlation \citep[PDC;][]{Szekely2007, Zucker2018, Binnenfeld2024} periodogram analyses on the $|\Delta {\rm RV}|$ time series to identify candidate orbital periods. These three methods offer complementary strengths. Lomb--Scargle is optimal for sinusoidal signals and provides analytic false-alarm probabilities (FAPs). PDM makes no waveform assumption and is robust to eccentricity. PDC captures arbitrary dependence between value- and phase-distances while incorporating heterogeneous measurement uncertainties. The highest-significance peak of each periodogram, three in total, seeded a candidate list that also included their harmonics and sub-harmonics ($2P$, $P/2$, $3P$, $P/3$). Each candidate then served as the starting period of a trial Keplerian fit to the $|\Delta {\rm RV}|$ curve, and the candidate yielding the lowest $\chi^2_{\rm red}$ was adopted as the preliminary orbit. An illustrative comparison of the three periodograms for BLOeM~8-110 is shown in Fig.~\ref{fig:append_periodograms}. 

In the second step, we identified epochs where the components were mislabelled by checking whether the measured primary RV lies on the same side of the systemic velocity as predicted by our preliminary orbital model, and iteratively reassigned the components until no further reassignments were needed (Fig.\,\ref{fig:append_gamma_crossing}). 
After reassigning the RVs, we enforced the convention $K_1 < K_2$ (i.e.\ the primary is the more massive component with the smaller velocity semi-amplitude). 
Upon final assignment, 
the model RV of each component is given by
\begin{equation}
 {\rm RV}_{1,2}(t) = \gamma \pm K_{1,2} \left[ \cos(\omega + \nu(t)) + e \cos\omega \right],
\end{equation}
where $\nu(t)$ is the true anomaly and $\omega$ is the argument of periastron with respect to the primary. The mass ratio follows from $q = M_2/M_1 = K_1/K_2$, where $q \leq 1$ by convention, and the minimum masses are given by
\begin{equation}
 M_{1,2} \sin^3 i = \frac{P}{2\pi G} (1-e^2)^{3/2} (K_1 + K_2)^2 K_{2,1}.
\end{equation}

\begin{figure}
 \centering
 \includegraphics[width=\columnwidth]{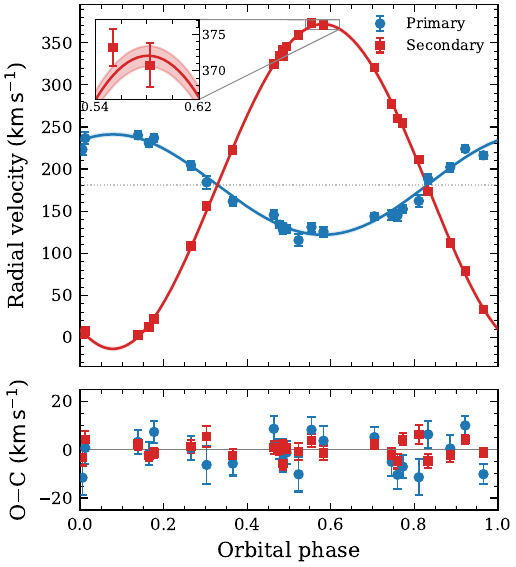}
 \caption{Example orbital solution for BLOeM~1-055 ($P = 3.034$\,d, $e \leq 0.020$, $K_1 = 59.5$\kms, $K_2 = 192.4$\kms, $q = 0.31$, $\gamma = 180.9$\kms). \emph{Top:} Phase-folded RV curves for the primary (blue circles) and secondary (red squares) with the best-fit Keplerian model. The shaded envelopes represent the $1\sigma$ confidence interval propagated from the MCMC posterior. An inset (top left) magnifies the secondary's RV peak near phase $0.55$ to make the $1\sigma$ envelope width visible. \emph{Bottom:} Residuals (O$-$C) for both components. The error bars shown are raw measurement uncertainties. The jitter term (Sect.~\ref{subsubsec:mcmc}) is not included in the plotted error bars but is accounted for in the MCMC posterior sampling.}
 \label{fig:example_orbit}
\end{figure}

We compiled a list of candidate orbital periods obtained from the $|\Delta {\rm RV}|$ fit outlined above, as well as from the ten highest peaks of each of the Lomb--Scargle, PDM, and PDC periodograms, computed separately for the RV$_1$ and RV$_2$ time series. For the three strongest peaks of each periodogram, we also included their first harmonics ($2P$) and first sub-harmonics ($P/2$).
For each candidate $P_\mathrm{cand}$, we fitted an orbital solution with differential evolution, a stochastic global-optimisation algorithm \citep{StornPrice1997}, within a $\pm 5\%$ window around $P_\mathrm{cand}$, followed by Levenberg--Marquardt refinement (\texttt{lmfit}). The best-fit solution across all candidate periods was selected as that with the lowest $\chi^2_{\rm red}$ value. As an example, Fig.~\ref{fig:example_orbit} shows the orbital solution for BLOeM~1-055.

\subsubsection{Uncertainty estimation}
\label{subsubsec:mcmc}

Uncertainties in the orbital parameters were estimated via MCMC sampling of the posterior distribution using \texttt{emcee}, the affine-invariant ensemble sampler. To account for excess scatter beyond the formal measurement uncertainties, we included a jitter term $s$ as a free parameter in the likelihood, added in quadrature to the per-epoch formal uncertainties and assumed uncorrelated between epochs. The effective variance of the $i$-th RV measurement is $\sigma_{\mathrm{eff},i}^2 = \sigma_i^2 + s^2$, where $\sigma_i$ is the formal uncertainty and $s$ is shared between both components. The excess-scatter sources and the prior and bound choices for $s$ are given in Appendix~\ref{append:mcmc_est}.

We initialised 200 walkers in a small Gaussian cloud around the \texttt{lmfit} best-fit values (widths of $10^{-5}$\,d in $P$ and $0.1$\kms in $K_{1,2}$ and $\gamma$) and ran chains for 2000 steps, discarding the first 500 as burn-in. Convergence was assessed using the integrated autocorrelation time, $\hat{\tau}$, of each parameter \citep{ForemanMackey2013}. Chains were automatically extended in batches of up to 6000 additional steps until $N_{\rm steps}/\hat{\tau} > 50$ for all parameters, ensuring that the effective sample size is sufficient for reliable posterior estimation. The autocorrelation time is re-estimated after each extension, and among these fits the slowest-converging systems required final chains of several $10^{4}$ steps per walker.

For each free parameter, the central value and asymmetric uncertainties are extracted adaptively from the marginal MCMC posterior, with the estimator chosen according to the empirical distribution shape, classified automatically (classification criteria in Appendix~\ref{append:mcmc_est}). For approximately Gaussian posteriors we report the median with the 16th and 84th percentiles.
For skewed posteriors or those concentrated against a prior boundary, the typical case being eccentricity posteriors at the $e = 0$ boundary, we report the kernel-density estimate of the mode with the 68\% highest-density interval, which captures the asymmetry naturally. 
For near-circular orbits ($e < 0.1$), the time of periastron $T_0$ and $\omega$ are strongly correlated (near-degenerate), and we adopt the joint maximum-likelihood posterior sample for both parameters so that the reported $(T_0, \omega)$ pair lies on a self-consistent point of the marginal contour.

\subsubsection{Lucy--Sweeney criterion for circular orbits}
\label{subsubsec:lucy_sweeney}

Eccentricity is non-negative by definition, so small non-zero fitted values arise even for intrinsically circular orbits. We therefore applied the Lucy--Sweeney test \citep{Lucy1971} to every solved system. Defining the point estimate as the posterior median ($p_{50}$) and the lower-sided uncertainty as $\sigma_e=p_{50}-p_{16}$, systems with $e/\sigma_e\le2.49$, the Bayesian detection threshold of \citet[their Table~A.1]{Lucy2013}, are considered consistent with circularity at the 95\% confidence level. This criterion is applied irrespective of the adaptive estimator used for the reported central value, since the threshold refers to this median-based definition of $e/\sigma_e$. The marginal posterior on $e$ underlying this test is illustrated for BLOeM~8-110 in Fig.~\ref{fig:append_circularity}. For systems consistent with circularity, we report the 95th-percentile upper limit ($e_{95}$) and adopt the corresponding circular solution ($e=0$, $\omega=\pi/2$), for which phase zero corresponds to superior conjunction.

For five systems with marginally significant eccentricities ($2.49 < e/\sigma_e \lesssim 3$; BLOeM~5-030, 6-037, 6-055, 7-023, and 8-038), we supplemented the Lucy--Sweeney test with a Bayesian model comparison using the Savage--Dickey density ratio \citep{Dickey1971, Trotta2007}. 
All five were subsequently treated as consistent with circularity and assigned $e = 0$ with $e_{95}$ upper limits. The Bayes-factor construction and the per-system $2\ln B_{01}$ values are given in Appendix~\ref{append:mcmc_est}.

\subsection{Detection and analysis of higher-order multiplicity}
\label{subsec:tertiary}

We searched for evidence of higher-order multiplicity using two complementary approaches outlined below: 
long-period modulation of the systemic velocity (Sect.~\ref{subsubsec:sysvelmod}), and direct spectral detection of a third component (Sect.~\ref{subsubsec:SB3}).

\subsubsection{Systemic velocity modulation}
\label{subsubsec:sysvelmod}
A coherent, periodic offset common to both components is the distinctive signature of a third body orbiting the pair as a whole \citep{MayorMazeh1987}. We therefore searched all solved SB2s for tertiary-induced long-period modulation of the systemic velocity. For each system, we computed the inverse-variance-weighted mean of the two components' residuals about the inner-binary solution, a series sensitive only to shifts common to both components, and searched it with a Lomb--Scargle periodogram, with the minimum search period set by the dynamical-stability criterion for a bound outer companion ($P_{\rm out} \gtrsim 4.7\,P$; \citealt{MardlingAarseth2001}). Two systems yield significant common-mode signals, BLOeM~5-057 (FAP $= 7\times10^{-11}$) and 8-057 (FAP $= 4\times10^{-6}$). No other system shows a peak above the stability limit with FAP $< 10^{-2}$. BLOeM~3-086 was identified separately: fitted as an SB2 it is a gross outlier ($\chi^2_{\rm red} \simeq 201$, versus a sample median of ${\simeq}\,2.9$), and its second absorption component is itself the slowly moving tertiary (Sect.~\ref{subsec:higher_order}).

In a hierarchical triple system, the reflex motion of the inner binary's centre of mass around the system barycentre produces a time-variable offset $\delta\gamma(t)$ that affects both components equally,
\begin{equation}
 \mathrm{RV}_{1,2}(t) = \gamma_{\rm sys}(t) \pm K_{1,2} \left[ \cos(\omega + \nu(t)) + e \cos\omega \right],
\end{equation}
where $\gamma_{\rm sys}(t) = \gamma + \delta\gamma(t)$ is the time-variable systemic velocity, $\gamma$ is the centre-of-mass velocity of the triple system, and $\delta\gamma(t) = K_{\rm bin} [\cos(\omega_{\rm out} + \nu_{\rm out}) + e_{\rm out} \cos\omega_{\rm out}]$ is the Keplerian velocity of the inner binary's centre of mass due to the tertiary, with outer orbital period $P_{\rm out}$, time of periastron passage $T_{0,\rm out}$, eccentricity $e_{\rm out}$, argument of periastron $\omega_{\rm out}$, and inner-binary semi-amplitude due to the tertiary $K_{\rm bin}$.

\begin{figure}
 \centering
 \includegraphics[width=\columnwidth]{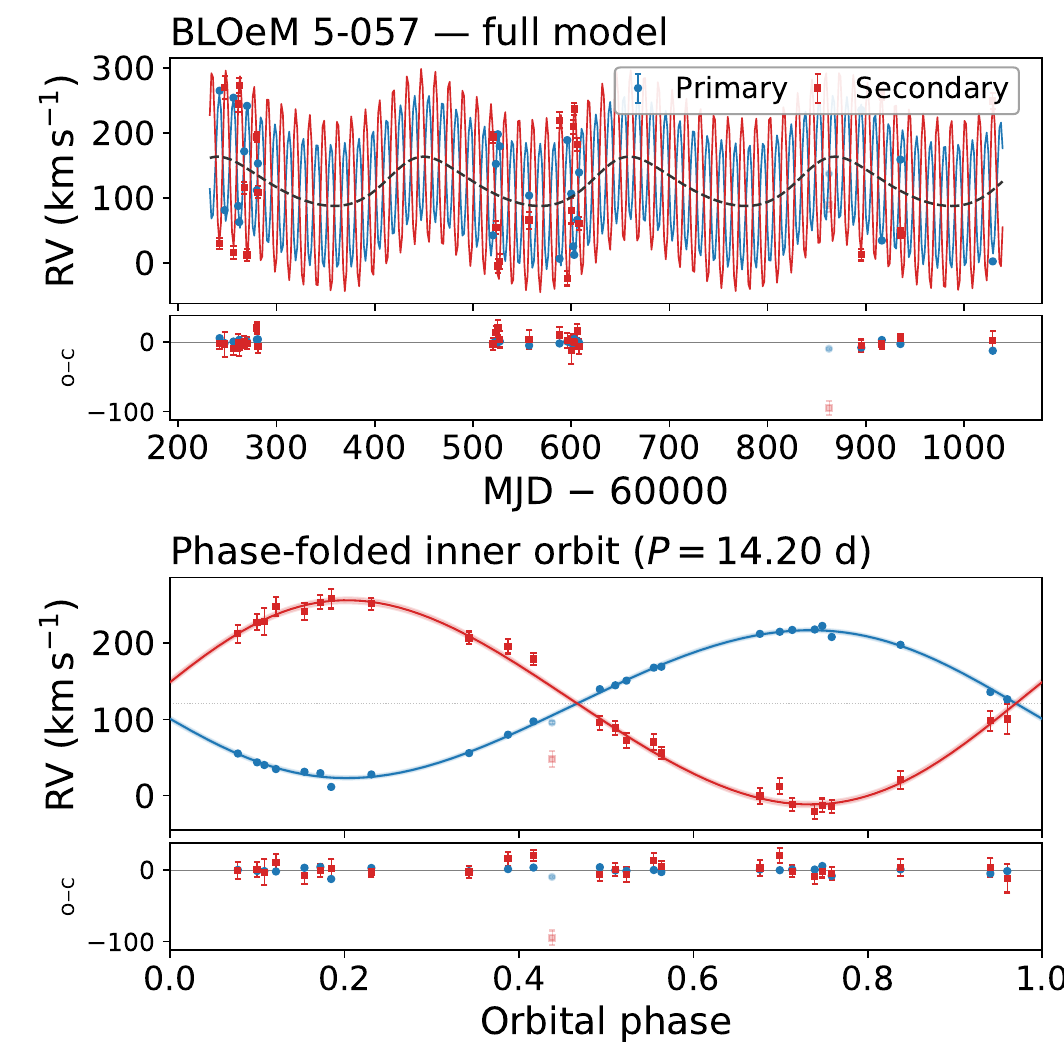}
 \caption{Joint inner+tertiary orbital solution for BLOeM~5-057 (inner $P_{\rm in} = 14.20$\,d, outer $P_{\rm out} = 209$\,d).
 \emph{Top:} RV time series with the full inner+tertiary model (solid
 curves). Dashed lines trace the tertiary-modulated systemic velocity.
 \emph{Bottom:} phase-folded inner binary orbit after subtracting the
 tertiary contribution, with $1\sigma$ MCMC confidence envelopes. O$-$C
 residuals are shown beneath each panel.
 The epoch shown at reduced opacity was excluded from the fit as a $>5\sigma$ outlier.}
 \label{fig:tertiary_orbit}
\end{figure}

The detection and characterisation of tertiary companions proceeded in three stages. We first subtracted the best-fit inner SB2 model from both components to obtain the residual RV time series. For the period search we used the residuals of the component with the lower root-mean-square scatter about the inner-binary-only fit, i.e.\ the cleaner of the two residual series. On this series we performed the same three complementary period searches described in Sect.~\ref{subsec:orbital} (Lomb--Scargle, PDM, and PDC) to identify candidate tertiary periods. The strongest peaks from all three periodograms were compiled into a list of candidates.
As a second step,
for each candidate period, we ran a preliminary combined fit of the chosen component's RV time series, simultaneously optimising its inner-binary parameters ($K$, $\gamma$, $e$, $\omega$, $T_0$, with the inner period held fixed at its SB2 value) and the outer orbital parameters ($P_{\rm out}$, $T_{0,\rm out}$, $e_{\rm out}$, $\omega_{\rm out}$, $K_{\rm bin}$) with differential evolution \citep{StornPrice1997}. The solution with the lowest resulting $\chi^2_{\rm red}$ across candidates was retained as the preliminary tertiary orbit.
Finally, the preliminary tertiary orbit was used to seed a single Levenberg--Marquardt minimisation over both RV curves simultaneously, with all inner ($P$, $T_0$, $e$, $\omega$, $\gamma$, $K_1$, $K_2$) and outer ($P_{\rm out}$, $T_{0,\rm out}$, $e_{\rm out}$, $\omega_{\rm out}$, $K_{\rm bin}$) parameters free to vary. 
Uncertainties on the joint parameters were obtained from an MCMC pass over the combined inner and outer parameter set, with the same shared jitter term, convergence criterion and chain-extension scheme as in Sect.~\ref{subsubsec:mcmc}. An example of a triple fit is shown in Fig.~\ref{fig:tertiary_orbit} for BLOeM~5-057.

To assess the statistical significance of each tertiary detection, we compared the inner-only model (null hypothesis, $N_\mathrm{inner}$ parameters) to the inner+tertiary model ($N_\mathrm{inner} + 5$ parameters) using an F-test. 
We adopted a conventional significance threshold of $p < 0.01$ (1\% nominal false-positive rate per test) for tertiary detection. All three confirmed detections have p-values many orders of magnitude below this threshold: $p \approx 4 \times 10^{-12}$, $p \lesssim 10^{-16}$, and $p \approx 5 \times 10^{-13}$ for BLOeM~3-086, 5-057, and 8-057, respectively.
For confirmed tertiary detections, we derived the tertiary mass function $f(M_3) = P_{\rm out} K_{\rm bin}^3 (1-e_{\rm out}^2)^{3/2} / (2\pi G)$, which provides a lower limit on the tertiary mass. 

\subsubsection{Three-Voigt decomposition}
\label{subsubsec:SB3}
Eight systems in our SB2 sample showed three distinct absorption components in their diagnostic-line profiles. We attempted a three-Voigt decomposition for each (see example in Fig.~\ref{fig:append_sb3}). Where this did not yield a clean separation of the three components (i.e. the per-epoch three-Voigt fits did not converge to stable third-component RVs, leaving poor $\chi^2_{\rm red}$), we instead fitted all three components as Voigt profiles, but with a single, globally fitted RV for the third (hereafter the stationary-third-component fit). Four among these yielded clean fits with all three RVs free, three yielded clean stationary-third-component fits, and one (BLOeM~5-062) yielded neither and is included among the seven unsolved SB2s (Sect.~\ref{subsec:sb2_sample}).

For those four systems where three-component Voigt fits of the diagnostic lines were performed, the fits yield RV time series for all three stellar components. The orbital solution was derived by treating the two components exhibiting anti-phased orbital motion as an inner SB2 binary and applying the Keplerian fitting procedure of Sect.~\ref{subsec:orbital} (differential evolution, Levenberg--Marquardt refinement, and MCMC posterior sampling). The third component's RV time series is reported alongside the inner-pair RVs in the per-epoch RV table available at the CDS (with dedicated $\textsc{rv}_3$ and $e_{\textsc{rv}_3}$ columns, see the Data availability section). For three of these systems the observing baseline does not constrain the third component's period and no orbital model is fitted to it. The exception is BLOeM~4-095, whose third component is itself periodic, and the Keplerian fit to its RV time series ($P_3 = 3.402$\,d) underpins the 2+2 quadruple interpretation (Sect.~\ref{subsec:higher_order}). For the three stationary-component fits, the single globally fitted RV indicates a luminous companion whose orbital motion is either unresolved within the observing baseline or much slower than that of the inner binary.

\section{Results}
\label{sec:results}

We present an overview of the sample and the census of its orbital solutions (Sect.~\ref{subsec:sb2_sample}), discuss the eclipsing systems (Sect.~\ref{subsec:eclipsing}), and present systems with evidence of higher-order multiplicity (Sect.~\ref{subsec:higher_order}).

\subsection{SB2 sample overview}
\label{subsec:sb2_sample}

 We derived full orbital solutions for 67 of the 74 SB2s. We refer to these 67 systems as the solved sample throughout. 
 Among these, eleven systems show
 evidence of higher-order multiplicity (Sect.~\ref{subsec:higher_order}). 
 The complete set of orbital parameters is presented in Tables~\ref{tab:orbital_params} and \ref{tab:derived_quantities}, and the phase-folded orbital solutions for all systems are shown in Appendix~\ref{append:indiv_sys}. %
 In the remaining seven systems, orbital solutions could not be obtained, although all seven show clear double-lined spectra and significant RV variability that confirm their multiplicity. These systems are affected by one or more of blending, potential third light, misidentification of the secondary, and insufficient velocity separation for reliable orbit determination. 
Three of the seven (BLOeM~3-072, 5-062, and 5-100) have counterparts in the Optical Gravitational Lensing Experiment (OGLE-IV; \citealt{Udalski2015OGLE}) catalogue \citep{Glowacki2024}, in which all are classified as detached or semi-detached eclipsing binaries (NC\footnote{OGLE-IV subtypes eclipsing binaries by light-curve morphology as contact (C) or non-contact (NC, comprising detached and semi-detached configurations). The classification is based on light-curve features alone, and its authors advise treating it with caution \citep{Glowacki2024}. An NC label therefore does not by itself exclude a contact configuration for a massive close binary.}) with photometric periods between $1.4$ and $2.5$\,d. These OGLE photometric periods will constrain the period search when the seven systems are revisited together in the forthcoming SB1 analysis (Sayada et al., in prep.).

In the sections that follow, we also include the orbital solutions for 25 O-type SB2s from BLOeM (Ovadia et al., in prep.). These are separate from our 67 solved B-type SB2s and are overlaid only to enable a direct comparison across spectral types. With 25 systems the O-type sample supports only a qualitative comparison. 

Before discussing our results,
we note that our SB2 sample is affected by several SB2-specific detection biases. 
The dominant effects are: (i) a bias towards shorter periods, since long-period systems produce smaller RV variations and exhibit stronger line blending, thereby reducing the probability of detecting a system as an SB2; (ii) a bias against systems with low mass ratios ($q\lesssim0.4$; see Sect.~\ref{subsec:q_discussion} and Appendix~\ref{append:flux_ratio}), in which the secondary is typically too faint to detect; (iii) a bias against twin systems ($q \approx 1$), which are more likely to yield blended lines \citep[e.g.][]{Bodensteiner2021}, an effect that the detection-probability maps of \citet{Frost2025} indicate is most severe at $q \gtrsim 0.8$ and $P \gtrsim 10$\,d; and (iv) a bias against systems in which both components rotate rapidly, owing to increased line blending.
These biases are considered when interpreting our results, though a full bias correction is beyond the scope of this paper and is deferred to the combined SB1+SB2 analysis (Sayada et al., in prep.). 

\subsubsection{Orbital periods}
\label{subsubsec:OrbitalPeriods}

\begin{figure}
 \centering
 \includegraphics[width=\columnwidth]{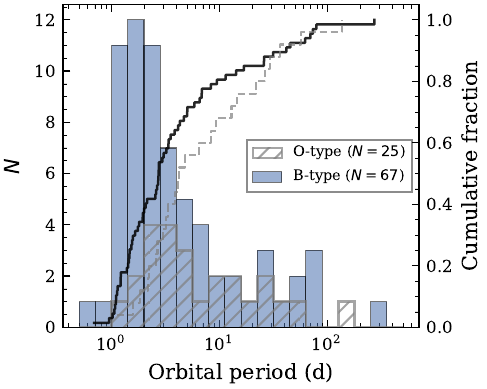}
 \caption{Distribution of orbital periods for the 67 B-type SB2 systems (filled blue histogram) and 25 O-type SB2s from BLOeM (grey hatched histogram; Ovadia et al., in prep.). The solid and dashed curves show the cumulative distribution functions for the B-type and O-type samples, respectively (right axis). The B-type distribution is strongly peaked at short periods, with 81\% of systems having $P < 10$\,d. Histograms use 20 logarithmically spaced bins from 0.5 to 500\,d. The comparison between the O- and B-type distributions is discussed in Sect.~\ref{subsec:period_discussion}.}
 \label{fig:period_dist}
\end{figure}

The orbital periods of the sample range from 0.69\,d to 271.5\,d (BLOeM~8-079), with a median of 2.7\,d (Fig.~\ref{fig:period_dist}). The distribution is strongly peaked towards short periods: 37\% of the systems (25/67) have $P < 2$\,d and 81\% (54/67) have $P < 10$\,d, with five systems exceeding 50\,d. 
Our 25-epoch baseline substantially improves orbital-period recovery: from the nine epochs available at the time, \citet{Villasenor2025} obtained robust periods for $\approx 1/4$ of our solved sample. Implications for the period distribution and comparison with literature are discussed in Sect.~\ref{subsec:period_discussion}.

\subsubsection{Eccentricities}

\begin{figure}
 \centering
 \includegraphics[width=\columnwidth]{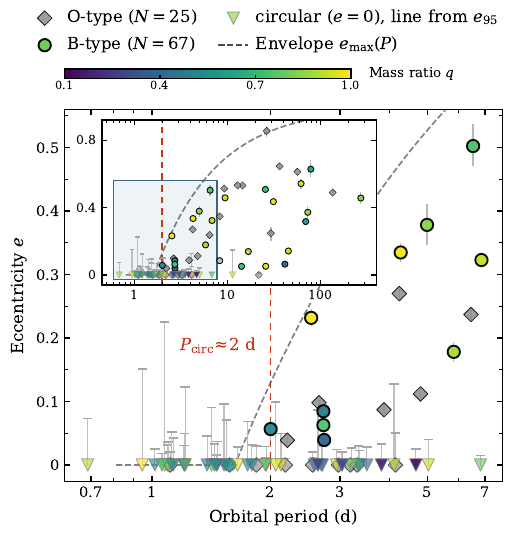}
 \caption{Period--eccentricity diagram for the 67 B-type (circles) and 25 O-type (diamonds) SB2s from the BLOeM sample (Ovadia et al., in prep.). The main panel shows the short-period region ($0.6 < P/\mathrm{d} < 7.75$), with the vertical dashed line at the circularisation boundary $P_{\rm circ} \approx 2$\,d. The inset shows the full diagram, with the shaded box marking the region of the main panel. The B-type markers are coloured by mass ratio $q$. BLOeM~3-086 (inner-binary $q$ unconstrained) is shown in neutral grey. Systems of either spectral type that are consistent with circularity (Lucy--Sweeney or Savage--Dickey tests, Sect.~\ref{subsubsec:lucy_sweeney}) are plotted at $e = 0$, the B-type ones as downward triangles, with a vertical line up to their 95th-percentile upper limit $e_{95}$ (horizontal bar). The probable 2+2 quadruple BLOeM~4-095 is plotted at $e = 0$ without a limit, its orbit photometrically constrained to be nearly circular (Sect.~\ref{subsec:higher_order}). The dashed curve is the maximum-eccentricity relation of \citet{Moe2017}, with its period anchor rescaled from their $2$\,d to $1.6$\,d for SMC radii (Sect.~\ref{subsec:pe_discussion}).}
 \label{fig:P_e}
\end{figure}

 The eccentricities span $e = 0$ to $0.63$, the maximum measured for BLOeM~7-016 ($P = 78.8$\,d; Fig.~\ref{fig:P_e}). After applying the Lucy--Sweeney test (Sect.~\ref{subsubsec:lucy_sweeney}), 37 of the 67 solved systems (55\%) have eccentricities consistent with zero at the 95\% confidence level. Five additional short-period systems with marginally significant Lucy--Sweeney eccentricities ($2.49 < e/\sigma_e \lesssim 3$) and small fitted values ($e \lesssim 0.05$, tabulated as 95th-percentile upper limits $e_{95} \leq 0.09$ in Table~\ref{tab:orbital_params}) were classified as consistent with circularity following a Savage--Dickey model comparison supplementing the Lucy--Sweeney test (Sect.~\ref{subsubsec:lucy_sweeney}), bringing the total of circular systems to 42 (63\%). One further system, BLOeM~4-095 ($P = 1.574$\,d), is adopted as circular on photometric grounds: its OGLE eclipse timing constrains the orbit to be nearly circular, while the fitted $e = 0.135 \pm 0.040$ arises from line blending in this probable 2+2 quadruple (Sect.~\ref{subsec:higher_order}). This raises the total to 43 (64\%), and all 25 systems with periods shorter than $2$\,d are then consistent with circularity. 
Implications for tidal theory and comparisons with MW and LMC samples are discussed in Sect.~\ref{subsec:pe_discussion}.

\subsubsection{Mass ratios and minimum masses}
\label{subsubsec:mass_ratios}

\begin{figure}
 \centering
 \includegraphics[width=\columnwidth]{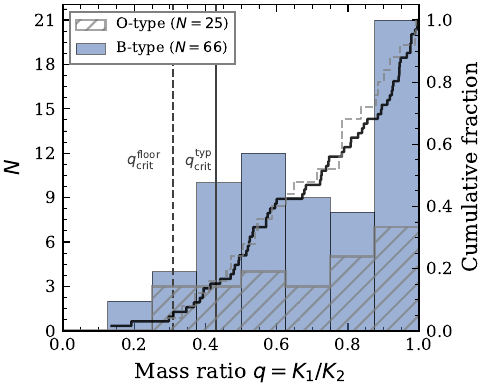}
 \caption{Mass-ratio distribution for the 66 B-type SB2s with measured $q$ (filled blue histogram) and 25 O-type SB2 systems (grey hatched histogram; Ovadia et al., in prep.). The solid and dashed curves show the cumulative distribution functions for the B-type and O-type samples, respectively (right axis). The vertical lines mark the typical ($q_{\rm crit}^{\rm typ} = 0.43$, solid) and best-case ($q_{\rm crit}^{\rm floor} = 0.31$, dashed) SB2 detection limits derived in Sect.~\ref{subsec:q_discussion}. Histograms use eight linear bins of width 0.125 over $q \in [0, 1]$.}
 \label{fig:q_dist}
\end{figure}

Figure\,\ref{fig:q_dist} shows the mass-ratio distribution of our analysed sample, along with that of the 25 O-type SB2s from BLOeM (Ovadia et al., in prep.).
The mass ratios span $0.14 \lesssim q \lesssim 1$, with 66 systems having a measured $q$ (the triple system BLOeM~3-086 lacks a reliable $q$ determination). The median mass ratio is $\tilde{q} = 0.73$. The distribution is roughly uniform in the range $0.4 \lesssim q \lesssim 1$, with a marked drop at $q < 0.4$ and an indication of an excess of near-twin systems (eight with $q > 0.95$, $12\%$), with BLOeM~8-110 exhibiting the largest $q$ value ($q = 0.995 \pm 0.015$). Given the detection bias against twin systems noted above, this observed near-twin fraction is, if anything, an underestimate (see Sect.~\ref{subsubsec:twin}). Observing SB2s below $q\approx 0.4$ is not expected for normal main-sequence stars at the typical quality of our data (Appendix\,\ref{append:flux_ratio}), yet nine systems have $q < 0.4$, including four with $q < 0.31$ (BLOeM~1-055, 2-023, 2-052, and 5-030, Table~\ref{tab:derived_quantities}).

In the $P-e$ diagram (Fig.~\ref{fig:P_e}), where the colour scale encodes $q$, two features stand out:
(i) the four systems with $q < 0.31$ form a tight group at short orbital periods ($2.6$--$4.7$\,d, just longer than the tidal-circularisation boundary at $P \approx 2$\,d) with orbits consistent with $e = 0$, appearing as the darkest (lowest-$q$) markers; and (ii) across the rest of the sample no significant correlation between $P$ and $q$ is apparent (Spearman $\rho = 0.18$, $p = 0.16$). The combination of short period, near-circular orbit, and low mass ratio is interpreted in Sect.~\ref{subsubsec:PMT}. We do not assume completeness in the low-$q$ regime: SB2 detection becomes increasingly incomplete towards low $q$ (Appendix~\ref{append:flux_ratio}), and the secondaries detectable at $q \lesssim 0.4$ despite this bias are likely overluminous for their dynamical masses (Sect.~\ref{subsubsec:PMT}). The observed low-$q$ count is therefore only a lower limit on the underlying low-$q$ population. One further low-$q$ system, BLOeM~4-056 ($q = 0.39$, $P = 41.5$\,d, $e = 0.06$), lies far from this short-period group at intermediate period.

The minimum masses, $M_1 \sin^3 i$ and $M_2 \sin^3 i$ (Table~\ref{tab:derived_quantities}; distributions in Fig.~\ref{fig:msini_hist}), derived from the periods, eccentricities, and semi-amplitudes ($K_1 \approx 30$--$245$\kms\ and $K_2 \approx 38$--$310$\kms), span $0.4$--$16.8$\,\Msun\ (median $5.2$\,\Msun) for the primary and $0.3$--$15.7$\,\Msun\ (median $3.0$\,\Msun) for the secondary. These represent strict lower bounds. Conversion to true component masses requires the orbital inclination, which is not constrained by the spectroscopy alone.
 For a randomly oriented orbit, $\sin^3 i$ exceeds $0.65$ (inclination above $60^\circ$) in half of all cases, and SB2 detection further favours high inclinations, so true masses typically lie within a factor of ${\sim}\,1.5$ of the minimum masses. The lowest minimum masses, well below any secondary detectable as an SB2 component, likely reflect low inclinations rather than low stellar masses.

\subsection{Eclipsing systems}
\label{subsec:eclipsing}

Of the solved sample, 43 systems are included in the updated OGLE-IV catalogue of eclipsing and ellipsoidal binary systems in the Magellanic Clouds \citep{Glowacki2024}. 
Of these, 29 are eclipsing binaries classified as detached or semi-detached (subtype NC) in OGLE-IV, and 14 are ellipsoidal variables (ELL). Except for two targets (BLOeM~5-002 and 8-025), the OGLE photometric periods $P_{\rm phot}$ match the spectroscopic orbital periods $P_{\rm spec}$ to within ${\sim}\,10^{-3}$ in relative deviation, with a median agreement of $1.5 \times 10^{-5}$ (Fig.~\ref{fig:eb_comparison}, Appendix~\ref{append:eb_comparison}).

BLOeM~5-002 has $P_{\rm spec} \approx 2.06$\,d versus $P_{\rm phot} \approx 0.92$\,d ($P_{\rm spec}/P_{\rm phot} \approx 2.25$).
The non-harmonic ratio indicates that the eclipses arise from a stellar pair other than the SB2 components, making BLOeM~5-002 a probable 2+2 quadruple. \citet[their Appendix~C.2]{Villasenor2025} classify this source as ``probably doubly eclipsing'' and report a secondary OGLE photometric period of $2.06$\,d that matches our spectroscopic period. We independently recover this signal in the OGLE-IV light curve: after removing the $0.92$\,d eclipser, the residuals peak at $1.030$\,d (half the spectroscopic period) with two minima per orbit coinciding with both conjunctions, the signature of ellipsoidal variability from the SB2 pair rather than a second set of eclipses.

BLOeM~8-025 shows $P_{\rm spec} \approx 4.276$\,d, exactly half the OGLE period $P_{\rm phot}$ $\approx 8.552$\,d. The spectroscopic orbital fit at $P = 4.276$\,d is strongly preferred ($\chi^2_{\rm red} = 4.2$ versus ${\approx}\,270$ at $8.552$\,d). With $q \approx 1$, $e = 0.335$, and nearly identical OGLE eclipse depths ($0.123$ and $0.121$\,mag), we attribute the apparent period doubling to the orbital eccentricity. At periastron the components are close enough to eclipse but at apastron they are not, so folding at $2P$ produces two apparent eclipses of equal depth.

About $20\%$ of the spectroscopic epochs of the eclipsing systems fall within 0.05 in phase of a conjunction, where the Rossiter--McLaughlin effect can bias the line centroid of the partially eclipsed component, but these phases coincide with the RV-curve crossings and carry little leverage on the semi-amplitudes. For eclipsing systems, light-curve modelling can constrain the orbital inclination, allowing the minimum masses $M \sin^3 i$ to be converted into dynamical masses. A dedicated analysis of the eclipsing binaries is beyond the scope of this paper and is left as future work.

\subsection{Higher-order multiples}
\label{subsec:higher_order}

We identified evidence of higher-order multiplicity in eleven systems of the solved sample (16\%), ten identified spectroscopically with the methods of Sect.~\ref{subsec:tertiary} and one, BLOeM~5-002, photometrically via its non-harmonic OGLE-IV period (Sect.~\ref{subsec:eclipsing}). The selection biases of this census are discussed in Sect.~\ref{subsec:higher_order_discussion}. Our classifications are broadly consistent with the 9-epoch analysis of \citet{Villasenor2025}, who identified most of these systems as candidate SB3s. The latter study marked 11 additional targets as higher-order candidates. Seven are adequately described as SB2s here, while the others were either reclassified out of the present SB2 sample or remain unsolved.

 Of the eleven higher-order multiples identified here, three systems show long-period modulation of the systemic velocity, indicating an outer companion (Table~\ref{tab:tertiary}): BLOeM~5-057 ($P_{\rm out} = 209$\,d), BLOeM~3-086 ($P_{\rm out} = 101$\,d), and BLOeM~8-057 ($P_{\rm out} \gtrsim 700$\,d, best fit $858$\,d). All three systems satisfy the hierarchical-triple stability criterion of \citet{MardlingAarseth2001} for any plausible component masses and mutual inclinations, given their outer-to-inner period ratios of 15, 12, and $\geq 27$ ($33$ at the best fit), respectively. Those of BLOeM~5-057 and 3-086 are, to our knowledge, the smallest yet reported for a hierarchical triple whose inner binary contains a star above $8$\,\Msun. Tighter ratios are known for less massive inner binaries, notably $\lambda$~Tauri at $8.4$ \citep{FekelTomkin1982} and TIC~290061484 at $13.7$ \citep{Kostov2024}, whose inner components reach only $7.2$ and $6.9$\,\Msun.

For BLOeM~3-086, the inner pair is single-lined, so no inner mass ratio could be determined: the second absorption component that qualifies the system as an SB2 belongs to the tertiary itself. The tertiary moves slowly on the 101-d outer orbit and is also the source of the systemic-velocity modulation of the inner pair. The inner companion itself is too faint to be detected in the diagnostic lines. Nonetheless, the inner mass function $f(M_{2,{\rm in}})$ $= 1.18 \pm 0.04\,M_\odot$ provides a lower limit on the unseen inner companion's mass. In BLOeM~8-057, a $q = 0.97$ twin, the common-mode signal is fit by an outer orbit with $P_{\rm out} \gtrsim 700$\,d (best fit $858$\,d). The baseline covers $0.94$ outer cycles, so the orbit is not closed and all longer periods remain consistent within $\Delta\chi^2 < 1$. The outer orbit has $K_{\rm bin} = 7.0^{+2.4}_{-1.7}$\kms\ and $e_{\rm out}$ consistent with zero (Table~\ref{tab:tertiary}).

Four systems were modelled with the three-Voigt decomposition (Sect.~\ref{subsubsec:SB3}): BLOeM~7-054, 8-015, 4-095, and 6-062. In BLOeM~7-054 and 8-015, the third component is effectively stationary (RV $\approx148$ and $\approx155$\kms, scatter ${\sim}5$ and ${\sim}7$\kms), while in BLOeM~4-095 and 6-062 it is RV-variable, spanning ${\sim}145$ to ${\sim}233$\kms\ in BLOeM~6-062 (median 197\kms).

In BLOeM~4-095, the third component follows an independent $P_3 = 3.402$\,d orbit ($K_3 = 109 \pm 11$\kms), dynamically impossible for a bound tertiary of the $1.574$\,d inner pair ($P_3/P_{\rm in} = 2.2$; \citealt{MardlingAarseth2001}): the system is a probable 2+2 quadruple, analogous to BLOeM~5-002. After removal of the $1.574$\,d eclipses, the OGLE-IV residuals show ellipsoidal variability and eclipses on the $3.402$\,d period, in phase with the RV ephemeris of the third component. The OGLE eclipse timing constrains the inner orbit to be nearly circular, incompatible with the fitted $e = 0.135 \pm 0.040$. We therefore adopt the circular solution, attributing the apparent eccentricity, the elevated $\chi^2_{\rm red}$, and the large RV jitter to line blending by the second pair, which likewise affects the two-component solution of \citet{Hilditch2005} for this system (their SMC~9\_47454). The tabulated semi-amplitudes may therefore still be biased by the blending. The phase-folded solution (Fig.~F.25 of the Zenodo appendix, see Data availability) shows residuals far beyond the formal RV uncertainties ($\chi^2_{\rm red} = 15.3$, Table~\ref{tab:orbital_params}).

Three systems were modelled with a stationary third component: BLOeM~4-009, 6-061, and 7-057, whose fitted tertiary velocities are $+140.9$, $+176.9$, and $+171.7$\kms\ respectively. All three are consistent with the SMC systemic velocity, suggesting physically associated companions rather than foreground contamination.

Two further systems, BLOeM~6-012 and 7-032, show elevated residuals in their SB2 fits, consistent with a possible unresolved additional component (flagged ``SB3?'' in Table~\ref{tab:sb2_list}). Neither shows a separable third set of lines, and their residual signals fall below the significance thresholds of Sect.~\ref{subsubsec:sysvelmod}, so they are not counted among the eleven.

\section{Discussion}
\label{sec:discussion}

To our knowledge, the 67 orbital solutions presented here constitute the largest homogeneous spectroscopic sample of early B-type SB2s in a sub-solar-metallicity environment, nearly five times the 14-system LMC sample of \citet{Villasenor2021} and doubling the B-type sample of \citet{Hilditch2005}.
In this section, we discuss the orbital-period distribution (Sect.~\ref{subsec:period_discussion}), eccentricities and tidal circularisation (Sect.~\ref{subsec:pe_discussion}), mass ratios (Sect.~\ref{subsec:q_discussion}), higher-order multiplicity (Sect.~\ref{subsec:higher_order_discussion}), and rotational properties (Sect.~\ref{subsec:rotation_properties}).

\subsection{Orbital period distribution}
\label{subsec:period_discussion}

The period distributions of close massive binaries are usually described as power laws, $f(\log P) \propto (\log P)^\pi$. Bias-corrected spectroscopic samples combining SB1 and SB2 detections yield $\pi = -0.55 \pm 0.22$ for MW O-stars \citep{Sana2012Science}, $\pi \approx -0.2$ for OB stars in the MW association Cygnus~OB2 \citep{Kobulnicky2014}, and $\pi \approx -0.1$ for O-type binaries in 30~Doradus in the LMC \citep{Almeida2017} (neither \citealt{Kobulnicky2014} nor \citealt{Almeida2017} quotes an adopted uncertainty). For B-type binaries, \citet{Villasenor2021} found a broadly similar distribution in the LMC, and \citet{Banyard2022} derived a statistically consistent period distribution for MW B-stars in NGC~6231 (both compare distributions non-parametrically, without fitting $\pi$). Photometric eclipsing-binary surveys extend this consistency to the SMC for $2 < P < 20$\,d \citep{Moe2013}. 

As shown in Fig.\,\ref{fig:period_dist} and discussed in Sect.\,\ref{subsubsec:OrbitalPeriods}, our observed period distribution is sharply peaked towards $P \approx 2\,$d, with our longest-period system at 271.5\,d (Fig.~\ref{fig:P_e}). The detection probability of binaries in general remains high in this regime, exceeding $90\%$ at $P \lesssim 10$\,d in simulations of comparable campaigns (figure~12 of \citealt{Frost2025}), although the SB2-specific blending biases of Sect.~\ref{subsec:sb2_sample} persist within it and grow more severe at longer periods. Deriving $\pi$ via maximum-likelihood fitting for the 52 systems with $1 < P < 10$\,d (the two shorter-period systems cannot be represented by this parameterisation) yields $\pi = -0.27 \pm 0.10$ (formal fit uncertainty from the likelihood curvature, $(1+\pi)/\sqrt{n}$, without bias correction), which is consistent with the short-period excesses seen across the O- and B-star spectroscopic literature \citep[e.g.][]{Sana2012Science, Moe2017, Almeida2017, Villasenor2021, Banyard2022}. This remains mildly consistent, within ${\approx}\,2.4\sigma$, with $\pi = 0.16 \pm 0.15$, 
which \citet{Villasenor2025} derived for the full early B-type sample from their 9-epoch data via forward-modelling rather than full orbital solutions. Since our uncertainty is a formal fit error while theirs is bias-corrected, this comparison is indicative only, and the offset should not be read as a formal tension.

The O-type SB2 distribution in Fig.~\ref{fig:period_dist} (Ovadia et al., in prep.) shows a similar short-period peak shifted to longer periods (median $P=4.24$\,d, compared with $2.72$\,d for the B-types), with a pronounced deficit below $1.5$\,d compared to the B-type sample (1/25 versus 17/67 systems). 
Above $2$\,d, a two-sample Kolmogorov--Smirnov (KS) test finds no evidence that the O- and B-type distributions differ ($D=0.11$, $p=0.98$).
The deficit below $1.5$\,d likely reflects the larger radii of O stars: binaries containing $20-25\,M_\odot$ components reach Roche-lobe contact at $P\lesssim1.5$\,d within the first ${\sim}60\%$ of their main-sequence lifetime \citep{Eggleton1983,Brott2011}, whereas $8-12\,M_\odot$ B-type primaries with $q\approx0.7$ remain detached down to $P\approx0.7-1.0$\,d, matching the observed cut-off. The cut-off therefore likely marks the onset of mass transfer or mergers rather than the primordial period distribution, although slow Case-A mass transfer (i.e.\ mass transfer during core hydrogen burning, \citealt{Kippenhahn1967}) can preserve some short-period systems \citep{Sen2022}.

\subsection{Period--eccentricity distribution and tidal circularisation}
\label{subsec:pe_discussion}

The $P-e$ distribution (Fig.~\ref{fig:P_e}) shows a clear transition from predominantly circular systems at $P\lesssim2$\,d to predominantly eccentric systems at $P\gtrsim4$\,d. The five longest-period systems ($P=62-272$\,d) are all eccentric ($e=0.32-0.63$) and show no evidence of binary interaction. The dashed curve in Fig.~\ref{fig:P_e} is the relation $e_{\rm max}(P) = 1 - (P_{\rm min}/P)^{2/3}$ of \citet{Moe2017}, who set $P_{\rm min} = 2$\,d for MW binaries and state that it guarantees Roche-lobe fill factors ${\lesssim}\,70\%$ at periastron. We rescale the anchor to $P_{\rm min} = 1.6$\,d for SMC stellar radii. We note, however, that long-period circular systems may be underrepresented, since eccentric binaries can attain substantially larger RV separations near periastron than circular binaries of the same period, facilitating their identification as SB2s. The absence of near-circular orbits at $P\gtrsim50$\,d in Fig.~\ref{fig:P_e} may therefore partly reflect selection effects rather than the intrinsic eccentricity distribution.

Tidal circularisation in radiative-envelope stars is expected to produce a sharp transition between circular and eccentric orbits because the circularisation timescale scales steeply with the fractional stellar radius $R_\star/a$ \citep{Zahn1975,Zahn1977}. Although the dissipation mechanism itself is largely insensitive to metallicity, the smaller radii of SMC B stars compared to the MW \citep{Brott2011, Schootemeijer2019} imply a circularisation boundary at $\approx$20\% shorter periods than in the MW\footnote{From the dynamical-tide circularisation rate, $t_{\rm circ}^{-1} \propto \sqrt{G M_1/R_\star^{3}}\,(R_\star/a)^{21/2}$ \citep{Zahn1977, Hurley2002}, setting $t_{\rm circ}$ equal to the available time yields $a \propto R_\star^{6/7}$ and, via Kepler's third law, $P_{\rm circ} \propto R_\star^{9/7}$. With $R_{\rm SMC}/R_{\rm MW} \approx 0.85$ at mid-main-sequence for $M_1 \sim 8\text{--}15\,M_{\odot}$ \citep{Brott2011, Schootemeijer2019}, this yields $P_{\rm circ}(\mathrm{SMC})/P_{\rm circ}(\mathrm{MW}) \approx 0.85^{9/7} \approx 0.81$.}. Combining representative SMC B-star radii with the critical fractional radius $(R_\star/a)_{\rm c} \approx 0.25$, calibrated by \citet{North2003} on eclipsing binaries in both Magellanic Clouds, yields $P_{\rm circ} \approx 2\,$d, consistent with the observed transition.
The same critical radius is consistent with MW measurements \citep{Giuricin1984}, so the ${\approx}\,20\%$ shift above places the corresponding MW boundary near $P_{\rm circ} \approx 2.5$\,d. That difference is smaller than the width of the observed mixed transition region ($P \approx 2$--$4$\,d), so the predicted metallicity shift is not resolvable with the present samples. Similar period--eccentricity behaviour has been reported for MW and LMC massive binaries \citep[e.g.][]{Almeida2017,Villasenor2021,Banyard2022}.

The O-type systems shown in the $P-e$ diagram (Fig.\,\ref{fig:P_e}) display a qualitatively similar pattern: all three systems with $P < 2$\,d are circular, while a mixed transition region of circular and eccentric orbits extends to $P \approx 5$\,d, beyond which eccentric orbits dominate. We note that the transition period is expected to shift with the stellar radii and masses of the sample considered, following the same radius scaling as above \citep{North2003}, as expected for the larger O stars.

\subsection{Mass ratio distribution}
\label{subsec:q_discussion}

We discuss the observed mass-ratio distribution displayed in Fig.~\ref{fig:q_dist}, focusing on post-mass-transfer candidates (Sect.~\ref{subsubsec:PMT}), the apparent twin excess (Sect.~\ref{subsubsec:twin}), and the apparent independence from primary mass and metallicity (Sect.~\ref{subsubsec:mass_indep}).

\subsubsection{Post mass-transfer systems}
\label{subsubsec:PMT}

SB2 detection requires the secondary to contribute a minimum flux ratio, $\mathcal{S}_{\rm min}=f_{2,\rm min}/f_1$, for its lines to rise above the noise. Requiring the secondary's \ion{He}{i}\,$\lambda4471$ line to reach $3\sigma$ above the noise, we estimate $\mathcal{S}_{\rm min}\approx11\%$ for a slowly rotating companion at the median S/N of our data (${\rm S/N}\approx54$; Sect.~\ref{sec:data}), decreasing to $\approx5\%$ under excellent conditions (${\rm S/N}\approx100$ and a strong ${\sim}$B3\,V/III line profile; Appendix~\ref{append:flux_ratio}). Assuming $\mathcal{S}\propto q^\alpha$, we find $\alpha=2.4$--$2.7$ for $8$--$15\,M_\odot$ primaries based on mass-magnitude relations from \citet{Janssens2022}, which sets the corresponding mass-ratio limits to $q_{\rm crit}^{\rm typ}\approx0.43$ and $q_{\rm crit}^{\rm floor}\approx0.31$, respectively (Fig.~\ref{fig:flux_ratio}). These first-order thresholds vary with spectral type, rotation, and surface abundances.

In light of these detection limits, our nine systems with $q < 0.4$ deserve particular attention, especially the four systems with $q < q_{\rm crit}^{\rm floor} = 0.31$: BLOeM~1-055, 2-023, 2-052, and 5-030. Because main-sequence secondaries would not be visible at such low mass ratios, it is likely that the less massive stars in these four systems are overluminous for their dynamical mass. This is naturally explained by Algol-type configurations, i.e.\ semi-detached binaries in which the initially more massive star, now the lower-mass secondary, fills its Roche lobe and transfers mass to its companion on the slow, nuclear timescale of Case~A evolution \citep[e.g.][]{Sen2022}. Detailed binary-evolution models predict that donors in this phase can be up to ${\sim}\,25$ times more luminous than single stars of the same mass and effective temperature \citep{Sen2022}.
By contrast, the current primary (the accretor) is expected to lie close to the single-star mass--luminosity relation once it has rejuvenated and regained thermal equilibrium \citep[e.g.][]{BraunLanger1995}.

Although their periods ($2.6$--$4.7$\,d) exceed the tidal-circularisation boundary ($P_{\rm circ}\approx2$\,d; Sect.~\ref{subsec:pe_discussion}), all four candidates have circular orbits, consistent with efficient circularisation during mass transfer. \citet{Sen2022} predict a semi-detached Algol fraction of ${\sim}3\%$ among core-hydrogen-burning O-star binaries in the LMC, demonstrating that a few-percent contribution is plausible, although a quantitative comparison with the SMC B-star population must await the combined SB1+SB2 analysis. 
All four candidates have OGLE-IV counterparts at the spectroscopic period (three ellipsoidal variables and one eclipsing binary; Appendix~\ref{append:eb_comparison}), supporting tidally distorted, near-Roche-filling configurations. The two lowest mass ratios ($q=0.14$ and $0.19$) fall below the mass ratios attained by the semi-detached models of \citet{Sen2022}, implying donors more deeply stripped than these models track. Given their near-Roche-filling configurations, these donors either remain semi-detached or have only recently detached, in the latter case resembling bloated stripped stars contracting towards the hot stripped phase \citep[e.g.][]{El-Badry2022, Shenar2020}.

Another compelling post-mass-transfer candidate is BLOeM~4-056 ($P=41.5$\,d, $q=0.39\pm0.05$, $e=0.064\pm0.008$), previously flagged as a stripped-star candidate by \citet{Villasenor2025}. Unlike the four short-period candidates, it combines a low mass ratio with a much longer, mildly eccentric orbit. The evolutionary state of the secondary is uncertain. It may have recently detached from Case~AB mass transfer (i.e.\ rapid mass transfer during helium-core contraction) and still be bloated, contracting towards the hot stripped phase, a short-lived stage exemplified by LB-1 and HR\,6819 \citep{Shenar2020,Bodensteiner2020,El-Badry2022}. Alternatively, it may be only partially stripped, retaining a substantial hydrogen envelope and staying extended. Models at low metallicity predict that such donors can settle into a long-lived phase of slow or recently halted mass transfer \citep{Klencki2022}, and one partially stripped star has been identified in an SMC Be binary \citep{Ramachandran2023}. If genuine, the eccentricity may reflect mass-transfer-driven eccentricity pumping during orbital widening \citep{Rocha2025, Parkosidis2026a,Parkosidis2026b}. The spectrum is also flagged for nebular contamination (Table~\ref{tab:sb2_list}). Because similar emission appears in neighbouring sightlines, it likely traces the surrounding SMC environment rather than material associated with the binary.

\subsubsection{Twin excess}
\label{subsubsec:twin}

Eight of the 66 systems with measured mass ratios have $q>0.95$ (12\%), suggesting a ``twin excess'', i.e.\ an overabundance of near-equal-mass systems. This exceeds the 4.8 expected if the 57 systems with $q > 0.4$ were distributed uniformly over $0.4<q\le1$, corresponding to a binomial probability of $p\approx 10\%$ in the absence of selection effects. Ten systems have $1\sigma$ intervals straddling $q=0.95$, so the exact twin fraction depends on the adopted threshold. The evidence for a twin excess is further strengthened by the fact that systems with $q\approx1$ suffer stronger line blending and are consequently harder to identify (Sect.~\ref{subsec:sb2_sample}; \citealt{Bodensteiner2021,Frost2025}), suggesting that the observed 12\% may be a lower limit. 
Similar twin excesses have been reported among short-period ($P\lesssim10$\,d) solar-type binaries \citep{Moe2017}.

Two main channels have been proposed to explain the twin excess. The first is a natal origin, in which disk fragmentation and coupled accretion drive protobinary mass ratios towards unity \citep[see Sect.~10 of][]{Moe2017}. The second is main-sequence evolution, where contact binaries evolve towards $q\approx1$ through bidirectional mass exchange with energy transfer \citep[e.g.][]{Lucy1968,Marchant2016,Menon2021,Fabry2023,Fabry2025}. However, the latter scenario is not yet fully supported by the observed population of massive contact binaries, whose mass ratios remain broadly distributed rather than piling up at unity as the models predict \citep{AbdulMasih2024}, a discrepancy that may be eased by revisions to the input stellar physics \citep{VandersnicktFabry2025}.
The orbital properties of the twins help constrain their formation channels, although the data do not clearly favour a single origin. The twins divide at the tidal-circularisation boundary of Sect.~\ref{subsec:pe_discussion}: four are consistent with circular orbits at $P = 0.9$--$2.1$\,d, and four are eccentric ($e = 0.05$--$0.44$) at $P = 2.5$--$31.2$\,d.
For typical B-dwarf radii the periods of the circular systems place them close to Roche-lobe overflow, so both natal and contact-evolution channels remain viable for them. The four eccentric systems are too wide for contact evolution or efficient tidal interaction, suggesting a natal origin.

\subsubsection{Mass and metallicity independence of the mass-ratio distribution}
\label{subsubsec:mass_indep}

As evident from Fig.~\ref{fig:q_dist}, the mass-ratio distributions of the O- and B-type SB2s in BLOeM are statistically indistinguishable (median $q=0.71$ versus $0.73$; KS test: $D=0.12$, $p=0.91$), with both samples similarly depleted at low mass ratios. This comparison suggests little variation in the mass-ratio distribution across the $8\lesssim M/M_\odot\lesssim30$ range. However, the O-type SB2s are dominated by late O stars (O9--O9.7) and therefore probe masses only slightly higher than the B-type SB2s. 

No clear metallicity dependence is evident either. At LMC metallicity, the 30~Doradus O-type SB2s of \citet{Almeida2017} likewise show a largely flat mass-ratio distribution with an apparent twin excess, although both their sample and ours are incomplete at low $q$. Our distribution is also broadly consistent, at comparable primary masses and orbital periods, with the bias-corrected mass-ratio distribution of \citet{Moe2017}, calibrated on MW spectroscopic binaries together with OGLE-III eclipsing binaries in the LMC. Comparisons with individual B-type SB2 samples remain limited by their size at both MW and LMC metallicity: \citet{Banyard2022} solved five MW systems in NGC~6231, spectral disentangling has since added seven more with mass ratios down to $q \approx 0.1$ \citep{Banyard2023}, and the corresponding LMC sample comprises the 14 B-type SB2s of \citet{Villasenor2021}.

\subsection{Higher-order multiplicity}
\label{subsec:higher_order_discussion}

We identify evidence of higher-order multiplicity in eleven systems (Sect.~\ref{subsec:higher_order}), corresponding to $\approx4\%$ of the 304 early B-type dwarfs and giants in the BLOeM sample (Sect.~\ref{sec:sample}), or 16\% of the solved SB2s. This constitutes a firm lower limit on the higher-order multiplicity fraction, since companions are searched for here only among the SB2 sample and only when they induce measurable RV modulation of the inner pair within the $\sim2$\,yr baseline, contribute detectable spectral-line flux, or reveal themselves as an additional eclipsing pair in the OGLE-IV photometry. Long-period or faint tertiaries therefore remain largely inaccessible, unlike in MW surveys that combine spectroscopy with long-baseline interferometry \citep[e.g.][]{Sana2014,Frost2025}.

Despite these limitations, the observed lower limit is compatible with the high triple and quadruple fractions measured for MW massive stars. \citet{Moe2017}, incorporating interferometric detections from \citet{Sana2014}, estimated that $\sim73\%$ of MW O stars reside in triple or quadruple systems, with the fraction declining towards lower primary masses. The present work provides the first empirical constraint for B-type stars at sub-solar metallicity, although a full bias correction is beyond its scope.

The inner binaries hosting tertiaries have a shorter median period than the remaining systems ($1.7$ versus $2.7$\,d), but the difference is not statistically significant (KS test: $p=0.52$). The direction matches the expectation from tertiary-driven orbital hardening \citep{FabryckyTremaine2007}. Only three outer orbits are constrained, preventing a meaningful test of correlations between the inner and outer orbital architectures.

\subsection{Rotational properties}
\label{subsec:rotation_properties}

\begin{figure}[!t]
 \centering
 \includegraphics[width=\columnwidth]{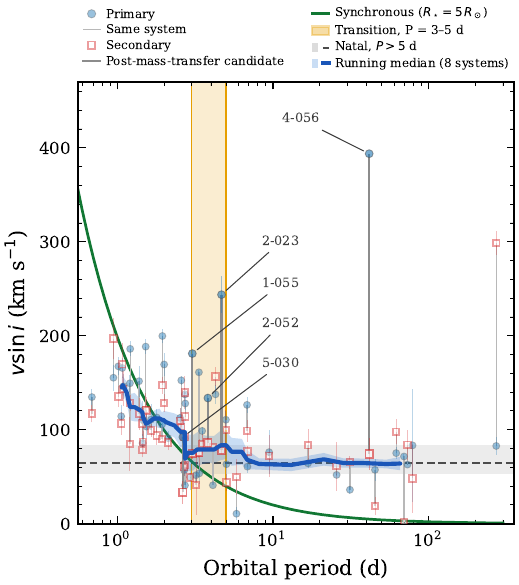}
 \caption{Projected rotational velocity $\varv \sin i$ versus orbital period for the primaries (blue circles) and secondaries (open red squares) of 54 solved SB2 systems (see Sect.~\ref{subsec:rotation_properties} for details). Grey lines join the two components of each system.
 The solid green curve is obtained for synchronous rotation ($\varv_{\rm sync} = 2\pi R_\star/P$) at $R_\star=5\,R_\odot$ (representative radius for a B0--B2 V/IV star), projected by $\langle\sin i\rangle=\pi/4$ for random orbital orientation. The dashed line and grey band show the median and 16th--84th percentiles of $\varv\sin i$ for the $P>5$\,d components (Sect.~\ref{subsubsec:PrimRot}). The blue line shows the running median of $\varv\sin i$ over eight consecutive systems in period, plotted at the median period of each window (neighbouring points share systems), and the blue band its bootstrap $1\sigma$ over systems. The running median leaves out the post-mass-transfer candidates.
 The orange band marks the $P=3$--$5$\,d synchronisation transition (Sect.~\ref{subsub:tidsynch}). Thick grey lines and labels mark the five post-mass-transfer candidates: the four $q<0.31$ systems (Sect.~\ref{subsubsec:PMT}), in all of which the primary is the broader-lined component, and the long-period candidate BLOeM~4-056 (Sect.~\ref{subsubsec:PMT_vsini}, $q=0.39$, $P=41.5$\,d).}
 \label{fig:vsini_vs_P}
\end{figure}

Projected rotational velocities ($\varv\sin i$) provide an important diagnostic of binary evolution. \citet{Lennon2026} measured $\varv\sin i$ for much of the BLOeM sample, but their per-component SB2 values are preliminary, resting on the epochs with well-separated components and predating the orbital solutions used here.
We therefore re-measured $\varv\sin i$ for both components of each solved SB2 (54 systems, after excluding the eleven higher-order multiples, among them the probable 2+2 quadruple BLOeM~5-002, and BLOeM~6-042 and 6-038, whose line decompositions are unreliable). Values were derived from the full width at half maximum (FWHM) of the \ion{He}{i} $\lambda\lambda4026,4388,4471$ lines, converted via the non-local thermodynamic equilibrium (non-LTE) calibration of \citet{Daflon2007} (Appendix~\ref{append:vsini}), with the per-line mean adopted as $\varv\sin i$ and the line-to-line scatter as its uncertainty. 
Our values lie ${\sim}33$\,\kms\ below those of \citet{Lennon2026} for the 37 systems in common, reflecting the different calibrations: their linear FWHM conversion carries the intrinsic line width through to $\varv\sin i$, whereas our per-line model grid removes it (Appendix~\ref{append:vsini}).
Measured $\varv \sin i$ values for both components are visually summarised in Fig.\,\ref{fig:vsini_vs_P}. 
We discuss the implications for tidal synchronisation (Sect.~\ref{subsub:tidsynch}), primordial rotation (Sect.~\ref{subsubsec:PrimRot}), and post-mass-transfer systems (Sect.~\ref{subsubsec:PMT_vsini}) below.

\subsubsection{Tidal synchronisation}
\label{subsub:tidsynch}

Figure~\ref{fig:vsini_vs_P} displays $\varv \sin i$ for each binary component against orbital period, with the prediction for synchronous rotation for a typical stellar size and orbital orientation (see caption).
The $P\lesssim 2$\,d systems follow the curve closely, consistent with tidal synchronisation at the adopted radius under random orbital orientations.
The shortest-period system, BLOeM~6-037 ($P = 0.69$\,d), lies a factor of ${\sim}\,2$ below the synchronous curve ($\varv \sin i = 135$ and $117$\,\kms\ for the primary and secondary). A low orbital inclination naturally explains this offset. This interpretation is supported by its low minimum masses ($M \sin^3 i = 1.26$ and $1.13$\,\Msun; Table~\ref{tab:derived_quantities}), which imply $i \approx 26$--$33^\circ$ for a primary of $8$--$15$\,\Msun, and by its OGLE-IV classification as an ellipsoidal rather than an eclipsing variable (Sect.~\ref{subsec:eclipsing}). 
Above $P\approx 5$\,d the observed $\varv \sin i$ significantly exceeds the synchronous-rotation prediction, 
indicating that synchronisation is ineffective at longer periods, as expected from the steep period dependence of the tidal coupling timescale \citep{Zahn1977}. At $P\approx3$\,d, the projected synchronous velocity equals the typical rotation of the long-period components (the median $\varv\sin i$ of the $P>5$\,d components, $65$\,\kms, shown as the dashed line in Fig.~\ref{fig:vsini_vs_P}), and the running median (blue line), which decreases with period up to there, levels off near this value. At longer periods the synchronous curve keeps falling while the running median stays level, but the two separate by more than about three times the uncertainty of the running median (blue band) only from ${\approx}\,5$\,d. Between 3 and 5\,d, the observed $\varv\sin i$ therefore cannot distinguish synchronised from unsynchronised rotation. The $P=3$\,--\,$5$\,d crossover between the two regimes (shaded band in Fig.~\ref{fig:vsini_vs_P}) is consistent with the tidal-circularisation boundary $P_{\rm circ}\approx 2$\,d reported in Sect.~\ref{subsec:pe_discussion}, given that synchronisation timescales are systematically shorter than circularisation timescales in the standard tidal picture.

\subsubsection{Primordial rotation}
\label{subsubsec:PrimRot}

As discussed in Sect.~\ref{subsub:tidsynch}, binaries with $P\gtrsim5$\,d appear largely unaffected by tides, so their rotation rates may approximate those of pre-interaction binary components. Restricting the sample to $P>5$\,d and excluding the post-mass-transfer candidate BLOeM~4-056 and BLOeM~8-079 ($\gamma_1\ne\gamma_2$), we find median $\varv\sin i$ values of $63$ and $75$\,\kms\ for the primary and secondary, respectively (13 systems, excluding five components flagged as unresolved in Appendix~\ref{append:vsini}; standard deviations of $22$ and $19$\,\kms), with no significant primary--secondary asymmetry. Typical values thus lie at ${\approx}\,40$--$100$\,\kms. Both excluded systems contain the sample's two fastest-rotating components ($\varv \sin i = 394$ and $299$\,\kms; Appendix~\ref{append:vsini}), so retaining them would not lower these medians. These values are consistent with those of $P>5$\,d B-type binaries in the LMC 30~Doradus region \citep{Lennon2024}, but lower than the O-type binary distributions in 30~Doradus \citep[peaking near $100$\,\kms;][]{Ramirez-Agudelo2015} and the MW \citep[SB1 subsample, centred near $120$\,\kms;][]{Holgado2022}. They agree, however, with the slow-rotator peak of the MW O9--B5 sample of \citet{deBurgos2024}, whose characteristic $\varv\sin i$ decreases from $60$ to $54$\,\kms\ over $T_{\rm eff}=40$--$21$\,kK. In the SMC itself, the single-epoch FLAMES survey of 320 OB stars (297 B-type) in the Wing \citep{Ramachandran2019} shows a bi-modal $\varv \sin i$ distribution with its main peak near $120$\,\kms, below which our $P>5$\,d component medians fall. Four of these five comparison samples rest on Fourier-transform line-broadening analyses, which separate macroturbulent from rotational broadening, whereas our calibration absorbs any macroturbulent contribution (Appendix~\ref{append:vsini}). The 30~Doradus O-type binaries are the exception. \citet{Ramirez-Agudelo2015} could not separate the binary components and therefore derived $\varv\sin i$ from line FWHM, on a scale calibrated against the Fourier-transform and line-profile-fitting values of the single VFTS O stars, with limited discriminative power below ${\sim}\,100$\,\kms, so their values, like ours, retain any macroturbulent broadening. 

Accounting for random orientations, we therefore infer a characteristic primordial rotation of $\approx80$--$100$\,\kms. However, this interpretation is subject to an SB2-selection bias: as orbital period increases, the smaller RV separation makes pairs of broad-lined components progressively harder to identify. Although our double-Voigt decomposition recovers broad components well below full profile separation (e.g.\ BLOeM~4-056, with $\varv\sin i=394$\,\kms\ at $P=41.5$\,d), long-period systems in which both stars rotate rapidly may evade SB2 detection altogether. The inferred pre-interaction rotation distribution is therefore biased towards slower rotators, and $\approx80$--$100$\,\kms\ should be regarded as a lower estimate of the characteristic primordial rotation rather than an unbiased population median. Nevertheless, the pre-interaction B-type binary components detected here are predominantly slow rotators.

\subsubsection{Rotation contrast in post mass-transfer candidates}
\label{subsubsec:PMT_vsini}

The rotational properties carry an independent diagnostic for the post-mass-transfer interpretation of the four low-$q$ candidates discussed in Sect.~\ref{subsubsec:PMT} and highlighted in Fig.~\ref{fig:vsini_vs_P}. In all four candidates, the more massive primary is also the broader-lined component, with primary/secondary $\varv \sin i$ ratios of $1.6$--$3.1$ 
and median $\varv \sin i_1 = 157$\,\kms\ and $\varv \sin i_2 = 76$\,\kms. At intermediate mass ratios ($0.31 \leq q < 0.7$), the primary is the broader-lined component in 18 of 23 systems (binomial $p = 0.01$), with median $\varv \sin i$ ratios of $1.2$--$1.3$. Above $q \approx 0.7$, the fractions are consistent with a random preference (50--54\% of 27 systems) and the median ratios are close to unity. For tidally synchronised components, $\varv \sin i$ is proportional to the stellar radius, so the primary is expected to be the broader-lined component, by a factor that grows as $q$ decreases. Most of the intermediate-$q$ systems have periods below the $3$--$5$\,d synchronisation transition (20 of 23), and 15 of those 20 show the broader primary. The four candidates exceed this trend, with ratios about twice the intermediate-$q$ medians, matching the expectation that mass gainers are spun up by accretion to super-synchronous rotation \citep[e.g.][]{deMink2013, Renzo2021, Britavskiy2023}.

The four candidates' short periods ($P = 2.6$--$4.7$\,d) place them where tides brake the gainers efficiently after mass transfer \citep[Eq.~5.7]{Zahn1977}.
BLOeM~2-023 still rotates within the range predicted for freshly spun-up accretors ($200$--$400$\,\kms; \citealt{deMink2013}, and references therein), while the other three have been slowed below it. Three of the four nonetheless remain super-synchronous. This spread suggests that tidal braking is under way but incomplete. For BLOeM~1-055 and 2-023 the super-synchronism holds independently of the unknown radii and inclinations (Appendix~\ref{append:vsini}). 
BLOeM~2-052 is super-synchronous for any main-sequence radius, and BLOeM~5-030 is consistent with synchronism.

BLOeM~4-056 (Sect.~\ref{subsubsec:PMT}, $P = 41.5$\,d, $q = 0.39$), although outside the $q < 0.31$ systems discussed above, exhibits the most pronounced $\varv \sin i$ contrast in our sample (primary/secondary ratio of 5.3, well above the ratio expected for two synchronised components, for which $\varv_1/\varv_2 = R_1/R_2$). On its much wider orbit the system is tidally decoupled, so its rapid primary rotation is most plausibly attributed to accretion-driven spin-up that tides have not since erased.

\section{Summary and conclusions}
\label{sec:conclusions}

Following the nine-epoch multiplicity analysis of the early B-type BLOeM sample by \citet{Villasenor2025}, we analysed 74 early B-type SB2s in the SMC ($Z\approx0.2$\Zsun) using the complete 25--28-epoch dataset and derived full Keplerian orbital solutions for 67 systems. This constitutes the largest homogeneous sample of B-type SB2 orbital solutions at sub-solar metallicity. Our main findings are as follows:

\begin{itemize}

 \item 
The orbital periods range from 0.69 to 271.5\,d, with eccentricities from 0 to 0.628. The distribution is strongly peaked towards short periods: a power-law fit of the form $f(\log P) \propto (\log P)^\pi$ over $1 < P < 10$\,d, where the detection probability remains high, yields $\pi = -0.27 \pm 0.10$ without bias correction (Sect.~\ref{subsec:period_discussion}). 

\item Of the 67 solved systems, 43 appear in the OGLE-IV catalogue of eclipsing and ellipsoidal binaries: 29 are classified as eclipsing binaries and 14 as ellipsoidal variables. Their photometric and spectroscopic periods generally agree closely (Sect.\,\ref{subsec:eclipsing}).

\item The period--eccentricity diagram shows a circularisation boundary at $P \approx 2$\,d (all 25 systems with $P < 2$\,d are consistent with $e = 0$, one of them adopted as circular on photometric grounds), consistent with the boundary expected for our sample's masses and radii via the dynamical tide mechanism \citep[][Sect.~\ref{subsec:pe_discussion}]{Zahn1975}.

\item
Eight of the 66 systems with measured mass ratios (12\%) have $q>0.95$, above the number expected for a uniform distribution over $0.4<q\leq1$, providing tentative evidence for an excess of near-equal-mass, or ``twin'', systems.

\item
Aside from the twin excess, the distribution is broadly uniform over $0.4\lesssim q\lesssim1$. Moreover, the mass-ratio distributions of the O- and B-type SB2 samples are statistically indistinguishable (KS $p=0.91$), with no detectable mass dependence across the range $8 \lesssim M/M_\odot \lesssim 30$.

\item
The inferred mass ratios extend down to $q\simeq0.14$, well below the expected observational limit of $q = 0.4$. Five systems in this low-$q$ tail are identified as promising post-mass-transfer candidates (Sects.~\ref{subsubsec:PMT} and \ref{subsubsec:PMT_vsini}), indicating that binary interaction contributes to the lowest mass ratios in the observed sample.

\item
Eleven of the 67 solved systems (16\%, or $\approx 4\%$ of the early B-type sample) show evidence of higher-order multiplicity, detected via systemic velocity modulation (3), stationary third light (3), SB3 spectra (4), and OGLE-IV photometry (1). Two are probable 2+2 quadruples: BLOeM~4-095, whose third component belongs to an independent 3.4\,d binary, and BLOeM~5-002, identified from the non-harmonic period of its OGLE-IV light curve.

\item
Indications of tidal synchronisation are seen below the $P = 3$--$5$\,d transition, broadly consistent with tidal theory. At periods longer than $5\,$d, the binary components rotate faster than synchronously, but with moderate projected velocities of typically ${\sim}\,40$--$100$\,\kms.

\end{itemize}

A complete SB1 analysis of the \bloem early B-type sample, including orbital solutions for single-lined systems out to longer periods and improved constraints on the period distribution, will be presented in subsequent work, enabling a comprehensive interpretation of the early B-type population.

\section*{Data availability}

The catalogue of orbital solutions, derived physical parameters, and per-epoch RV measurements presented in this work is available in electronic form at the CDS. The deposit includes machine-readable counterparts of the appendix tables (Tables~\ref{tab:sb2_list}--\ref{tab:tertiary} and the per-component $\varv \sin i$ table, Table~\ref{tab:vsini}), the per-epoch RV time series for the 67 solved SB2 systems (1720 rows, including dedicated $\textsc{rv}_3$ and $e_{\textsc{rv}_3}$ columns for the four SB3 systems BLOeM~7-054, 8-015, 4-095, and 6-062), and the per-system Voigt-profile shape parameters used in the line-fit decomposition. Appendix~\ref{append:indiv_sys}, containing the joint inner and outer solutions for the three systems with a resolved outer orbit and the phase-folded radial-velocity atlas for the 66 solved double-lined systems, is available at Zenodo (\url{https://doi.org/10.5281/zenodo.24220666}).

\begin{acknowledgements}
The first four authors acknowledge support from the European Research Council (ERC) under the European Union's Horizon 2020 research and innovation programme (grant agreement 101164755/METAL) and the Israel Science Foundation (ISF) under grant number 0603225041.
DMB gratefully acknowledges UK Research and Innovation (UKRI) in the form of a Frontier Research grant under the UK government's ERC Horizon Europe funding guarantee (SYMPHONY; PI Bowman; grant number: EP/Y031059/1), and a Royal Society University Research Fellowship (PI Bowman; grant number: URF{\textbackslash}R1{\textbackslash}231631).
JB is supported by an NWO Veni fellowship (VI.Veni.242.199).
PM acknowledges support from the European Research Council (ERC) under the European Union's Horizon Europe research and innovation programme (grant agreement 101165213/Star-Grasp).
DP acknowledges financial support from the FWO in the form of a junior postdoctoral fellowship No.\ 1256225N.
LRP acknowledges support by grants PID2022-140483NB-C22, PID2022-137779OB-C41 and PID2025-168387OB-I00 funded by MCIN/AEI/10.13039/501100011033 by ``ERDF A way of making Europe''.
JIV and SS acknowledge support from the European Research Council for the ERC Advanced Grant 101054731.
FRNS acknowledges support from the Klaus Tschira Foundation. This work has received funding from the European Research Council (ERC) under the European Union's Horizon 2020 research and innovation programme (Grant agreement No.\ 945806) and is supported by the Deutsche Forschungsgemeinschaft (DFG, German Research Foundation) under Germany's Excellence Strategy EXC 2181/1-390900948 (the Heidelberg STRUCTURES Excellence Cluster).

This research made use of the following open-source Python packages: \texttt{NumPy} \citep{Harris2020numpy}, \texttt{SciPy} \citep{Virtanen2020scipy}, \texttt{matplotlib} \citep{Hunter2007matplotlib}, \texttt{Astropy} \citep{Astropy2013,Astropy2018,Astropy2022}, \texttt{pandas} \citep{McKinney2010pandas}, \texttt{emcee} \citep{ForemanMackey2013}, \texttt{lmfit} \citep{lmfit}, and \texttt{corner} \citep{ForemanMackey2016corner}.
\end{acknowledgements}

 \bibliographystyle{aa}
 \bibliography{references}

\begin{thebibliography}{130}
\expandafter\ifx\csname natexlab\endcsname\relax\def\natexlab#1{#1}\fi

\bibitem[{{Abdul-Masih}(2025)}]{AbdulMasih2024}
{Abdul-Masih}, M. 2025, Contributions of the Astronomical Observatory
  Skalnat\'e Pleso, 55, 390

\bibitem[{{Almeida} {et~al.}(2017){Almeida}, {Sana}, {Taylor},
  {et~al.}}]{Almeida2017}
{Almeida}, L.~A., {Sana}, H., {Taylor}, W., {et~al.} 2017, A\&A, 598, A84

\bibitem[{{Astropy Collaboration} {et~al.}(2022){Astropy Collaboration},
  {Price-Whelan}, {Lim}, {et~al.}}]{Astropy2022}
{Astropy Collaboration}, {Price-Whelan}, A.~M., {Lim}, P.~L., {et~al.} 2022,
  ApJ, 935, 167

\bibitem[{{Astropy Collaboration} {et~al.}(2018){Astropy Collaboration},
  {Price-Whelan}, {Sip{\H{o}}cz}, {et~al.}}]{Astropy2018}
{Astropy Collaboration}, {Price-Whelan}, A.~M., {Sip{\H{o}}cz}, B.~M., {et~al.}
  2018, AJ, 156, 123

\bibitem[{{Astropy Collaboration} {et~al.}(2013){Astropy Collaboration},
  {Robitaille}, {Tollerud}, {et~al.}}]{Astropy2013}
{Astropy Collaboration}, {Robitaille}, T.~P., {Tollerud}, E.~J., {et~al.} 2013,
  A\&A, 558, A33

\bibitem[{{Banyard} {et~al.}(2023){Banyard}, {Mahy}, {Sana}, {Bodensteiner},
  {Villase{\~n}or}, {Sen}, {Langer}, {de Mink}, {Picco}, \&
  {Shenar}}]{Banyard2023}
{Banyard}, G., {Mahy}, L., {Sana}, H., {et~al.} 2023, A\&A, 674, A60

\bibitem[{{Banyard} {et~al.}(2022){Banyard}, {Sana}, {Mahy},
  {et~al.}}]{Banyard2022}
{Banyard}, G., {Sana}, H., {Mahy}, L., {et~al.} 2022, A\&A, 658, A69

\bibitem[{{Barb{\'a}} {et~al.}(2026){Barb{\'a}}, {Gamen}, {Morrell}, {Arias},
  {Ma{\'\i}z Apell{\'a}niz}, {Higa}, {Rodriguez}, {Putkuri}, {Ferrero},
  {Ans{\'\i}n}, {Moreno}, {Molina-Calzada}, {Holgado}, \& {Rosu}}]{Barba2026}
{Barb{\'a}}, R.~H., {Gamen}, R., {Morrell}, N.~I., {et~al.} 2026, \aap, 708,
  A98

\bibitem[{{Beauchamp} {et~al.}(1995){Beauchamp}, {Wesemael}, {Bergeron}, \&
  {Liebert}}]{Beauchamp1995}
{Beauchamp}, A., {Wesemael}, F., {Bergeron}, P., \& {Liebert}, J. 1995, ApJ,
  441, L85

\bibitem[{{Bestenlehner} {et~al.}(2025){Bestenlehner}, {Crowther}, {Bronner},
  {Sim{\'o}n-D{\'i}az}, {Lennon}, {Bodensteiner}, {Langer}, {Marchant}, {Sana},
  {Schneider}, \& {Shenar}}]{Bestenlehner2025}
{Bestenlehner}, J.~M., {Crowther}, P.~A., {Bronner}, V.~A., {et~al.} 2025,
  MNRAS, 540, 3523

\bibitem[{{Binnenfeld} {et~al.}(2024){Binnenfeld}, {Shahaf}, \&
  {Zucker}}]{Binnenfeld2024}
{Binnenfeld}, A., {Shahaf}, S., \& {Zucker}, S. 2024, A\&A, 686, A192

\bibitem[{{Bodensteiner} {et~al.}(2021){Bodensteiner}, {Sana}, {Mahy},
  {et~al.}}]{Bodensteiner2021}
{Bodensteiner}, J., {Sana}, H., {Mahy}, L., {et~al.} 2021, A\&A, 652, A70

\bibitem[{{Bodensteiner} {et~al.}(2020{\natexlab{a}}){Bodensteiner}, {Shenar},
  {Mahy}, {Fabry}, {Marchant}, {Abdul-Masih}, {et~al.}}]{Bodensteiner2020}
{Bodensteiner}, J., {Shenar}, T., {Mahy}, L., {et~al.} 2020{\natexlab{a}},
  A\&A, 641, A43

\bibitem[{{Bodensteiner} {et~al.}(2020{\natexlab{b}}){Bodensteiner}, {Shenar},
  \& {Sana}}]{Bodensteiner2020Be}
{Bodensteiner}, J., {Shenar}, T., \& {Sana}, H. 2020{\natexlab{b}}, \aap, 641,
  A42

\bibitem[{{Bodensteiner} {et~al.}(2025){Bodensteiner}, {Shenar}, {Sana},
  {et~al.}}]{Bodensteiner2025}
{Bodensteiner}, J., {Shenar}, T., {Sana}, H., {et~al.} 2025, A\&A, 698, A38

\bibitem[{{Braun} \& {Langer}(1995)}]{BraunLanger1995}
{Braun}, H. \& {Langer}, N. 1995, A\&A, 297, 483

\bibitem[{{Britavskiy} {et~al.}(2025){Britavskiy}, {Mahy}, {Lennon},
  {et~al.}}]{Britavskiy2025}
{Britavskiy}, N., {Mahy}, L., {Lennon}, D.~J., {et~al.} 2025, A\&A, 698, A40

\bibitem[{{Britavskiy} {et~al.}(2023){Britavskiy}, {Sim{\'o}n-D{\'\i}az},
  {Holgado}, {Burssens}, {Ma{\'\i}z Apell{\'a}niz}, {Eldridge}, {Naz{\'e}},
  {Pantaleoni Gonz{\'a}lez}, \& {Herrero}}]{Britavskiy2023}
{Britavskiy}, N., {Sim{\'o}n-D{\'\i}az}, S., {Holgado}, G., {et~al.} 2023,
  \aap, 672, A22

\bibitem[{{Brott} {et~al.}(2011){Brott}, {de Mink}, {Cantiello},
  {et~al.}}]{Brott2011}
{Brott}, I., {de Mink}, S.~E., {Cantiello}, M., {et~al.} 2011, A\&A, 530, A115

\bibitem[{{Daflon} {et~al.}(2007){Daflon}, {Cunha}, {de Ara{\'u}jo}, {Wolff},
  \& {Przybilla}}]{Daflon2007}
{Daflon}, S., {Cunha}, K., {de Ara{\'u}jo}, F.~X., {Wolff}, S., \& {Przybilla},
  N. 2007, AJ, 134, 1570

\bibitem[{{Davies} {et~al.}(2018){Davies}, {Crowther}, \&
  {Beasor}}]{Davies2018}
{Davies}, B., {Crowther}, P.~A., \& {Beasor}, E.~R. 2018, \mnras, 478, 3138

\bibitem[{{de Burgos} {et~al.}(2025){de Burgos}, {Sim{\'o}n-D{\'i}az},
  {Urbaneja}, {Holgado}, {Ekstr{\"o}m}, {Ram{\'i}rez-Tannus}, \&
  {Zari}}]{deBurgos2025}
{de Burgos}, A., {Sim{\'o}n-D{\'i}az}, S., {Urbaneja}, M.~A., {et~al.} 2025,
  A\&A, 695, A87

\bibitem[{{de Burgos} {et~al.}(2024){de Burgos}, {Sim{\'o}n-D{\'i}az},
  {Urbaneja}, \& {Puls}}]{deBurgos2024}
{de Burgos}, A., {Sim{\'o}n-D{\'i}az}, S., {Urbaneja}, M.~A., \& {Puls}, J.
  2024, A\&A, 687, A228

\bibitem[{{de Mink} {et~al.}(2013){de Mink}, {Langer}, {Izzard}, {Sana}, \& {de
  Koter}}]{deMink2013}
{de Mink}, S.~E., {Langer}, N., {Izzard}, R.~G., {Sana}, H., \& {de Koter}, A.
  2013, \apj, 764, 166

\bibitem[{{Dickey}(1971)}]{Dickey1971}
{Dickey}, J.~M. 1971, The Annals of Mathematical Statistics, 42, 204

\bibitem[{{Dunstall} {et~al.}(2015){Dunstall}, {Dufton}, {Sana},
  {et~al.}}]{Dunstall2015}
{Dunstall}, P.~R., {Dufton}, P.~L., {Sana}, H., {et~al.} 2015, A\&A, 580, A93

\bibitem[{{Eggleton}(1983)}]{Eggleton1983}
{Eggleton}, P.~P. 1983, ApJ, 268, 368

\bibitem[{{El-Badry} {et~al.}(2022){El-Badry}, {Conroy}, {Quataert}, {Rix},
  {Labadie-Bartz}, {Jayasinghe}, {Thompson}, {Cargile}, {Stassun}, \&
  {Ilyin}}]{El-Badry2022}
{El-Badry}, K., {Conroy}, C., {Quataert}, E., {et~al.} 2022, \mnras, 516, 3602

\bibitem[{{Eldridge} \& {Stanway}(2022)}]{Eldridge2022}
{Eldridge}, J.~J. \& {Stanway}, E.~R. 2022, ARA\&A, 60, 455

\bibitem[{{Fabry} {et~al.}(2021){Fabry}, {Hawcroft}, {Frost}, {Mahy},
  {Marchant}, {Le Bouquin}, \& {Sana}}]{Fabry2021}
{Fabry}, M., {Hawcroft}, C., {Frost}, A.~J., {et~al.} 2021, A\&A, 651, A119

\bibitem[{{Fabry} {et~al.}(2023){Fabry}, {Marchant}, {Langer}, \&
  {Sana}}]{Fabry2023}
{Fabry}, M., {Marchant}, P., {Langer}, N., \& {Sana}, H. 2023, A\&A, 672, A175

\bibitem[{{Fabry} {et~al.}(2025){Fabry}, {Marchant}, {Langer}, \&
  {Sana}}]{Fabry2025}
{Fabry}, M., {Marchant}, P., {Langer}, N., \& {Sana}, H. 2025, A\&A, 695, A109

\bibitem[{{Fabrycky} \& {Tremaine}(2007)}]{FabryckyTremaine2007}
{Fabrycky}, D. \& {Tremaine}, S. 2007, ApJ, 669, 1298

\bibitem[{{Fekel} \& {Tomkin}(1982)}]{FekelTomkin1982}
{Fekel}, F.~C. \& {Tomkin}, J. 1982, \apj, 263, 289

\bibitem[{{Foreman-Mackey}(2016)}]{ForemanMackey2016corner}
{Foreman-Mackey}, D. 2016, The Journal of Open Source Software, 1, 24

\bibitem[{{Foreman-Mackey} {et~al.}(2013){Foreman-Mackey}, {Hogg}, {Lang}, \&
  {Goodman}}]{ForemanMackey2013}
{Foreman-Mackey}, D., {Hogg}, D.~W., {Lang}, D., \& {Goodman}, J. 2013, PASP,
  125, 306

\bibitem[{{Frost} {et~al.}(2025){Frost}, {Sana}, {Le Bouquin}, {Perets},
  {Bodensteiner}, {Igoshev}, {Banyard}, {Mahy}, {M{\'e}rand}, \&
  {Ram{\'i}rez-Agudelo}}]{Frost2025}
{Frost}, A.~J., {Sana}, H., {Le Bouquin}, J.-B., {et~al.} 2025, A\&A, 701, A171

\bibitem[{{Gaia Collaboration} {et~al.}(2023){Gaia Collaboration}, {Vallenari},
  {Brown}, {et~al.}}]{Gaia2023DR3}
{Gaia Collaboration}, {Vallenari}, A., {Brown}, A.~G.~A., {et~al.} 2023, A\&A,
  674, A1

\bibitem[{{Giuricin} {et~al.}(1984){Giuricin}, {Mardirossian}, \&
  {Mezzetti}}]{Giuricin1984}
{Giuricin}, G., {Mardirossian}, F., \& {Mezzetti}, M. 1984, A\&A, 134, 365

\bibitem[{{G{\l}owacki} {et~al.}(2024){G{\l}owacki}, {Soszy{\'n}ski},
  {Udalski}, {Szyma{\'n}ski}, {Skowron}, {Skowron}, {Mr{\'o}z}, {Pietrukowicz},
  {Poleski}, {Koz{\l}owski}, {Iwanek}, {Wrona}, {Ulaczyk}, {Rybicki},
  {Gromadzki}, {Mr{\'o}z}, \& {Urbanowicz}}]{Glowacki2024}
{G{\l}owacki}, M., {Soszy{\'n}ski}, I., {Udalski}, A., {et~al.} 2024, Acta
  Astron., 74, 241

\bibitem[{{G{\"o}tberg} {et~al.}(2020){G{\"o}tberg}, {de Mink}, {McQuinn},
  {Zapartas}, {Groh}, \& {Norman}}]{Gotberg2020}
{G{\"o}tberg}, Y., {de Mink}, S.~E., {McQuinn}, M., {et~al.} 2020, A\&A, 634,
  A134

\bibitem[{{Graczyk} {et~al.}(2020){Graczyk}, {Pietrzy{\'n}ski}, {Thompson},
  {et~al.}}]{Graczyk2020}
{Graczyk}, D., {Pietrzy{\'n}ski}, G., {Thompson}, I.~B., {et~al.} 2020, ApJ,
  904, 13

\bibitem[{{Gray}(2005)}]{Gray2005}
{Gray}, D.~F. 2005, {The Observation and Analysis of Stellar Photospheres}, 3rd
  edn. (Cambridge University Press)

\bibitem[{{Harris} {et~al.}(2020){Harris}, {Millman}, {van der Walt},
  {Gommers}, {Virtanen}, {Cournapeau}, {Wieser}, {Taylor}, {Berg}, {Smith},
  {et~al.}}]{Harris2020numpy}
{Harris}, C.~R., {Millman}, K.~J., {van der Walt}, S.~J., {et~al.} 2020,
  Nature, 585, 357

\bibitem[{{Hastings} {et~al.}(2021){Hastings}, {Langer}, {Wang},
  {Schootemeijer}, \& {Milone}}]{Hastings2021}
{Hastings}, B., {Langer}, N., {Wang}, C., {Schootemeijer}, A., \& {Milone},
  A.~P. 2021, A\&A, 653, A144

\bibitem[{{Hilditch} {et~al.}(2005){Hilditch}, {Howarth}, \&
  {Harries}}]{Hilditch2005}
{Hilditch}, R.~W., {Howarth}, I.~D., \& {Harries}, T.~J. 2005, MNRAS, 357, 304

\bibitem[{{Holgado} {et~al.}(2025){Holgado}, {Ma{\'\i}z Apell{\'a}niz}, \&
  {Gamen}}]{Holgado2025}
{Holgado}, G., {Ma{\'\i}z Apell{\'a}niz}, J., \& {Gamen}, R.~C. 2025, \aap,
  701, A246

\bibitem[{{Holgado} {et~al.}(2022){Holgado}, {Sim{\'o}n-D{\'i}az}, {Herrero},
  \& {Barb{\'a}}}]{Holgado2022}
{Holgado}, G., {Sim{\'o}n-D{\'i}az}, S., {Herrero}, A., \& {Barb{\'a}}, R.~H.
  2022, A\&A, 665, A150

\bibitem[{{Humphreys} \& {Davidson}(1979)}]{HumphreysDavidson1979}
{Humphreys}, R.~M. \& {Davidson}, K. 1979, ApJ, 232, 409

\bibitem[{{Hunter}(2007)}]{Hunter2007matplotlib}
{Hunter}, J.~D. 2007, Computing in Science \& Engineering, 9, 90

\bibitem[{{Hurley} {et~al.}(2002){Hurley}, {Tout}, \& {Pols}}]{Hurley2002}
{Hurley}, J.~R., {Tout}, C.~A., \& {Pols}, O.~R. 2002, MNRAS, 329, 897

\bibitem[{{Janssens} {et~al.}(2022){Janssens}, {Shenar}, {Sana}, {Faigler},
  {Langer}, {Marchant}, {Mazeh}, {Sch{\"u}rmann}, \& {Shahaf}}]{Janssens2022}
{Janssens}, S., {Shenar}, T., {Sana}, H., {et~al.} 2022, A\&A, 658, A129

\bibitem[{{Kass} \& {Raftery}(1995)}]{KassRaftery1995}
{Kass}, R.~E. \& {Raftery}, A.~E. 1995, Journal of the American Statistical
  Association, 90, 773

\bibitem[{{Kippenhahn} \& {Weigert}(1967)}]{Kippenhahn1967}
{Kippenhahn}, R. \& {Weigert}, A. 1967, \zap, 65, 251

\bibitem[{{Klement} {et~al.}(2025){Klement}, {Rivinius}, {Baade}, {M{\'e}rand},
  {Bodensteiner}, {Frost}, {Sana}, {Shenar}, {Gies}, \&
  {Hadrava}}]{Klement2025}
{Klement}, R., {Rivinius}, T., {Baade}, D., {et~al.} 2025, A\&A, 694, A208

\bibitem[{{Klencki} {et~al.}(2022){Klencki}, {Istrate}, {Nelemans}, \&
  {Pols}}]{Klencki2022}
{Klencki}, J., {Istrate}, A., {Nelemans}, G., \& {Pols}, O. 2022, \aap, 662,
  A56

\bibitem[{{Kobulnicky} {et~al.}(2014){Kobulnicky}, {Kiminki}, {Lundquist},
  {et~al.}}]{Kobulnicky2014}
{Kobulnicky}, H.~A., {Kiminki}, D.~C., {Lundquist}, M.~J., {et~al.} 2014, ApJS,
  213, 34

\bibitem[{{Kostov} {et~al.}(2024){Kostov}, {Rappaport}, {Borkovits}, {Powell},
  {Gagliano}, {Omohundro}, {B{\'\i}r{\'o}}, {Moe}, {Howell}, {Mitnyan},
  {Clark}, {Kristiansen}, {Terentev}, {Schwengeler}, {P{\'a}l}, \&
  {Vanderburg}}]{Kostov2024}
{Kostov}, V.~B., {Rappaport}, S.~A., {Borkovits}, T., {et~al.} 2024, \apj, 974,
  25

\bibitem[{{Kramida} {et~al.}(2024){Kramida}, {Ralchenko}, {Reader}, \& {NIST
  ASD Team}}]{Kramida2024}
{Kramida}, A., {Ralchenko}, Y., {Reader}, J., \& {NIST ASD Team}. 2024, {NIST
  Atomic Spectra Database} (version 5.12), National Institute of Standards and
  Technology, Gaithersburg, MD. \url{https://physics.nist.gov/asd}

\bibitem[{{Langer}(2012)}]{Langer2012}
{Langer}, N. 2012, ARA\&A, 50, 107

\bibitem[{{Lanz} \& {Hubeny}(2003)}]{LanzHubeny2003}
{Lanz}, T. \& {Hubeny}, I. 2003, ApJS, 146, 417

\bibitem[{{Lanz} \& {Hubeny}(2007)}]{LanzHubeny2007}
{Lanz}, T. \& {Hubeny}, I. 2007, ApJS, 169, 83

\bibitem[{{Lennon} {et~al.}(2026){Lennon}, {Berlanas}, {Herrero}, {Britavskiy},
  {Dufton}, {Langer}, {Jin}, {Schootemeijer}, {Menon}, {Bestenlehner},
  {Crowther}, {Vink}, {Bodensteiner}, {Shenar}, {Deshmukh}, {Villase{\~n}or},
  {Patrick}, {Najarro}, {de Koter}, {Mahy}, {Bowman}, {Bobrick}, {Evans},
  {Gull}, {Holgado}, {Katabi}, {Kub{\'a}t}, {Marchant}, {Pauli}, {Pawlak},
  {Renzo}, {Rocha}, {Sander}, {Sayada}, {Sim{\'o}n-D{\'\i}az}, {Stoop},
  {Valli}, {Wang}, \& {Xu}}]{Lennon2026}
{Lennon}, D.~J., {Berlanas}, S.~R., {Herrero}, A., {et~al.} 2026, \aap, 707,
  A204

\bibitem[{{Lennon} {et~al.}(2024){Lennon}, {Dufton}, {Villase{\~n}or},
  {Langer}, {Evans}, {Sana}, \& {Taylor}}]{Lennon2024}
{Lennon}, D.~J., {Dufton}, P.~L., {Villase{\~n}or}, J.~I., {et~al.} 2024, A\&A,
  688, A141

\bibitem[{{Levenberg}(1944)}]{Levenberg1944}
{Levenberg}, K. 1944, Quarterly of Applied Mathematics, 2, 164

\bibitem[{{Lomb}(1976)}]{Lomb1976}
{Lomb}, N.~R. 1976, Ap\&SS, 39, 447

\bibitem[{{Lucy}(1968)}]{Lucy1968}
{Lucy}, L.~B. 1968, ApJ, 151, 1123

\bibitem[{{Lucy}(2013)}]{Lucy2013}
{Lucy}, L.~B. 2013, A\&A, 551, A47

\bibitem[{{Lucy} \& {Sweeney}(1971)}]{Lucy1971}
{Lucy}, L.~B. \& {Sweeney}, M.~A. 1971, AJ, 76, 544

\bibitem[{{Maeder} \& {Meynet}(2000)}]{Maeder2000}
{Maeder}, A. \& {Meynet}, G. 2000, ARA\&A, 38, 143

\bibitem[{{Mahy} {et~al.}(2020){Mahy}, {Almeida}, {Sana}, {et~al.}}]{Mahy2020}
{Mahy}, L., {Almeida}, L.~A., {Sana}, H., {et~al.} 2020, A\&A, 634, A119

\bibitem[{{Ma{\'\i}z Apell{\'a}niz} {et~al.}(2026){Ma{\'\i}z Apell{\'a}niz},
  {Gamen}, {Holgado}, {Rosu}, {Arias}, {Sim{\'o}n-D{\'\i}az}, {Pellerin},
  {Abdul-Masih}, {Madero Fuentes}, {Molina-Calzada}, \&
  {Barb{\'a}}}]{MaizApellaniz2026}
{Ma{\'\i}z Apell{\'a}niz}, J., {Gamen}, R.~C., {Holgado}, G., {et~al.} 2026,
  \aap, 713, A177

\bibitem[{{Ma{\'\i}z Apell{\'a}niz} {et~al.}(2019){Ma{\'\i}z Apell{\'a}niz},
  {Trigueros P{\'a}ez}, {Negueruela}, {Barb{\'a}}, {Sim{\'o}n-D{\'\i}az},
  {Lorenzo}, {Sota}, {Gamen}, {Fari{\~n}a}, {Salas}, {Caballero}, {Morrell},
  {Pellerin}, {Alfaro}, {Herrero}, {Arias}, \& {Marco}}]{MaizApellaniz2019}
{Ma{\'\i}z Apell{\'a}niz}, J., {Trigueros P{\'a}ez}, E., {Negueruela}, I.,
  {et~al.} 2019, \aap, 626, A20

\bibitem[{{Marchant} \& {Bodensteiner}(2024)}]{Marchant2024}
{Marchant}, P. \& {Bodensteiner}, J. 2024, ARA\&A, 62, 21

\bibitem[{{Marchant} {et~al.}(2016){Marchant}, {Langer}, {Podsiadlowski},
  {Tauris}, \& {Moriya}}]{Marchant2016}
{Marchant}, P., {Langer}, N., {Podsiadlowski}, P., {Tauris}, T.~M., \&
  {Moriya}, T.~J. 2016, A\&A, 588, A50

\bibitem[{{Mardling} \& {Aarseth}(2001)}]{MardlingAarseth2001}
{Mardling}, R.~A. \& {Aarseth}, S.~J. 2001, MNRAS, 321, 398

\bibitem[{{Marquardt}(1963)}]{Marquardt1963}
{Marquardt}, D.~W. 1963, Journal of the Society for Industrial and Applied
  Mathematics, 11, 431

\bibitem[{{Mayor} \& {Mazeh}(1987)}]{MayorMazeh1987}
{Mayor}, M. \& {Mazeh}, T. 1987, \aap, 171, 157

\bibitem[{{McKinney}(2010)}]{McKinney2010pandas}
{McKinney}, W. 2010, in Proceedings of the 9th Python in Science Conference,
  ed. S.~{van der Walt} \& J.~{Millman}, 56--61

\bibitem[{{Menon} {et~al.}(2021){Menon}, {Langer}, {de Mink}, {Justham}, {Sen},
  {Sz{\'e}csi}, {de Koter}, {Abdul-Masih}, {Sana}, {Mahy}, \&
  {Marchant}}]{Menon2021}
{Menon}, A., {Langer}, N., {de Mink}, S.~E., {et~al.} 2021, MNRAS, 507, 5013

\bibitem[{{Moe} \& {Di Stefano}(2013)}]{Moe2013}
{Moe}, M. \& {Di Stefano}, R. 2013, ApJ, 778, 95

\bibitem[{{Moe} \& {Di Stefano}(2017)}]{Moe2017}
{Moe}, M. \& {Di Stefano}, R. 2017, ApJS, 230, 15

\bibitem[{{Moe} {et~al.}(2019){Moe}, {Kratter}, \& {Badenes}}]{Moe2019}
{Moe}, M., {Kratter}, K.~M., \& {Badenes}, C. 2019, ApJ, 875, 61

\bibitem[{{Nardini} {et~al.}(2025){Nardini}, {Bodensteiner}, {Sana}, {Mahy},
  {Deshmukh}, \& {Bowman}}]{Nardini2025}
{Nardini}, F., {Bodensteiner}, J., {Sana}, H., {et~al.} 2025, MNRAS, 540, 2009

\bibitem[{{Newville} {et~al.}(2014){Newville}, {Stensitzki}, {Allen}, \&
  {Ingargiola}}]{lmfit}
{Newville}, M., {Stensitzki}, T., {Allen}, D.~B., \& {Ingargiola}, A. 2014,
  {LMFIT: Non-Linear Least-Square Minimization and Curve-Fitting for Python}

\bibitem[{{North} \& {Zahn}(2003)}]{North2003}
{North}, P. \& {Zahn}, J.-P. 2003, A\&A, 405, 677

\bibitem[{{Olivero} \& {Longbothum}(1977)}]{OliveroLongbothum1977}
{Olivero}, J.~J. \& {Longbothum}, R.~L. 1977, \jqsrt, 17, 233

\bibitem[{{Parkosidis} {et~al.}(2026{\natexlab{a}}){Parkosidis}, {Toonen},
  {Dosopoulou}, \& {Laplace}}]{Parkosidis2026a}
{Parkosidis}, A., {Toonen}, S., {Dosopoulou}, F., \& {Laplace}, E.
  2026{\natexlab{a}}, A\&A, 706, A79

\bibitem[{{Parkosidis} {et~al.}(2026{\natexlab{b}}){Parkosidis}, {Toonen},
  {Laplace}, \& {Dosopoulou}}]{Parkosidis2026b}
{Parkosidis}, A., {Toonen}, S., {Laplace}, E., \& {Dosopoulou}, F.
  2026{\natexlab{b}}, A\&A, 706, A357

\bibitem[{{Pasquini} {et~al.}(2002){Pasquini}, {Avila}, {Blecha},
  {et~al.}}]{Pasquini2002}
{Pasquini}, L., {Avila}, G., {Blecha}, A., {et~al.} 2002, The Messenger, 110, 1

\bibitem[{{Patrick} {et~al.}(2025){Patrick}, {Lennon}, {Najarro},
  {et~al.}}]{Patrick2025}
{Patrick}, L.~R., {Lennon}, D.~J., {Najarro}, F., {et~al.} 2025, A\&A, 698, A39

\bibitem[{{Ramachandran} {et~al.}(2019){Ramachandran}, {Hamann}, {Oskinova},
  {Gallagher}, {Hainich}, {Shenar}, {Sander}, {Todt}, \&
  {Fulmer}}]{Ramachandran2019}
{Ramachandran}, V., {Hamann}, W.-R., {Oskinova}, L.~M., {et~al.} 2019, A\&A,
  625, A104

\bibitem[{{Ramachandran} {et~al.}(2023){Ramachandran}, {Klencki}, {Sander},
  {Pauli}, {Shenar}, {Oskinova}, \& {Hamann}}]{Ramachandran2023}
{Ramachandran}, V., {Klencki}, J., {Sander}, A.~A.~C., {et~al.} 2023, A\&A,
  674, L12

\bibitem[{{Ram{\'\i}rez-Agudelo} {et~al.}(2015){Ram{\'\i}rez-Agudelo}, {Sana},
  {de Mink}, {H{\'e}nault-Brunet}, {de Koter}, {Langer}, {Tramper},
  {Gr{\"a}fener}, {Evans}, {Vink}, {Dufton}, \& {Taylor}}]{Ramirez-Agudelo2015}
{Ram{\'\i}rez-Agudelo}, O.~H., {Sana}, H., {de Mink}, S.~E., {et~al.} 2015,
  \aap, 580, A92

\bibitem[{{Renzo} \& {G{\"o}tberg}(2021)}]{Renzo2021}
{Renzo}, M. \& {G{\"o}tberg}, Y. 2021, ApJ, 923, 277

\bibitem[{{Rivinius} \& {Klement}(2024)}]{RiviniusKlement2024}
{Rivinius}, T. \& {Klement}, R. 2024, {Classical Be stars} (Elsevier)

\bibitem[{{Rocha} {et~al.}(2025){Rocha}, {Hur}, {Kalogera}, {Gossage}, {Sun},
  {Doctor}, {Andrews}, {Bavera}, {Briel}, {Fragos}, {Kovlakas}, {Kruckow},
  {Misra}, {Xing}, \& {Zapartas}}]{Rocha2025}
{Rocha}, K.~A., {Hur}, R., {Kalogera}, V., {et~al.} 2025, \apj, 983, 39

\bibitem[{{Russell} \& {Dopita}(1992)}]{Russell1992}
{Russell}, S.~C. \& {Dopita}, M.~A. 1992, ApJ, 384, 508

\bibitem[{{Sana} {et~al.}(2013){Sana}, {de Koter}, {de Mink},
  {et~al.}}]{Sana2013}
{Sana}, H., {de Koter}, A., {de Mink}, S.~E., {et~al.} 2013, A\&A, 550, A107

\bibitem[{{Sana} {et~al.}(2012){Sana}, {de Mink}, {de Koter}, {Langer},
  {Evans}, {Gieles}, {Gosset}, {Izzard}, {Le Bouquin}, \&
  {Schneider}}]{Sana2012Science}
{Sana}, H., {de Mink}, S.~E., {de Koter}, A., {et~al.} 2012, Science, 337, 444

\bibitem[{{Sana} {et~al.}(2014){Sana}, {Le Bouquin}, {Lacour},
  {et~al.}}]{Sana2014}
{Sana}, H., {Le Bouquin}, J.-B., {Lacour}, S., {et~al.} 2014, ApJS, 215, 15

\bibitem[{{Sana} {et~al.}(2025){Sana}, {Shenar}, {Bodensteiner},
  {et~al.}}]{Sana2025bloem}
{Sana}, H., {Shenar}, T., {Bodensteiner}, J., {et~al.} 2025, Nature Astronomy,
  9, 1337

\bibitem[{{Sana} \& {Vrancken}(2025)}]{SanaVrancken2025}
{Sana}, H. \& {Vrancken}, J. 2025, {Observing Binaries} (Elsevier)

\bibitem[{{Scargle}(1982)}]{Scargle1982}
{Scargle}, J.~D. 1982, ApJ, 263, 835

\bibitem[{{Schneider}(2026)}]{Schneider2025mergers}
{Schneider}, F.~R.~N. 2026, ARA\&A, 64, 629

\bibitem[{{Schootemeijer} {et~al.}(2019){Schootemeijer}, {Langer}, {Grin}, \&
  {Wang}}]{Schootemeijer2019}
{Schootemeijer}, A., {Langer}, N., {Grin}, N.~J., \& {Wang}, C. 2019, A\&A,
  625, A132

\bibitem[{{Sch{\"u}rmann} {et~al.}(2025){Sch{\"u}rmann}, {Xu}, {Langer},
  {Lennon}, {Kruckow}, {Antoniadis}, {Haberl}, {Herrero}, {Kramer},
  {Schootemeijer}, {Shenar}, {Tauris}, \& {Wang}}]{Schuermann2025}
{Sch{\"u}rmann}, C., {Xu}, X.-T., {Langer}, N., {et~al.} 2025, \aap, 704, A219

\bibitem[{{Sen} {et~al.}(2022){Sen}, {Langer}, {Marchant}, {Menon}, {de Mink},
  {Schootemeijer}, {Sch{\"u}rmann}, {Mahy}, {Hastings}, {Nathaniel}, {Sana},
  {Wang}, \& {Xu}}]{Sen2022}
{Sen}, K., {Langer}, N., {Marchant}, P., {et~al.} 2022, A\&A, 659, A98

\bibitem[{{Shenar} {et~al.}(2020){Shenar}, {Bodensteiner}, {Abdul-Masih},
  {Fabry}, {Mahy}, {Marchant}, {Banyard}, {et~al.}}]{Shenar2020}
{Shenar}, T., {Bodensteiner}, J., {Abdul-Masih}, M., {et~al.} 2020, A\&A, 639,
  L6

\bibitem[{{Shenar} {et~al.}(2026){Shenar}, {Bodensteiner}, {Abdul-Masih},
  {et~al.}}]{Shenar2026}
{Shenar}, T., {Bodensteiner}, J., {Abdul-Masih}, M., {et~al.} 2026, The
  Messenger, 196, 15

\bibitem[{{Shenar} {et~al.}(2024){Shenar}, {Bodensteiner}, {Sana},
  {et~al.}}]{Shenar2024}
{Shenar}, T., {Bodensteiner}, J., {Sana}, H., {et~al.} 2024, A\&A, 690, A289

\bibitem[{{Smartt}(2009)}]{Smartt2009}
{Smartt}, S.~J. 2009, ARA\&A, 47, 63

\bibitem[{{Sota} {et~al.}(2014){Sota}, {Ma{\'\i}z Apell{\'a}niz}, {Morrell},
  {Barb{\'a}}, {Walborn}, {Gamen}, {Arias}, \& {Alfaro}}]{Sota2014}
{Sota}, A., {Ma{\'\i}z Apell{\'a}niz}, J., {Morrell}, N.~I., {et~al.} 2014,
  ApJS, 211, 10

\bibitem[{{Stellingwerf}(1978)}]{Stellingwerf1978}
{Stellingwerf}, R.~F. 1978, ApJ, 224, 953

\bibitem[{{Storn} \& {Price}(1997)}]{StornPrice1997}
{Storn}, R. \& {Price}, K. 1997, Journal of Global Optimization, 11, 341

\bibitem[{{Sz{\'e}kely} {et~al.}(2007){Sz{\'e}kely}, {Rizzo}, \&
  {Bakirov}}]{Szekely2007}
{Sz{\'e}kely}, G.~J., {Rizzo}, M.~L., \& {Bakirov}, N.~K. 2007, The Annals of
  Statistics, 35, 2769

\bibitem[{{Trotta}(2007)}]{Trotta2007}
{Trotta}, R. 2007, MNRAS, 378, 72

\bibitem[{{Udalski} {et~al.}(2015){Udalski}, {Szyma{\'n}ski}, \&
  {Szyma{\'n}ski}}]{Udalski2015OGLE}
{Udalski}, A., {Szyma{\'n}ski}, M.~K., \& {Szyma{\'n}ski}, G. 2015, Acta
  Astron., 65, 1

\bibitem[{{Vandersnickt} \& {Fabry}(2025)}]{VandersnicktFabry2025}
{Vandersnickt}, J. \& {Fabry}, M. 2025, A\&A, 695, A223

\bibitem[{{Villase{\~n}or} {et~al.}(2025){Villase{\~n}or}, {Sana}, {Mahy},
  {et~al.}}]{Villasenor2025}
{Villase{\~n}or}, J.~I., {Sana}, H., {Mahy}, L., {et~al.} 2025, A\&A, 698, A41

\bibitem[{{Villase{\~n}or} {et~al.}(2021){Villase{\~n}or}, {Taylor}, {Evans},
  {et~al.}}]{Villasenor2021}
{Villase{\~n}or}, J.~I., {Taylor}, W.~D., {Evans}, C.~J., {et~al.} 2021, MNRAS,
  507, 5348

\bibitem[{{Vink} {et~al.}(2001){Vink}, {de Koter}, \& {Lamers}}]{Vink2001}
{Vink}, J.~S., {de Koter}, A., \& {Lamers}, H.~J.~G.~L.~M. 2001, A\&A, 369, 574

\bibitem[{{Virtanen} {et~al.}(2020){Virtanen}, {Gommers}, {Oliphant},
  {Haberland}, {Reddy}, {Cournapeau}, {Burovski}, {Peterson}, {Weckesser},
  {Bright}, {et~al.}}]{Virtanen2020scipy}
{Virtanen}, P., {Gommers}, R., {Oliphant}, T.~E., {et~al.} 2020, Nature
  Methods, 17, 261

\bibitem[{{Wales} \& {Doye}(1997)}]{Wales1997}
{Wales}, D.~J. \& {Doye}, J.~P.~K. 1997, Journal of Physical Chemistry A, 101,
  5111

\bibitem[{{Wang} {et~al.}(2022){Wang}, {Langer}, {Schootemeijer}, {Milone},
  {Hastings}, {Xu}, {Bodensteiner}, {Sana}, {Castro}, {Lennon}, {Marchant}, {de
  Koter}, \& {de Mink}}]{Wang2022}
{Wang}, C., {Langer}, N., {Schootemeijer}, A., {et~al.} 2022, Nature Astronomy,
  6, 480

\bibitem[{{Woosley} {et~al.}(2002){Woosley}, {Heger}, \&
  {Weaver}}]{Woosley2002}
{Woosley}, S.~E., {Heger}, A., \& {Weaver}, T.~A. 2002, Reviews of Modern
  Physics, 74, 1015

\bibitem[{{Xu} {et~al.}(2025){Xu}, {Sch{\"u}rmann}, {Langer}, {Wang},
  {Schootemeijer}, {Shenar}, {Ercolino}, {Haberl}, {Hastings}, {Jin}, {Kramer},
  {Lennon}, {Marchant}, {Sen}, {Tauris}, \& {de Mink}}]{Xu2025}
{Xu}, X.-T., {Sch{\"u}rmann}, C., {Langer}, N., {et~al.} 2025, \aap, 704, A218

\bibitem[{{Zahn}(1975)}]{Zahn1975}
{Zahn}, J.-P. 1975, A\&A, 41, 329

\bibitem[{{Zahn}(1977)}]{Zahn1977}
{Zahn}, J.-P. 1977, A\&A, 57, 383

\bibitem[{{Zucker}(2018)}]{Zucker2018}
{Zucker}, S. 2018, MNRAS, 474, L86

\end{thebibliography}

\appendix

\raggedbottom
\setlength{\intextsep}{6pt plus 2pt minus 2pt}
\setlength{\textfloatsep}{8pt plus 2pt minus 2pt}
\setlength{\floatsep}{6pt plus 2pt minus 2pt}
\FloatBarrier
\onecolumn
\section{Orbital parameter tables}
\label{append:tables}

\begin{longtable}{lllllrlrl}
\caption{Properties of the 74 SB2 systems identified in the B-type sample. Columns: BLOeM field-star identifier; Gaia DR3 source identifier \citep{Gaia2023DR3}; right ascension and declination (J2000); spectral type of the primary; apparent $G$-band magnitude from Gaia DR3 \citep{Gaia2023DR3}; orbital period from our RV solution; photometric period from OGLE-IV \citep{Glowacki2024}; notes on eclipsing binary type and multiplicity (see table notes).}
\label{tab:sb2_list} \\
\toprule
\multicolumn{1}{c}{BLOeM ID} & \multicolumn{1}{c}{Gaia DR3} & \multicolumn{1}{c}{RA (J2000)} & \multicolumn{1}{c}{Dec (J2000)} & \multicolumn{1}{c}{SpT$_1$} & \multicolumn{1}{c}{$G$} & \multicolumn{1}{c}{$P$} & \multicolumn{1}{c}{$P_{\rm OGLE}$} & \multicolumn{1}{c}{Notes} \\
 &  & \multicolumn{1}{c}{(h\,m\,s)} & \multicolumn{1}{c}{($^\circ$\,$'$\,$''$)} &  & \multicolumn{1}{c}{(mag)} & \multicolumn{1}{c}{(d)} & \multicolumn{1}{c}{(d)} &  \\
\midrule
\endfirsthead
\multicolumn{9}{c}{\tablename\ \thetable{} -- \textit{continued}} \\
\toprule
\multicolumn{1}{c}{BLOeM ID} & \multicolumn{1}{c}{Gaia DR3} & \multicolumn{1}{c}{RA (J2000)} & \multicolumn{1}{c}{Dec (J2000)} & \multicolumn{1}{c}{SpT$_1$} & \multicolumn{1}{c}{$G$} & \multicolumn{1}{c}{$P$} & \multicolumn{1}{c}{$P_{\rm OGLE}$} & \multicolumn{1}{c}{Notes} \\
 &  & \multicolumn{1}{c}{(h\,m\,s)} & \multicolumn{1}{c}{($^\circ$\,$'$\,$''$)} &  & \multicolumn{1}{c}{(mag)} & \multicolumn{1}{c}{(d)} & \multicolumn{1}{c}{(d)} &  \\
\midrule
\endhead
\bottomrule
\endfoot
\bottomrule
\multicolumn{9}{p{0.95\textwidth}}{\footnotesize\textbf{Notes.} A colon (:) denotes uncertain spectral classification; ``neb'' denotes nebular contamination in the spectrum. OGLE-IV classification of the binary from its light curve \citep{Glowacki2024}: NC = non-contact eclipsing binary, that is, a detached (both stars within their Roche lobes) or semi-detached (one star filling its Roche lobe) system; ELL = ellipsoidal variable; C = contact binary. T = tertiary companion detected via systemic velocity modulation; T$_{\rm s}$ = stationary third light detected in spectral decomposition; SB3 = triple-lined system; SB3? = possible triple, suggested by elevated residuals in our SB2 fit (Sect.~\ref{subsec:higher_order}); 2+2 = probable 2+2 quadruple (Sect.~\ref{subsec:higher_order}). Gaia DR3 source\_id from \citet{Gaia2023DR3}. $P_{\rm OGLE}$ is the photometric period from the OGLE-IV catalogue of eclipsing and ellipsoidal binary stars in the Magellanic Clouds \citep{Glowacki2024}; blank for systems without OGLE counterpart.} \\
\endlastfoot
1-037 & \scriptsize 4690506300487960576 & 01 02 25.6 & $-$72 07 44.7 & B1.5 III & 15.44 & $4.987$ & $4.9872694$ & NC \\
1-055 & \scriptsize 4690513516034604032 & 01 02 56.6 & $-$72 01 09.9 & B1.5 III-II & 14.93 & $3.034$ & $3.0342275$ & ELL \\
1-069 & \scriptsize 4690514134509862528 & 01 03 19.0 & $-$71 59 31.4 & B0.7 III & 14.68 & $2.125$ & $2.1245354$ & ELL \\
1-083 & \scriptsize 4690512760120397312 & 01 03 34.8 & $-$72 03 08.1 & B0.5: V: neb & 14.39 & \ldots & \ldots &  \\
1-088 & \scriptsize 4690508258994548352 & 01 03 42.5 & $-$72 07 35.2 & B1.5 III & 14.93 & $1.792$ & $1.7920569$ & ELL \\
2-006 & \scriptsize 4688981857676434816 & 00 50 13.9 & $-$72 37 04.8 & B1.5 III & 14.91 & \ldots & \ldots &  \\
2-023 & \scriptsize 4688978048081059712 & 00 51 04.3 & $-$72 39 53.5 & B2.5 III & 14.78 & $4.673$ & $4.6724714$ & ELL \\
2-052 & \scriptsize 4688967705795512448 & 00 51 50.1 & $-$72 39 23.1 & B0.5 V: & 13.93 & $3.821$ & $3.8210101$ & NC \\
2-064 & \scriptsize 4688966537564476288 & 00 52 19.3 & $-$72 41 52.2 & B1.5: V-III & 15.02 & $2.578$ & $2.5783263$ & NC \\
2-103 & \scriptsize 4688987256492902528 & 00 53 29.8 & $-$72 41 30.6 & B0.7 V: & 14.46 & $3.345$ & $3.3449619$ & ELL \\
3-020 & \scriptsize 4685849112841980928 & 00 47 05.0 & $-$73 16 59.7 & B0 III & 14.94 & $3.364$ & \ldots &  \\
3-034 & \scriptsize 4685943773959001984 & 00 47 36.1 & $-$73 14 44.3 & B0 III & 14.59 & $69.39$ & \ldots &  \\
3-048 & \scriptsize 4685926491006945536 & 00 47 56.6 & $-$73 23 34.2 & B0.5 III & 15.04 & $6.853$ & \ldots &  \\
3-067 & \scriptsize 4685948000207808384 & 00 48 34.8 & $-$73 06 53.1 & B0.2 IV & 14.80 & $2.000$ & $2.0004013$ & NC \\
3-072 & \scriptsize 4685943288573729920 & 00 48 38.1 & $-$73 13 54.3 & B1 III & 14.60 & \ldots & $2.4891304$ & NC \\
3-079 & \scriptsize 4685925936902711424 & 00 48 53.4 & $-$73 24 05.9 & B1.5 III & 14.66 & $2.939$ & $2.9392093$ & ELL \\
3-086 & \scriptsize 4685931267010164480 & 00 49 14.7 & $-$73 16 07.7 & B1 III: & 14.13 & $8.279$ & \ldots & T \\
4-005 & \scriptsize 4689016049958297600 & 00 57 46.5 & $-$72 12 45.1 & B1 III-II & 14.77 & $31.21$ & \ldots &  \\
4-009 & \scriptsize 4689014778648125824 & 00 58 07.5 & $-$72 15 48.2 & B2 III & 15.17 & $1.417$ & $1.4171275$ & NC, T$_{\rm s}$ \\
4-029 & \scriptsize 4689020070047305472 & 00 58 51.3 & $-$72 05 10.4 & B1.5 IV & 15.20 & $1.523$ & $1.5229771$ & NC \\
4-056 & \scriptsize 4690517742283562624 & 00 59 31.5 & $-$72 08 00.0 & B0 V: neb & 15.33 & $41.48$ & $41.4961506$ & NC \\
4-059 & \scriptsize 4690503689148323328 & 00 59 36.2 & $-$72 15 56.8 & B1: III: & 14.73 & $1.949$ & $1.9486952$ & NC \\
4-062 & \scriptsize 4688998973164819200 & 00 59 38.0 & $-$72 20 15.5 & B2: III: & 15.80 & $2.707$ & $2.7064396$ & ELL \\
4-081 & \scriptsize 4690503860946856832 & 01 00 16.6 & $-$72 13 20.3 & B0.2: V & 15.62 & $1.455$ & \ldots &  \\
4-092 & \scriptsize 4690518429478167680 & 01 00 44.6 & $-$72 03 48.6 & B2 III & 15.92 & $16.79$ & \ldots &  \\
4-095 & \scriptsize 4690505578937619712 & 01 00 52.1 & $-$72 07 05.8 & B2 III: & 15.90 & $1.574$ & $1.5739736$ & NC, SB3, 2+2 \\
5-002 & \scriptsize 4687504324519462528 & 01 03 38.8 & $-$72 13 51.3 & B2 IV & 15.49 & $2.061$ & $0.9177256$ & NC, 2+2 \\
5-013 & \scriptsize 4687487625684130688 & 01 04 29.9 & $-$72 23 29.5 & B2 III & 15.75 & $3.510$ & $3.5098011$ & NC \\
5-027 & \scriptsize 4687487282086698240 & 01 04 54.9 & $-$72 22 33.8 & B1.5 III: & 14.85 & $1.463$ & $1.4631710$ & ELL \\
5-030 & \scriptsize 4687501365297007232 & 01 05 01.5 & $-$72 15 09.9 & B1.5 III: & 15.11 & $2.638$ & $2.6383436$ & ELL \\
5-037 & \scriptsize 4687487144647743616 & 01 05 23.2 & $-$72 22 50.2 & B0.5 V: & 14.97 & $2.722$ & $2.7222938$ & ELL \\
5-057 & \scriptsize 4687488656476146432 & 01 05 53.2 & $-$72 20 50.3 & B1 III: & 14.82 & $14.20$ & \ldots & T \\
5-062 & \scriptsize 4687502640892163456 & 01 05 57.5 & $-$72 11 54.5 & B1.5 & 14.99 & \ldots & $1.4200153$ & NC \\
5-063 & \scriptsize 4687488690835887360 & 01 06 01.5 & $-$72 20 59.1 & B0 V: & 14.92 & $1.938$ & $1.9379976$ & ELL \\
5-080 & \scriptsize 4687485873337367936 & 01 06 32.4 & $-$72 22 06.0 & B2 III: & 15.34 & $1.442$ & $1.4423057$ & ELL \\
5-100 & \scriptsize 4687514048316067968 & 01 07 21.5 & $-$72 12 27.1 & B0 V & 14.61 & \ldots & $2.0448827$ & NC \\
5-111 & \scriptsize 4687508825635978752 & 01 07 51.6 & $-$72 19 13.5 & B2 III: & 15.70 & $1.017$ & $1.0172860$ & NC \\
6-010 & \scriptsize 4687158768612502528 & 01 13 38.9 & $-$73 22 37.0 & B2 IV: & 16.19 & $1.211$ & $1.2112687$ & NC \\
6-012 & \scriptsize 4687160280440940672 & 01 13 44.5 & $-$73 17 08.4 & B1 III neb & 15.49 & $4.114$ & \ldots & SB3? \\
6-016 & \scriptsize 4687160246081207680 & 01 13 54.8 & $-$73 17 43.7 & B0.5: IV neb & 15.15 & $1.077$ & $1.0770297$ & NC \\
6-026 & \scriptsize 4687159593246187136 & 01 14 23.2 & $-$73 18 23.7 & B1 III neb & 15.92 & $73.08$ & \ldots &  \\
6-036 & \scriptsize 4686408691230920448 & 01 14 53.4 & $-$73 20 40.6 & B0 V neb & 15.11 & $45.20$ & \ldots &  \\
6-037 & \scriptsize 4687159387087763968 & 01 14 56.8 & $-$73 19 08.2 & B2 III: neb & 15.82 & $0.6872$ & $0.6872262$ & ELL \\
6-038 & \scriptsize 4686408764233799168 & 01 14 57.2 & $-$73 19 52.4 & B2 IV: neb & 16.28 & $1.214$ & $1.2141434$ & NC \\
6-042 & \scriptsize 4686408729874061952 & 01 15 13.7 & $-$73 20 03.1 & B0.5 III & 14.40 & $11.37$ & \ldots &  \\
6-045 & \scriptsize 4687170966319428992 & 01 15 15.6 & $-$73 07 22.5 & B1 III-II & 14.80 & $5.024$ & \ldots &  \\
6-049 & \scriptsize 4687170588362310912 & 01 15 25.2 & $-$73 07 42.3 & B2 III: & 16.06 & $1.094$ & $1.0935119$ & NC \\
6-054 & \scriptsize 4686414429294260608 & 01 15 29.4 & $-$73 19 27.2 & B0.5 IV & 14.87 & \ldots & \ldots &  \\
6-055 & \scriptsize 4687166843150898304 & 01 15 31.1 & $-$73 11 49.7 & B2 III: & 16.28 & $1.544$ & $1.5437981$ & NC \\
6-061 & \scriptsize 4687166843150894208 & 01 15 33.8 & $-$73 11 36.4 & B0 V & 14.56 & $6.527$ & $6.5199997$ & NC, T$_{\rm s}$ \\
6-062 & \scriptsize 4686413505877718784 & 01 15 35.8 & $-$73 21 33.5 & B2 III-IV & 15.60 & $1.134$ & $1.1335100$ & NC, SB3 \\
6-071 & \scriptsize 4686414467950361344 & 01 15 46.3 & $-$73 19 34.9 & B1.5 III: & 14.87 & \ldots & \ldots &  \\
6-081 & \scriptsize 4686414566732495872 & 01 16 04.1 & $-$73 17 42.1 & B1.5 IV: & 15.73 & $2.535$ & \ldots &  \\
6-101 & \scriptsize 4687167873943001600 & 01 16 48.0 & $-$73 09 26.2 & B0 V & 15.50 & $61.86$ & \ldots &  \\
6-115 & \scriptsize 4686415842339856256 & 01 17 34.0 & $-$73 15 20.9 & B2 III-II & 15.22 & $2.734$ & $2.7345298$ & NC \\
7-016 & \scriptsize 4685991602725468800 & 00 58 08.4 & $-$72 35 51.5 & B1 III: & 15.66 & $78.78$ & \ldots &  \\
7-023 & \scriptsize 4685991705804639360 & 00 58 24.1 & $-$72 35 29.2 & B1.5 III-II & 15.68 & $1.380$ & $1.3801280$ & NC \\
7-032 & \scriptsize 4685975488004257920 & 00 58 44.5 & $-$72 41 51.2 & B2 III: & 15.97 & $0.9449$ & $0.9448795$ & NC, SB3? \\
7-054 & \scriptsize 4685975694162792448 & 00 59 28.6 & $-$72 43 47.6 & B2 III: & 15.49 & $1.099$ & $1.0987521$ & NC, SB3 \\
7-057 & \scriptsize 4685972391266444800 & 00 59 34.2 & $-$72 46 58.0 & B0 V & 14.18 & $1.123$ & $1.1230705$ & NC, T$_{\rm s}$ \\
7-060 & \scriptsize 4685972601786502784 & 00 59 37.3 & $-$72 46 09.2 & B2 III: & 15.55 & $2.722$ & $2.7221641$ & NC \\
7-095 & \scriptsize 4687473435111194240 & 01 01 18.9 & $-$72 43 33.2 & B1.5 III: & 15.73 & $25.63$ & \ldots &  \\
7-104 & \scriptsize 4687473366391708288 & 01 01 40.7 & $-$72 42 51.9 & B1.5 III: & 16.10 & $1.061$ & $1.0605613$ & ELL \\
8-015 & \scriptsize 4689075217413489408 & 00 51 48.8 & $-$72 08 06.1 & B0 V & 14.92 & $1.748$ & \ldots & SB3 \\
8-025 & \scriptsize 4689033023650128256 & 00 52 05.1 & $-$72 23 04.2 & B1.5 III & 15.53 & $4.276$ & $8.5517813$ & NC \\
8-038 & \scriptsize 4689074530194683520 & 00 52 25.3 & $-$72 07 37.9 & B2 III-II & 16.05 & $1.206$ & $1.2063985$ & NC \\
8-039 & \scriptsize 4689062435588998400 & 00 52 26.1 & $-$72 11 11.5 & B0 V & 15.14 & $5.831$ & \ldots &  \\
8-057 & \scriptsize 4689058071902087808 & 00 52 56.9 & $-$72 15 37.3 & B2 III: & 15.59 & $25.82$ & \ldots & T \\
8-079 & \scriptsize 4689058415499441280 & 00 53 27.4 & $-$72 14 34.1 & B1 III & 15.54 & $271.5$ & \ldots &  \\
8-080 & \scriptsize 4689058209341023104 & 00 53 29.1 & $-$72 15 07.5 & B2 III: & 15.76 & $6.814$ & $6.8113892$ & NC \\
8-093 & \scriptsize 4689063122783487872 & 00 53 55.4 & $-$72 10 11.0 & B1.5 III: & 15.40 & $2.689$ & \ldots &  \\
8-095 & \scriptsize 4689060099126312192 & 00 53 58.0 & $-$72 11 49.7 & B2 III: & 16.15 & $9.447$ & \ldots &  \\
8-104 & \scriptsize 4689011445751390848 & 00 54 16.0 & $-$72 18 45.3 & B1.5 III: & 15.39 & $3.204$ & \ldots &  \\
8-110 & \scriptsize 4689011445751392000 & 00 54 22.8 & $-$72 18 52.7 & B1 III: & 15.71 & $1.649$ & $1.6494067$ & NC \\
\end{longtable}

\footnotesize
\setlength{\tabcolsep}{4pt}
\setlength{\LTcapwidth}{\textwidth}
\begin{longtable}{lllllllll}
\caption{Orbital elements for the 67 solved SB2 systems.}
\label{tab:orbital_params} \\
\toprule
\multicolumn{1}{c}{BLOeM} & \multicolumn{1}{c}{$P$} & \multicolumn{1}{c}{$T_0$} & \multicolumn{1}{c}{$e$} & \multicolumn{1}{c}{$\omega$} & \multicolumn{1}{c}{$\gamma$} & \multicolumn{1}{c}{$K_1$} & \multicolumn{1}{c}{$K_2$} & \multicolumn{1}{c}{$\chi^2_{\rm red}$} \\
\multicolumn{1}{c}{ID} & \multicolumn{1}{c}{(d)} & \multicolumn{1}{c}{(MJD$'$)} &  & \multicolumn{1}{c}{($^\circ$)} & \multicolumn{1}{c}{(\kms)} & \multicolumn{1}{c}{(\kms)} & \multicolumn{1}{c}{(\kms)} &  \\
\midrule
\endfirsthead
\multicolumn{9}{c}{\tablename\ \thetable{} -- \textit{continued}} \\
\toprule
\multicolumn{1}{c}{BLOeM} & \multicolumn{1}{c}{$P$} & \multicolumn{1}{c}{$T_0$} & \multicolumn{1}{c}{$e$} & \multicolumn{1}{c}{$\omega$} & \multicolumn{1}{c}{$\gamma$} & \multicolumn{1}{c}{$K_1$} & \multicolumn{1}{c}{$K_2$} & \multicolumn{1}{c}{$\chi^2_{\rm red}$} \\
\multicolumn{1}{c}{ID} & \multicolumn{1}{c}{(d)} & \multicolumn{1}{c}{(MJD$'$)} &  & \multicolumn{1}{c}{($^\circ$)} & \multicolumn{1}{c}{(\kms)} & \multicolumn{1}{c}{(\kms)} & \multicolumn{1}{c}{(\kms)} &  \\
\midrule
\endhead
\bottomrule
\endfoot
\bottomrule
\multicolumn{9}{p{0.95\textwidth}}{\footnotesize\textbf{Notes.} Eccentricities listed as upper limits ($\leq$) denote systems consistent with circular orbits based on the Lucy--Sweeney test \citep{Lucy1971} or the Savage--Dickey density ratio (Sect.~\ref{subsubsec:lucy_sweeney}); for these systems, $\omega$ is fixed at $90^\circ$ by convention. For BLOeM~4-095 (adopted circular on photometric grounds) the tabulated solution remains blend-affected (Sect.~\ref{subsec:higher_order}). $T_0$ is the time of periastron passage; MJD$'$ = MJD $-$ 60\,000. $^{\dagger}$\,Tertiary companion detected; outer-orbit parameters are given in Table~\ref{tab:tertiary}. For these three systems $\chi^2_{\rm red}$ is that of the joint inner\,+\,outer fit. For BLOeM~4-056 and 8-079, fit with $\gamma_1 \neq \gamma_2$, the tabulated $\gamma$ is that of the better-constrained narrow-lined component ($\gamma_2$ and $\gamma_1$, respectively) (Sect.~\ref{subsubsec:PMT}). For BLOeM~3-086, the inner binary is single-lined; only $K_1$ is reported.} \\
\endlastfoot
1-037 & $4.98747 \pm 0.00020$ & $722.674^{+0.027}_{-0.024}$ & $0.378 \pm 0.032$ & $60.4 \pm 2.4$ & $170.3 \pm 1.5$ & $164.9 \pm 6.8$ & $196.3^{+9.1}_{-8.2}$ & $2.6$ \\
1-055 & $3.034310 \pm 0.000031$ & $223.3774 \pm 0.0043$ & $\leq 0.020$ & $90.0$ & $180.91 \pm 0.65$ & $59.5 \pm 1.7$ & $192.4 \pm 1.1$ & $1.8$ \\
1-069 & $2.124533 \pm 0.000044$ & $756.8303 \pm 0.0079$ & $\leq 0.050$ & $90.0$ & $173.5 \pm 1.4$ & $137.6 \pm 2.8$ & $145.3 \pm 3.0$ & $5.0$ \\
1-088 & $1.792041 \pm 0.000019$ & $723.3561 \pm 0.0036$ & $\leq 0.031$ & $90.0$ & $168.4 \pm 1.2$ & $107.2 \pm 2.1$ & $216.8 \pm 2.5$ & $2.7$ \\
2-023 & $4.67263 \pm 0.00012$ & $379.9215 \pm 0.0064$ & $\leq 0.025$ & $90.0$ & $153.4 \pm 1.1$ & $29.7 \pm 2.5$ & $217.5 \pm 1.7$ & $2.8$ \\
2-052 & $3.82088 \pm 0.00012$ & $625.0963 \pm 0.0074$ & $\leq 0.033$ & $90.0$ & $141.0 \pm 1.1$ & $47.8 \pm 2.0$ & $249.6 \pm 2.0$ & $4.5$ \\
2-064 & $2.578254 \pm 0.000041$ & $421.7963 \pm 0.0041$ & $\leq 0.012$ & $90.0$ & $145.2 \pm 1.3$ & $123.4 \pm 2.3$ & $279.9 \pm 2.4$ & $2.6$ \\
2-103 & $3.344930 \pm 0.000065$ & $293.7825 \pm 0.0059$ & $\leq 0.030$ & $90.0$ & $144.0^{+1.0}_{-1.1}$ & $97.5 \pm 2.6$ & $203.4 \pm 1.6$ & $2.8$ \\
3-020 & $3.364051 \pm 0.000042$ & $677.1675 \pm 0.0035$ & $\leq 0.023$ & $90.0$ & $121.42^{+0.39}_{-0.35}$ & $86.55 \pm 0.47$ & $126.9 \pm 2.3$ & $2.0$ \\
3-034 & $69.391 \pm 0.024$ & $588.02 \pm 0.44$ & $0.317 \pm 0.019$ & $103.9 \pm 3.5$ & $153.33 \pm 0.50$ & $38.26^{+0.94}_{-0.85}$ & $65.8 \pm 1.4$ & $1.6$ \\
3-048 & $6.85309 \pm 0.00043$ & $1033.971 \pm 0.045$ & $0.3229 \pm 0.0095$ & $217.4 \pm 2.2$ & $157.66 \pm 0.75$ & $104.4 \pm 1.5$ & $113.7 \pm 1.5$ & $2.9$ \\
3-067 & $2.000404 \pm 0.000030$ & $232.854^{+0.054}_{-0.060}$ & $0.057^{+0.015}_{-0.020}$ & $4^{+10}_{-11}$ & $137.8 \pm 1.7$ & $135.3 \pm 4.6$ & $257.7 \pm 6.5$ & $3.4$ \\
3-079 & $2.939252 \pm 0.000043$ & $889.6053 \pm 0.0061$ & $\leq 0.024$ & $90.0$ & $131.99 \pm 0.59$ & $97.5 \pm 1.1$ & $105.7 \pm 1.2$ & $2.7$ \\
3-086$^{\dagger}$ & $8.27885 \pm 0.00046$ & $548.42 \pm 0.18$ & $0.084^{+0.010}_{-0.012}$ & $127.7 \pm 8.1$ & $99.90 \pm 0.84$ & $111.8 \pm 1.2$ & \ldots & $5.4$ \\
4-005 & $31.2097 \pm 0.0050$ & $668.73 \pm 0.11$ & $0.435 \pm 0.010$ & $286.8 \pm 1.5$ & $151.96 \pm 0.61$ & $100.7 \pm 1.7$ & $103.3 \pm 1.7$ & $2.6$ \\
4-009 & $1.417184 \pm 0.000025$ & $692.4851 \pm 0.0051$ & $\leq 0.091$ & $90.0$ & $158.0 \pm 2.8$ & $205.0 \pm 4.0$ & $259.7 \pm 7.5$ & $3.2$ \\
4-029 & $1.522919 \pm 0.000043$ & $1025.158 \pm 0.015$ & $\leq 0.096$ & $90.0$ & $156.7 \pm 2.9$ & $86.0 \pm 5.0$ & $248.4 \pm 5.8$ & $4.2$ \\
4-056 & $41.485 \pm 0.010$ & $134.47 \pm 0.85$ & $0.0639^{+0.0084}_{-0.0076}$ & $56.4 \pm 7.2$ & $143.49 \pm 0.64$ & $46.0 \pm 6.4$ & $116.61 \pm 0.87$ & $0.8$ \\
4-059 & $1.948632 \pm 0.000028$ & $264.6139 \pm 0.0054$ & $\leq 0.029$ & $90.0$ & $168.3 \pm 1.4$ & $141.5 \pm 2.4$ & $265.9 \pm 2.6$ & $8.0$ \\
4-062 & $2.706521 \pm 0.000055$ & $739.2608 \pm 0.0059$ & $\leq 0.030$ & $90.0$ & $177.1 \pm 1.4$ & $93.3 \pm 2.8$ & $242.9 \pm 2.4$ & $2.8$ \\
4-081 & $1.455483 \pm 0.000014$ & $250.6779 \pm 0.0031$ & $\leq 0.016$ & $90.0$ & $176.69 \pm 0.74$ & $94.2 \pm 1.4$ & $163.9 \pm 1.2$ & $1.5$ \\
4-092 & $16.7865 \pm 0.0039$ & $271.25 \pm 0.46$ & $0.139 \pm 0.020$ & $170^{+10}_{-12}$ & $148.6 \pm 1.3$ & $82.6 \pm 2.8$ & $92.5 \pm 2.8$ & $3.9$ \\
4-095 & $1.573902 \pm 0.000063$ & $400.686 \pm 0.011$ & $\leq 0.202$ & $90.0$ & $157.9 \pm 5.6$ & $141 \pm 12$ & $247 \pm 12$ & $15.3$ \\
5-002 & $2.06085^{+0.00015}_{-0.00017}$ & $244.833 \pm 0.021$ & $\leq 0.100$ & $90.0$ & $133.4 \pm 3.6$ & $134.0 \pm 7.5$ & $136.9 \pm 6.2$ & $4.8$ \\
5-013 & $3.509850 \pm 0.000095$ & $276.8913 \pm 0.0095$ & $\leq 0.029$ & $90.0$ & $153.1 \pm 1.3$ & $94.3 \pm 2.5$ & $227.7 \pm 2.5$ & $5.4$ \\
5-027 & $1.463191 \pm 0.000018$ & $236.0653 \pm 0.0054$ & $\leq 0.037$ & $90.0$ & $145.08 \pm 0.74$ & $60.5 \pm 1.0$ & $164.6 \pm 1.9$ & $1.5$ \\
5-030 & $2.638442 \pm 0.000090$ & $234.617 \pm 0.013$ & $\leq 0.087$ & $90.0$ & $156.7 \pm 1.6$ & $43.1 \pm 2.9$ & $145.1 \pm 3.2$ & $5.8$ \\
5-037 & $2.722259 \pm 0.000040$ & $864.112 \pm 0.038$ & $0.085^{+0.010}_{-0.012}$ & $183^{+350}_{-5}$ & $122.81 \pm 0.58$ & $59.6 \pm 1.2$ & $123.7 \pm 1.6$ & $2.4$ \\
5-057$^{\dagger}$ & $14.1967 \pm 0.0023$ & $529.66 \pm 0.52$ & $0.051 \pm 0.014$ & $101 \pm 13$ & $121.0^{+1.6}_{-1.4}$ & $97.0 \pm 1.5$ & $133.9 \pm 3.0$ & $3.7$ \\
5-063 & $1.937997 \pm 0.000019$ & $756.4104 \pm 0.0038$ & $\leq 0.011$ & $90.0$ & $148.99 \pm 0.71$ & $177.1 \pm 1.2$ & $219.1 \pm 1.5$ & $2.2$ \\
5-080 & $1.442307 \pm 0.000016$ & $881.2973 \pm 0.0047$ & $\leq 0.033$ & $90.0$ & $138.9 \pm 1.3$ & $129.1 \pm 2.2$ & $216.9 \pm 2.3$ & $3.5$ \\
5-111 & $1.0172861 \pm 0.0000054$ & $259.7118 \pm 0.0020$ & $\leq 0.025$ & $90.0$ & $139.9 \pm 1.3$ & $176.0 \pm 2.2$ & $308.6 \pm 3.5$ & $1.5$ \\
6-010 & $1.211227 \pm 0.000025$ & $490.6171 \pm 0.0056$ & $\leq 0.050$ & $90.0$ & $161.9 \pm 2.9$ & $110.1 \pm 5.7$ & $164.0 \pm 4.7$ & $3.2$ \\
6-012 & $4.11367 \pm 0.00055$ & $749.507 \pm 0.034$ & $\leq 0.128$ & $90.0$ & $179.6 \pm 2.9$ & $81.9 \pm 5.6$ & $89.9 \pm 6.0$ & $15.4$ \\
6-016 & $1.077002 \pm 0.000035$ & $259.065 \pm 0.011$ & $\leq 0.225$ & $90.0$ & $169.0 \pm 5.0$ & $166 \pm 10$ & $172 \pm 10$ & $25.3$ \\
6-026 & $73.08 \pm 0.12$ & $520.0 \pm 1.1$ & $0.372 \pm 0.039$ & $55.3 \pm 6.7$ & $142.3 \pm 2.6$ & $79.5 \pm 4.8$ & $93.1 \pm 5.7$ & $5.1$ \\
6-036 & $45.199 \pm 0.031$ & $836.29 \pm 0.72$ & $0.142 \pm 0.015$ & $244.7 \pm 5.2$ & $181.87 \pm 0.51$ & $52.87 \pm 0.87$ & $57.13 \pm 0.86$ & $2.5$ \\
6-037 & $0.6872250 \pm 0.0000053$ & $1015.0353 \pm 0.0044$ & $\leq 0.073$ & $90.0$ & $171.3 \pm 2.1$ & $152.2 \pm 4.5$ & $170.1 \pm 4.7$ & $4.1$ \\
6-038 & $1.214054 \pm 0.000026$ & $452.8169 \pm 0.0055$ & $\leq 0.123$ & $90.0$ & $176.4 \pm 4.6$ & $245.3 \pm 9.0$ & $259.7 \pm 8.5$ & $5.6$ \\
6-042 & $11.3720 \pm 0.0035$ & $293.81 \pm 0.11$ & $\leq 0.148$ & $90.0$ & $177.8 \pm 3.3$ & $128.7 \pm 6.4$ & $136.3 \pm 6.3$ & $19.0$ \\
6-045 & $5.02450 \pm 0.00017$ & $260.388 \pm 0.012$ & $\leq 0.040$ & $90.0$ & $175.42 \pm 0.58$ & $75.0 \pm 1.1$ & $80.9 \pm 1.1$ & $3.3$ \\
6-049 & $1.0935128 \pm 0.0000090$ & $459.2445 \pm 0.0023$ & $\leq 0.031$ & $90.0$ & $195.3 \pm 1.6$ & $188.2 \pm 2.7$ & $254.8 \pm 3.2$ & $1.5$ \\
6-055 & $1.543816 \pm 0.000025$ & $949.5183 \pm 0.0073$ & $\leq 0.071$ & $90.0$ & $176.4 \pm 2.6$ & $137.1 \pm 5.4$ & $266.3 \pm 5.3$ & $3.0$ \\
6-061 & $6.52670 \pm 0.00087$ & $990.644 \pm 0.098$ & $0.502 \pm 0.033$ & $233.4 \pm 2.4$ & $173.1 \pm 1.7$ & $119.7^{+6.7}_{-5.8}$ & $159.7 \pm 7.9$ & $4.6$ \\
6-062 & $1.133519 \pm 0.000016$ & $767.6377 \pm 0.0048$ & $\leq 0.042$ & $90.0$ & $168.2 \pm 2.7$ & $188.7 \pm 4.3$ & $278.6 \pm 5.8$ & $2.3$ \\
6-081 & $2.535006 \pm 0.000069$ & $300.719 \pm 0.024$ & $0.232 \pm 0.013$ & $113.1 \pm 3.4$ & $177.9 \pm 1.6$ & $181.3 \pm 3.2$ & $183.4 \pm 3.3$ & $2.7$ \\
6-101 & $61.860 \pm 0.047$ & $374.51^{+0.50}_{-0.55}$ & $0.542 \pm 0.030$ & $206.9 \pm 2.6$ & $175.3 \pm 1.2$ & $99.1^{+7.2}_{-6.3}$ & $105.1^{+7.6}_{-6.5}$ & $2.7$ \\
6-115 & $2.734442 \pm 0.000053$ & $934.96^{+0.11}_{-0.10}$ & $0.039^{+0.012}_{-0.010}$ & $185^{+332}_{-16}$ & $167.4 \pm 1.3$ & $103.1 \pm 2.3$ & $262.6 \pm 3.1$ & $3.4$ \\
7-016 & $78.78^{+0.26}_{-0.29}$ & $783.28 \pm 0.58$ & $0.628^{+0.053}_{-0.048}$ & $41.0 \pm 4.1$ & $165.5 \pm 1.0$ & $43.2 \pm 4.9$ & $70.0^{+5.9}_{-4.0}$ & $1.8$ \\
7-023 & $1.380121 \pm 0.000013$ & $246.1541 \pm 0.0037$ & $\leq 0.046$ & $90.0$ & $168.1 \pm 1.7$ & $139.9 \pm 3.5$ & $297.5 \pm 4.5$ & $2.2$ \\
7-032 & $0.944879 \pm 0.000032$ & $248.9166 \pm 0.0094$ & $\leq 0.151$ & $90.0$ & $171.9 \pm 4.5$ & $167.6 \pm 7.9$ & $168.5 \pm 8.2$ & $13.5$ \\
7-054 & $1.098766 \pm 0.000015$ & $246.8986 \pm 0.0042$ & $\leq 0.036$ & $90.0$ & $163.2 \pm 2.2$ & $223.1 \pm 3.7$ & $264.2 \pm 3.8$ & $2.3$ \\
7-057 & $1.123046 \pm 0.000015$ & $1038.4548 \pm 0.0072$ & $\leq 0.052$ & $90.0$ & $165.8 \pm 2.3$ & $143.2 \pm 4.0$ & $275.9 \pm 4.4$ & $4.2$ \\
7-060 & $2.722081 \pm 0.000076$ & $499.765 \pm 0.096$ & $0.063^{+0.017}_{-0.013}$ & $141 \pm 13$ & $158.2 \pm 1.4$ & $131.0 \pm 2.9$ & $175.4 \pm 3.0$ & $3.2$ \\
7-095 & $25.6273 \pm 0.0074$ & $236.980 \pm 0.097$ & $0.508 \pm 0.018$ & $219.2 \pm 2.1$ & $141.86 \pm 0.70$ & $58.7 \pm 1.4$ & $80.8 \pm 1.4$ & $2.1$ \\
7-104 & $1.060545 \pm 0.000011$ & $560.9106 \pm 0.0026$ & $\leq 0.018$ & $90.0$ & $168.1 \pm 1.3$ & $130.6 \pm 2.3$ & $181.0 \pm 2.4$ & $1.7$ \\
8-015 & $1.748342 \pm 0.000033$ & $284.8875 \pm 0.0066$ & $\leq 0.068$ & $90.0$ & $152.7 \pm 1.3$ & $74.4 \pm 2.6$ & $142.5 \pm 2.8$ & $2.9$ \\
8-025 & $4.27599 \pm 0.00020$ & $1024.193 \pm 0.049$ & $0.335 \pm 0.015$ & $104.5 \pm 3.0$ & $156.7 \pm 1.9$ & $188.4 \pm 4.3$ & $192.7 \pm 4.1$ & $4.2$ \\
8-038 & $1.2064006 \pm 0.0000055$ & $907.1150 \pm 0.0021$ & $\leq 0.030$ & $90.0$ & $162.52 \pm 0.75$ & $163.8 \pm 1.1$ & $306.8 \pm 3.2$ & $1.2$ \\
8-039 & $5.83050 \pm 0.00029$ & $312.795 \pm 0.066$ & $0.178 \pm 0.015$ & $163.3^{+3.8}_{-4.3}$ & $158.87 \pm 0.69$ & $68.5 \pm 1.6$ & $77.5 \pm 1.9$ & $2.7$ \\
8-057$^{\dagger}$ & $25.8216 \pm 0.0076$ & $542.07^{+0.85}_{-0.96}$ & $0.051^{+0.016}_{-0.014}$ & $66^{+12}_{-13}$ & $155.16 \pm 0.98$ & $69.6 \pm 1.2$ & $71.4 \pm 1.2$ & $3.5$ \\
8-079 & $271.5 \pm 2.4$ & $1116.0 \pm 7.5$ & $0.456 \pm 0.037$ & $267.8 \pm 8.0$ & $137.3 \pm 1.5$ & $31.24 \pm 0.82$ & $37.7 \pm 3.6$ & $0.7$ \\
8-080 & $6.81410 \pm 0.00059$ & $886.509 \pm 0.038$ & $\leq 0.015$ & $90.0$ & $135.3 \pm 1.3$ & $134.3 \pm 2.3$ & $171.5 \pm 2.5$ & $2.0$ \\
8-093 & $2.688956 \pm 0.000054$ & $250.5402 \pm 0.0074$ & $\leq 0.041$ & $90.0$ & $147.27 \pm 0.59$ & $46.6 \pm 1.2$ & $94.4 \pm 1.1$ & $5.3$ \\
8-095 & $9.44690 \pm 0.00094$ & $754.174 \pm 0.051$ & $0.458 \pm 0.017$ & $259.5 \pm 2.5$ & $155.4 \pm 1.2$ & $98.9 \pm 2.6$ & $104.8 \pm 2.6$ & $4.6$ \\
8-104 & $3.204380 \pm 0.000078$ & $914.927 \pm 0.011$ & $\leq 0.027$ & $90.0$ & $151.01 \pm 0.48$ & $56.38 \pm 0.77$ & $69.8 \pm 1.3$ & $1.9$ \\
8-110 & $1.649412 \pm 0.000013$ & $326.8987 \pm 0.0028$ & $\leq 0.028$ & $90.0$ & $128.9 \pm 1.2$ & $230.0 \pm 2.4$ & $231.1 \pm 2.4$ & $2.3$ \\
\end{longtable}

\small
\setlength{\tabcolsep}{6pt}
\setlength{\LTcapwidth}{\textwidth}
\begin{longtable}{lcccc}
\caption{Derived physical parameters for the 67 solved SB2 systems.}
\label{tab:derived_quantities} \\
\toprule
\multicolumn{1}{c}{BLOeM} & \multicolumn{1}{c}{$q$} & \multicolumn{1}{c}{$M_1 \sin^3 i$} & \multicolumn{1}{c}{$M_2 \sin^3 i$} & \multicolumn{1}{c}{$a \sin i$} \\
\multicolumn{1}{c}{ID} &  & \multicolumn{1}{c}{(\Msun)} & \multicolumn{1}{c}{(\Msun)} & \multicolumn{1}{c}{(au)} \\
\midrule
\endfirsthead
\multicolumn{5}{c}{\tablename\ \thetable{} -- \textit{continued}} \\
\toprule
\multicolumn{1}{c}{BLOeM} & \multicolumn{1}{c}{$q$} & \multicolumn{1}{c}{$M_1 \sin^3 i$} & \multicolumn{1}{c}{$M_2 \sin^3 i$} & \multicolumn{1}{c}{$a \sin i$} \\
\multicolumn{1}{c}{ID} &  & \multicolumn{1}{c}{(\Msun)} & \multicolumn{1}{c}{(\Msun)} & \multicolumn{1}{c}{(au)} \\
\midrule
\endhead
\bottomrule
\endfoot
\bottomrule
\multicolumn{5}{p{0.55\textwidth}}{\footnotesize\textbf{Notes.} Derived quantities are summarised from their own marginal posterior distributions. For skewed posteriors they are not exactly reproducible from the central values of Table~\ref{tab:orbital_params}. For BLOeM~3-086, the inner binary is single-lined; derived quantities are not available. BLOeM~4-095's quantities remain blend-affected (Sect.~\ref{subsec:higher_order}). $^{\dagger}$\,Tertiary companion detected.} \\
\endlastfoot
1-037 & $0.840 \pm 0.024$ & $10.49^{+0.96}_{-0.84}$ & $8.81^{+0.76}_{-0.68}$ & $0.1533 \pm 0.0042$ \\
1-055 & $0.3094 \pm 0.0089$ & $3.837 \pm 0.065$ & $1.187 \pm 0.038$ & $0.07026 \pm 0.00056$ \\
1-069 & $0.947 \pm 0.027$ & $2.560 \pm 0.091$ & $2.425 \pm 0.085$ & $0.05525 \pm 0.00080$ \\
1-088 & $0.494 \pm 0.011$ & $4.226 \pm 0.097$ & $2.089 \pm 0.058$ & $0.05337 \pm 0.00053$ \\
2-023 & $0.136 \pm 0.012$ & $6.43 \pm 0.16$ & $0.878 \pm 0.077$ & $0.1062 \pm 0.0013$ \\
2-052 & $0.1917 \pm 0.0083$ & $8.74 \pm 0.18$ & $1.674 \pm 0.078$ & $0.1044 \pm 0.0010$ \\
2-064 & $0.4410 \pm 0.0089$ & $12.15 \pm 0.22$ & $5.36 \pm 0.13$ & $0.09557 \pm 0.00078$ \\
2-103 & $0.479 \pm 0.013$ & $6.38 \pm 0.14$ & $3.06 \pm 0.10$ & $0.09250 \pm 0.00095$ \\
3-020 & $0.682 \pm 0.013$ & $2.015 \pm 0.058$ & $1.374 \pm 0.031$ & $0.06601 \pm 0.00073$ \\
3-034 & $0.582 \pm 0.017$ & $4.37 \pm 0.19$ & $2.54 \pm 0.10$ & $0.6294 \pm 0.0085$ \\
3-048 & $0.918 \pm 0.018$ & $3.26 \pm 0.10$ & $2.986 \pm 0.095$ & $0.1300 \pm 0.0013$ \\
3-067 & $0.525 \pm 0.016$ & $8.21 \pm 0.61$ & $4.31 \pm 0.35$ & $0.0721 \pm 0.0018$ \\
3-079 & $0.923 \pm 0.015$ & $1.328 \pm 0.026$ & $1.226 \pm 0.024$ & $0.05490 \pm 0.00044$ \\
3-086$^{\dagger}$ & \ldots & \ldots & \ldots & \ldots \\
4-005 & $0.975 \pm 0.018$ & $10.15 \pm 0.34$ & $9.90 \pm 0.34$ & $0.5271 \pm 0.0057$ \\
4-009 & $0.789 \pm 0.028$ & $8.23 \pm 0.38$ & $6.50 \pm 0.27$ & $0.0605 \pm 0.0011$ \\
4-029 & $0.346 \pm 0.022$ & $4.38 \pm 0.22$ & $1.52 \pm 0.11$ & $0.0468 \pm 0.0011$ \\
4-056 & $0.395 \pm 0.055$ & $13.2 \pm 1.1$ & $5.2^{+1.2}_{-1.1}$ & $0.619 \pm 0.024$ \\
4-059 & $0.532 \pm 0.010$ & $8.91 \pm 0.18$ & $4.74 \pm 0.12$ & $0.07298 \pm 0.00063$ \\
4-062 & $0.384 \pm 0.012$ & $7.70 \pm 0.19$ & $2.95 \pm 0.11$ & $0.08364 \pm 0.00092$ \\
4-081 & $0.5745 \pm 0.0093$ & $1.645 \pm 0.026$ & $0.945 \pm 0.019$ & $0.03452 \pm 0.00024$ \\
4-092 & $0.893 \pm 0.039$ & $4.79 \pm 0.33$ & $4.27 \pm 0.31$ & $0.2675 \pm 0.0060$ \\
4-095 & $0.570 \pm 0.055$ & $6.06 \pm 0.59$ & $3.46 \pm 0.41$ & $0.0561 \pm 0.0024$ \\
5-002 & $0.978 \pm 0.071$ & $2.15 \pm 0.18$ & $2.10 \pm 0.19$ & $0.0513 \pm 0.0018$ \\
5-013 & $0.414 \pm 0.012$ & $8.59 \pm 0.21$ & $3.55 \pm 0.12$ & $0.1039 \pm 0.0011$ \\
5-027 & $0.3673 \pm 0.0076$ & $1.263 \pm 0.028$ & $0.464 \pm 0.012$ & $0.03026 \pm 0.00029$ \\
5-030 & $0.297 \pm 0.021$ & $1.405 \pm 0.072$ & $0.418 \pm 0.034$ & $0.0456 \pm 0.0011$ \\
5-037 & $0.482 \pm 0.011$ & $1.159 \pm 0.038$ & $0.559 \pm 0.022$ & $0.04570 \pm 0.00051$ \\
5-057$^{\dagger}$ & $0.724 \pm 0.020$ & $10.46 \pm 0.51$ & $7.57 \pm 0.28$ & $0.3009 \pm 0.0042$ \\
5-063 & $0.8084 \pm 0.0077$ & $6.907 \pm 0.082$ & $5.584 \pm 0.065$ & $0.07059 \pm 0.00034$ \\
5-080 & $0.595 \pm 0.012$ & $3.881 \pm 0.082$ & $2.310 \pm 0.058$ & $0.04588 \pm 0.00042$ \\
5-111 & $0.5703 \pm 0.0095$ & $7.64 \pm 0.15$ & $4.355 \pm 0.091$ & $0.04531 \pm 0.00038$ \\
6-010 & $0.672 \pm 0.040$ & $1.546 \pm 0.095$ & $1.038 \pm 0.078$ & $0.03052 \pm 0.00083$ \\
6-012 & $0.911 \pm 0.087$ & $1.13 \pm 0.13$ & $1.03 \pm 0.12$ & $0.0650 \pm 0.0031$ \\
6-016 & $0.966 \pm 0.082$ & $2.18 \pm 0.23$ & $2.10 \pm 0.22$ & $0.0334 \pm 0.0014$ \\
6-026 & $0.854 \pm 0.071$ & $16.8^{+2.7}_{-2.4}$ & $14.3^{+2.3}_{-2.0}$ & $1.076 \pm 0.051$ \\
6-036 & $0.925 \pm 0.020$ & $3.14 \pm 0.11$ & $2.90 \pm 0.11$ & $0.4523 \pm 0.0052$ \\
6-037 & $0.895 \pm 0.036$ & $1.257 \pm 0.061$ & $1.125 \pm 0.056$ & $0.02036 \pm 0.00041$ \\
6-038 & $0.945 \pm 0.046$ & $8.33 \pm 0.49$ & $7.87 \pm 0.48$ & $0.0564 \pm 0.0014$ \\
6-042 & $0.944 \pm 0.064$ & $11.26 \pm 0.92$ & $10.64 \pm 0.89$ & $0.2769 \pm 0.0094$ \\
6-045 & $0.927 \pm 0.018$ & $1.025 \pm 0.024$ & $0.950 \pm 0.023$ & $0.07204 \pm 0.00070$ \\
6-049 & $0.739 \pm 0.014$ & $5.66 \pm 0.13$ & $4.18 \pm 0.10$ & $0.04452 \pm 0.00043$ \\
6-055 & $0.515 \pm 0.023$ & $6.93 \pm 0.29$ & $3.57 \pm 0.19$ & $0.0573 \pm 0.0011$ \\
6-061 & $0.745 \pm 0.032$ & $5.52^{+0.51}_{-0.44}$ & $4.11^{+0.40}_{-0.34}$ & $0.1454 \pm 0.0041$ \\
6-062 & $0.677 \pm 0.021$ & $7.14 \pm 0.35$ & $4.84 \pm 0.23$ & $0.04869 \pm 0.00074$ \\
6-081 & $0.988 \pm 0.024$ & $5.90 \pm 0.24$ & $5.83 \pm 0.23$ & $0.0827 \pm 0.0011$ \\
6-101 & $0.942 \pm 0.044$ & $16.6^{+2.5}_{-2.0}$ & $15.7^{+2.3}_{-1.9}$ & $0.975^{+0.045}_{-0.040}$ \\
6-115 & $0.3927 \pm 0.0097$ & $9.93 \pm 0.32$ & $3.90 \pm 0.16$ & $0.0919 \pm 0.0010$ \\
7-016 & $0.600 \pm 0.055$ & $3.63^{+0.52}_{-0.46}$ & $2.18^{+0.42}_{-0.37}$ & $0.647 \pm 0.032$ \\
7-023 & $0.470 \pm 0.014$ & $8.14 \pm 0.25$ & $3.83 \pm 0.14$ & $0.05549 \pm 0.00072$ \\
7-032 & $0.995 \pm 0.068$ & $1.86 \pm 0.16$ & $1.85 \pm 0.15$ & $0.02919 \pm 0.00099$ \\
7-054 & $0.845 \pm 0.019$ & $7.14 \pm 0.19$ & $6.03 \pm 0.17$ & $0.04921 \pm 0.00053$ \\
7-057 & $0.519 \pm 0.017$ & $5.64 \pm 0.18$ & $2.92 \pm 0.12$ & $0.04326 \pm 0.00061$ \\
7-060 & $0.747 \pm 0.019$ & $4.61 \pm 0.19$ & $3.45 \pm 0.16$ & $0.0765 \pm 0.0011$ \\
7-095 & $0.726 \pm 0.019$ & $2.66 \pm 0.10$ & $1.934 \pm 0.087$ & $0.2829 \pm 0.0037$ \\
7-104 & $0.721 \pm 0.016$ & $1.931 \pm 0.048$ & $1.393 \pm 0.038$ & $0.03038 \pm 0.00032$ \\
8-015 & $0.522 \pm 0.021$ & $1.213 \pm 0.049$ & $0.634 \pm 0.032$ & $0.03485 \pm 0.00061$ \\
8-025 & $0.978 \pm 0.030$ & $10.37 \pm 0.50$ & $10.13 \pm 0.50$ & $0.1411 \pm 0.0022$ \\
8-038 & $0.5340 \pm 0.0067$ & $8.49 \pm 0.15$ & $4.534 \pm 0.072$ & $0.05218 \pm 0.00038$ \\
8-039 & $0.884 \pm 0.027$ & $0.951 \pm 0.053$ & $0.840 \pm 0.044$ & $0.0770 \pm 0.0013$ \\
8-057$^{\dagger}$ & $0.975 \pm 0.023$ & $3.78 \pm 0.14$ & $3.69 \pm 0.14$ & $0.3342 \pm 0.0039$ \\
8-079 & $0.829^{+0.089}_{-0.075}$ & $3.53^{+0.79}_{-0.68}$ & $2.92 \pm 0.38$ & $1.528 \pm 0.086$ \\
8-080 & $0.783 \pm 0.018$ & $11.32 \pm 0.30$ & $8.87 \pm 0.25$ & $0.1915 \pm 0.0021$ \\
8-093 & $0.493 \pm 0.014$ & $0.523 \pm 0.014$ & $0.2577 \pm 0.0088$ & $0.03484 \pm 0.00040$ \\
8-095 & $0.944 \pm 0.031$ & $2.99 \pm 0.15$ & $2.82 \pm 0.15$ & $0.1573 \pm 0.0026$ \\
8-104 & $0.807 \pm 0.018$ & $0.369 \pm 0.011$ & $0.2981 \pm 0.0082$ & $0.03717 \pm 0.00044$ \\
8-110 & $0.995 \pm 0.015$ & $8.40 \pm 0.15$ & $8.36 \pm 0.15$ & $0.06992 \pm 0.00051$ \\
\end{longtable}

\twocolumn[{%
\noindent\begin{minipage}{\textwidth}
\captionof{table}{Orbital parameters of the tertiary companions.}
\label{tab:tertiary}
\centering
\begin{tabular}{llllllll}
\toprule
\multicolumn{1}{c}{BLOeM ID} & \multicolumn{1}{c}{$P_{\rm out}$} & \multicolumn{1}{c}{$e_{\rm out}$} & \multicolumn{1}{c}{$\omega_{\rm out}$} & \multicolumn{1}{c}{$K_{\rm bin}$} & \multicolumn{1}{c}{$T_{0,\rm out}$} & \multicolumn{1}{c}{$f(M_3)$} & \multicolumn{1}{c}{Notes} \\
 & \multicolumn{1}{c}{(d)} &  & \multicolumn{1}{c}{($^\circ$)} & \multicolumn{1}{c}{(\kms)} & \multicolumn{1}{c}{(MJD)} & \multicolumn{1}{c}{($M_\odot$)} &  \\
\midrule
3-086 & $101.30 \pm 0.26$ & $0.043^{+0.021}_{-0.042}$ & $23^{+50}_{-61}$ & $34.9 \pm 1.2$ & $60578.8$ & $0.444 \pm 0.045$ & SB1 inner \\
5-057 & $209.5 \pm 1.0$ & $0.157 \pm 0.058$ & $319^{+16}_{-22}$ & $37.9^{+2.2}_{-2.6}$ & $60432.2$ & $1.14^{+0.20}_{-0.24}$ & SB2 inner \\
8-057 & $\gtrsim 700$ & $0.05^{+0.32}_{-0.05}$ & $89^{+46}_{-100}$ & $7.0^{+2.4}_{-1.7}$ & $60967.2$ & $0.031^{+0.032}_{-0.023}$ & SB2 inner \\
\bottomrule
\end{tabular}
\tablefoot{
$P_{\rm out}$, $e_{\rm out}$, $\omega_{\rm out}$, $T_{0,\rm out}$: period, eccentricity, argument of periastron, and time of periastron passage of the outer orbit. $K_{\rm bin}$: semi-amplitude of the inner binary's centre-of-mass reflex motion. $f(M_3) = P_{\rm out} K_{\rm bin}^3 (1-e_{\rm out}^2)^{3/2} / (2\pi G)$: tertiary mass function (lower limit on the tertiary mass; Sect.~\ref{subsec:tertiary}). For BLOeM~3-086, the inner binary is unresolved (SB1). For BLOeM~5-057 and 8-057, the inner binaries are resolved (SB2). For BLOeM~8-057 the baseline covers 0.94 outer cycles and the orbit is not closed: the period is bounded from below, with the best fit at $858$\,d and all longer periods consistent within $\Delta\chi^2 < 1$ (with correspondingly larger $K_{\rm bin}$ and $f(M_3)$). For this system, $P_{\rm out}$ was sampled between 712 and 963\,d, and the tabulated $K_{\rm bin}$, $e_{\rm out}$, $\omega_{\rm out}$, $T_{0,\rm out}$, and $f(M_3)$ are marginalised over this range.
}
\end{minipage}
\par\bigskip}]

\begin{figure}[!t]
 \centering
 \includegraphics[width=\columnwidth]{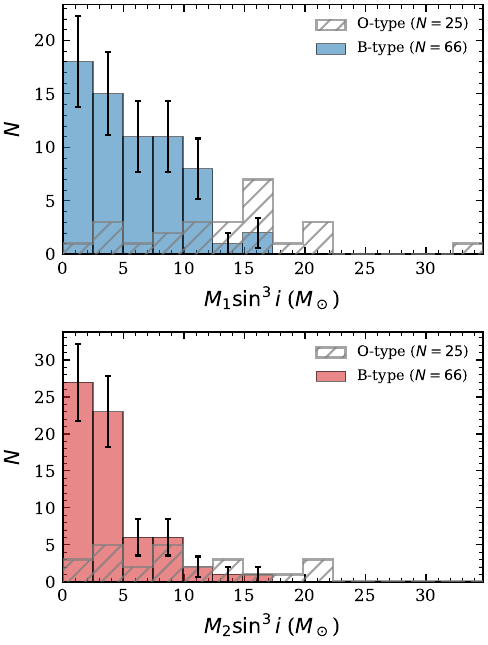}
 \caption{Distributions of the minimum masses $M_1 \sin^3 i$ (top) and $M_2 \sin^3 i$ (bottom) for the 66 solved B-type SB2 systems with derived quantities (Table~\ref{tab:derived_quantities}), compared with the 25 O-type SB2s from the BLOeM sample (Ovadia et al., in prep.). Error bars are Poisson uncertainties on the B-type counts.}
 \label{fig:msini_hist}
\end{figure}

\section{Diagnostic lines and methodological figures}
\label{append:method_figures}
\suppressfloats[t]

\begin{figure}[!t]
 \centering
 \includegraphics[width=\columnwidth]{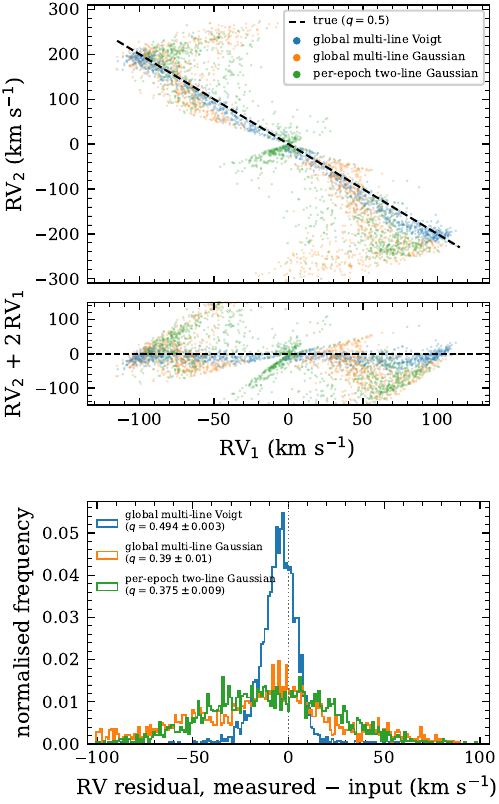}
 \caption{Voigt-vs-Gaussian RV-recovery validation on synthetic SB2 spectra (49 noise realisations, 1225 epochs). \emph{Top:} the RV$_2$--RV$_1$ plane, after the identical per-epoch component reassignment described in the text, whose negative gradient measures the mass ratio. The dashed line marks the input $q = 0.5$. \emph{Middle:} residuals from the input relation, in which the mass-ratio bias of the Gaussian fits appears as a tilt while the Voigt fits remain flat. \emph{Bottom:} distributions of the RV residuals (measured $-$ input) for the three fitting approaches.}
 \label{fig:append_voigt_gauss}
\end{figure}

This appendix collects the diagnostic-line list (Table~\ref{tab:lines}) and per-method diagnostic figures for the procedures described in Sect.~\ref{sec:methods}, the latter illustrated on the well-sampled SB2 system BLOeM~8-110 (and BLOeM~7-054 for SB3), apart from the synthetic-spectrum validation in Fig.~\ref{fig:append_voigt_gauss}.

The triplet lines \ion{He}{i}\,$\lambda\lambda$4026, 4471 are intrinsically multi-component: their $2\,^3\mathrm{P}^\circ$ lower level is split over ${\sim}0.2$\,\AA\ (${\sim}14$\,\kms\ at $\lambda$4471), in addition to the Stark-allowed forbidden components noted in Table~\ref{tab:lines} \citep[e.g.][]{Beauchamp1995}. Rotational broadening blends these components into an asymmetric profile that displaces a single-Voigt centroid from the rest wavelength. Where this dominated the per-line residuals the line was omitted from fitting, leaving BLOeM~5-057, 6-012, and 6-038 with only the singlet pair. Balmer lines were used only as supplementary RV lines, being broader, blended with metallic features, and more prone to nebular contamination in the SMC.

\medskip
\noindent\begin{minipage}{\columnwidth}
\captionof{table}{Diagnostic lines used in this work. Rest wavelengths $\lambda_0$ are adopted air values, consistent with the NIST Atomic Spectra Database \citep{Kramida2024} to within $0.01$\,\AA. Roles: C = SB2 classification (Sect.~\ref{sec:sample}; ``alt'' marks the substitutes used for nebular-flagged systems); R/r = primary/supplementary RV-measurement lines (Sect.~\ref{sec:methods}); V = $\varv \sin i$ extraction (Sect.~\ref{subsec:rotation_properties}). Balmer transitions are labelled by principal quantum numbers.}
\label{tab:lines}
\centering
\footnotesize
\setlength{\tabcolsep}{4pt}
\begin{tabular}{l c l l l}
\hline\hline
Line & $\lambda_0$ (\AA) & Transition & Roles & Notes \\
\hline
\ion{He}{i}\,$\lambda4026$ & 4026.191 & $2\mathrm{p}\,^3\mathrm{P}^\circ$--$5\mathrm{d}\,^3\mathrm{D}$ & C, R, V & triplet\tablefootmark{a} \\
H$\delta$ & 4101.734 & $n = 6$--$2$ & C, r & nebular-sensitive \\
\ion{He}{i}\,$\lambda4121$ & 4120.820 & $2\mathrm{p}\,^3\mathrm{P}^\circ$--$5\mathrm{s}\,^3\mathrm{S}$ & C (alt), r & triplet \\
\ion{He}{i}\,$\lambda4144$ & 4143.760 & $2\mathrm{p}\,^1\mathrm{P}^\circ$--$6\mathrm{d}\,^1\mathrm{D}$ & C (alt), R & singlet \\
H$\gamma$ & 4340.462 & $n = 5$--$2$ & C, r & nebular-sensitive \\
\ion{He}{i}\,$\lambda4388$ & 4387.929 & $2\mathrm{p}\,^1\mathrm{P}^\circ$--$5\mathrm{d}\,^1\mathrm{D}$ & C, R, V & singlet \\
\ion{He}{i}\,$\lambda4471$ & 4471.479 & $2\mathrm{p}\,^3\mathrm{P}^\circ$--$4\mathrm{d}\,^3\mathrm{D}$ & C, R, V & triplet\tablefootmark{a} \\
\hline
\end{tabular}
\tablefoot{\tablefoottext{a}{With Stark-allowed forbidden components on the blue wing.}}
\end{minipage}
\medskip

Figure~\ref{fig:append_voigt_gauss} documents the synthetic-spectrum validation of the Voigt-profile choice (Sect.~\ref{subsec:rv_extraction}). We generated 49 noise realisations (1225 epochs in total) of a blended SB2 configuration from TLUSTY model-atmosphere templates, an O-type primary (OSTAR2002, $T_{\rm eff} = 40$\,kK, $\log g = 4.0$; \citealp{LanzHubeny2003}) and a B-type secondary (BSTAR2006, $T_{\rm eff} = 22$\,kK, $\log g = 4.0$; \citealp{LanzHubeny2007}), rotationally broadened, Doppler-shifted, and co-added at the input flux ratio ($K_1 = 100$, $K_2 = 200$\,\kms, $q = 0.5$, $\varv \sin i = 200$\,\kms, ${\rm S/N} = 50$) and measured the RVs in three ways: the global multi-line Voigt fit used in this work, an identical global fit with Gaussian profiles, and per-epoch two-line Gaussian fits, applied to the same simulations. The raw fits carry no assignment correction. Applying an identical per-epoch component reassignment to all three (each epoch's two RVs are assigned by their excursion from the systemic velocity, estimated as the median of each measured RV series, with the smaller excursion assigned to the primary per the $K_1 < K_2$ convention, in analogy to the assignment step of our measurement pipeline), the global Voigt fit recovered the input mass ratio to within $1.2\%$ ($q = 0.494 \pm 0.003$), whereas both Gaussian approaches were biased low ($q = 0.39 \pm 0.01$ and $q = 0.375 \pm 0.009$, respectively), with a factor ${\approx}4$ larger per-epoch RV-recovery scatter. In the raw fits, the Gaussian approaches mis-assigned the two blended components in about two-thirds of the epochs, compared with $4\%$ for the global Voigt fit. The Voigt residuals carry a small constant zero-point offset ($-1$ to $-9$\,\kms), common in sign to all three methods, which reflects the template line centres relative to the adopted laboratory rest wavelengths and does not enter the comparison: the mass-ratio bias is set by the slope of the measured-versus-input relation, not by its zero-point. In the observed data, a constant zero-point offset of this kind is common to both components and is absorbed into the fitted systemic velocity $\gamma$, leaving all other orbital parameters unaffected. Such an offset would shift all systemic velocities equally, so $\gamma$ differences within the sample are likewise unaffected. Instrument-level RV systematics of the same FLAMES observations, an absolute zero-point uncertainty of $1$--$2$\kms\ and temporal wavelength-calibration drifts of comparable size, are characterised by \citet{Patrick2025} using the sharp-lined BAF supergiants. Both are small compared with our per-epoch uncertainties, and we do not apply the per-epoch corrections derived there.

\begin{figure}[!t]
 \centering
 \includegraphics[width=\columnwidth]{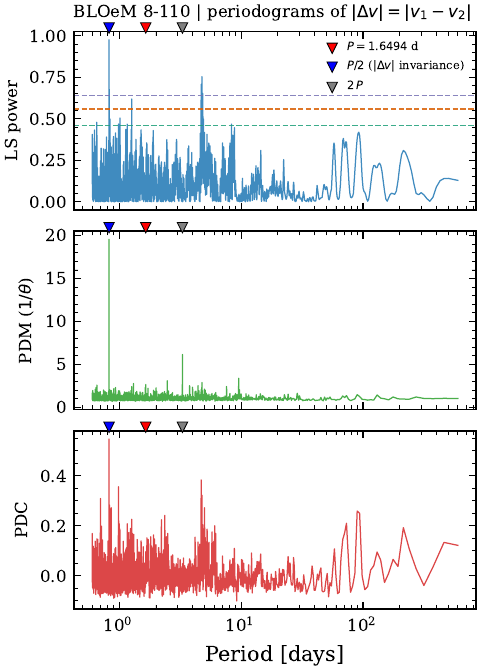}
 \caption{Lomb--Scargle, phase dispersion minimisation (PDM), and phase distance correlation (PDC) periodograms of the $|\Delta {\rm RV}|$ time series for BLOeM~8-110, illustrating the three complementary period-search methods used for component assignment (Sect.~\ref{subsec:orbital}). The top-significance peak in all three periodograms coincides at half the orbital period, as expected for the $|\Delta {\rm RV}|$ series of a near-circular orbit (Sect.~\ref{subsec:orbital}). The harmonics included in the candidate-period list ($2P$, $P/2$, $3P$, and $P/3$ of the $|\Delta {\rm RV}|$ peak) recover $P$. The dashed horizontal lines in the top panel mark the 10\%, 1\%, and 0.1\% false-alarm-probability levels of the Lomb--Scargle periodogram. The downward triangles mark $P$, $P/2$, and $2\,P$ (in-panel legend).}
 \label{fig:append_periodograms}
\end{figure}

\begin{figure}[!t]
 \centering
 \includegraphics[width=\columnwidth]{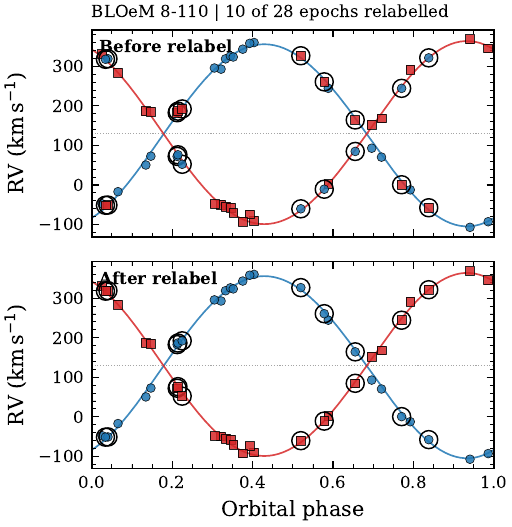}
 \caption{Component-labelling correction for BLOeM~8-110 (Sect.~\ref{subsec:orbital}): RVs (in \kms) against orbital phase, with blue circles for the component labelled as the primary and red squares for the secondary. Top: per-epoch RVs from the double-Voigt fit before the labelling correction. Bottom: same data after iterative correction using the orbital model, with ten of twenty-eight epochs relabelled to enforce the $K_1 < K_2$ convention. The relabelled epochs are circled in black in both panels.}
 \label{fig:append_gamma_crossing}
\end{figure}

\begin{figure}[!t]
 \centering
 \includegraphics[width=\columnwidth]{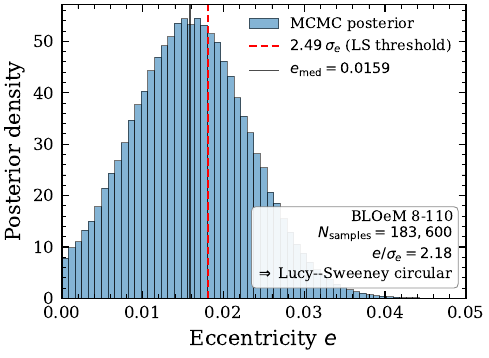}
 \caption{Lucy--Sweeney circularity assessment for BLOeM~8-110 (Sect.~\ref{subsubsec:lucy_sweeney}): the marginal MCMC posterior on the orbital eccentricity. The recovered $e/\sigma_e$ falls below the 2.49 threshold, so the system is reported as consistent with a circular orbit.}
 \label{fig:append_circularity}
\end{figure}

\begin{figure}[!t]
 \centering
 \includegraphics[width=\columnwidth]{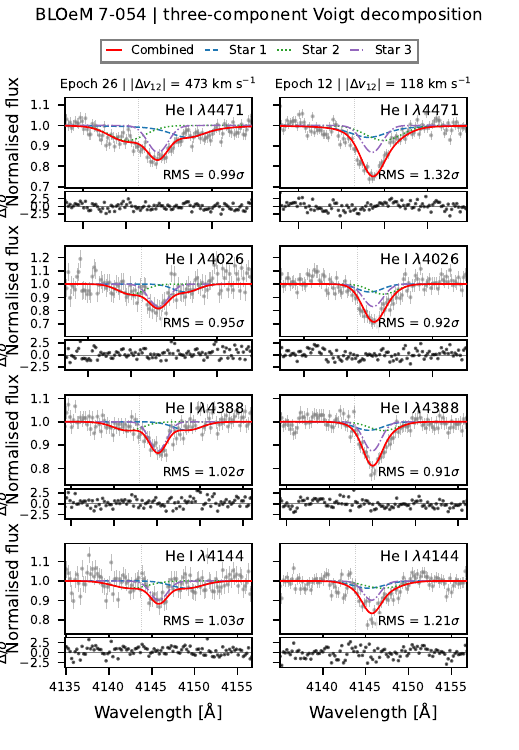}
 \caption{Three-component Voigt decomposition of BLOeM~7-054, an SB3 system (Sect.~\ref{subsec:tertiary}). The three RV components are separated by the three-component Voigt fit. The two components exhibiting anti-phased orbital motion are used for the inner-binary orbital solution, while the third component's RV time series is reported separately in the per-epoch CDS table.}
 \label{fig:append_sb3}
\end{figure}

\FloatBarrier
\section{Flux ratio scaling with mass ratio}
\label{append:flux_ratio}

\setlength{\abovedisplayskip}{5pt}
\setlength{\belowdisplayskip}{5pt}
\setlength{\abovedisplayshortskip}{3pt}
\setlength{\belowdisplayshortskip}{3pt}

\begin{figure}[!htb]
 \centering
 \includegraphics[width=\columnwidth]{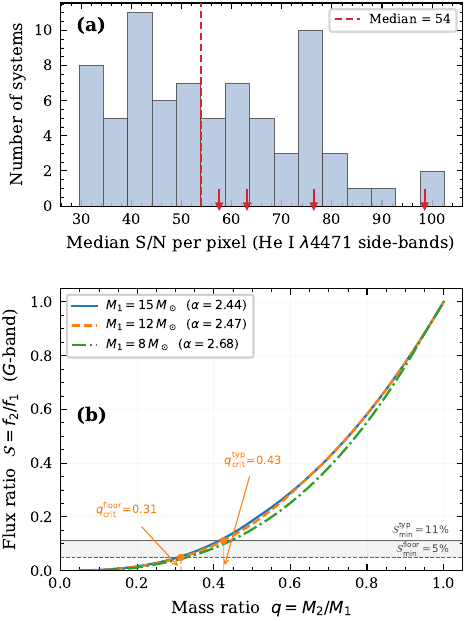}
 \caption{Detection limits for SB2 companions. \textit{Panel~(a):} median per-pixel S/N in the continuum side-bands of \ion{He}{i}\,$\lambda$4471 across the 74 systems. The dashed line is the sample median (${\rm S/N} = 54$), and red ticks mark the four systems with $q < 0.31$. \textit{Panel~(b):} $G$-band flux ratio $\mathcal{S} = f_2/f_1$ versus mass ratio $q$ for three primary masses, from the piecewise mass--magnitude relation of \citet{Janssens2022}. Fitted power-law exponents are indicated in the legend. The solid and dashed horizontal lines mark the typical threshold $\mathcal{S}_{\rm min}^{\rm typ} \approx 11\%$ (median S/N, $d=0.5$, $3\sigma$) and the best-case floor $\mathcal{S}_{\rm min}^{\rm floor} \approx 5\%$ (best S/N, $d=0.6$). The shaded band is the transition zone. L-shaped guides indicate the critical mass ratios for $M_1 = 12\,M_\odot$: $q_{\rm crit}^{\rm typ} = 0.43$ (solid) and $q_{\rm crit}^{\rm floor} = 0.31$ (dashed).}
 \label{fig:flux_ratio}
\end{figure}

For main-sequence stars, the flux ratio between binary components can be related
to the mass ratio through an empirical mass--absolute-magnitude relation.
\citet{Janssens2022} provide a piecewise linear calibration of the $G$-band
absolute magnitude of the form
\begin{equation}
M_G = a\,\log\left(\frac{M}{M_\odot}\right) + b,
\label{eq:mass_mag}
\end{equation}
where $a$ and $b$ are fit coefficients determined from MW main-sequence
stars (their Table\,1 and Fig.\,3). The calibration is defined over eight mass
segments spanning 0.2--58\,$M_\odot$, with the slope $a$ varying from segment
to segment. For a binary with primary mass $M_1$ and secondary mass $M_2 = q\,M_1$,
the $G$-band magnitude difference is
\begin{equation}
\Delta M_G = M_G(M_2) - M_G(M_1),
\label{eq:delta_mag}
\end{equation}
and the flux ratio follows as
\begin{equation}
\mathcal{S} \equiv \frac{f_2}{f_1} = 10^{-0.4\,\Delta M_G}.
\label{eq:flux_ratio}
\end{equation}
Since the piecewise relation spans multiple segments with different slopes,
the secondary may fall in a different segment from the primary, especially at
low mass ratios. We therefore evaluate Eqs.~(\ref{eq:mass_mag})--(\ref{eq:flux_ratio})
numerically using the full piecewise relation for three representative primary
masses spanning the sample range: $M_1 = 15$, $12$, and $8\,M_\odot$.
The resulting curves are shown in Fig.~\ref{fig:flux_ratio}.
Fitting a power law $\mathcal{S} = q^{\alpha}$ to each curve over
$0.1 \leq q \leq 1$, we obtain $\alpha = 2.44$, $2.47$, and $2.68$ for
$M_1 = 15$, $12$, and $8\,M_\odot$, respectively. The effective exponent
increases for lower primary masses because their secondaries enter the steeper
1.8--7.6\,$M_\odot$ segment ($a = -6.83$\,mag) at higher $q$, causing the flux to
drop more steeply.

To estimate the minimum detectable flux fraction $\mathcal{S}_{\rm min}$, we
measured the per-pixel S/N in the continuum side-bands flanking
\ion{He}{i}\,$\lambda$4471 for every epoch and system using the same noise
estimation method as the RV measurement pipeline (Sect.~\ref{sec:methods}).
The median per-pixel S/N across the 74 systems is ${\sim}\,54$, with a full
range of ${\sim}\,30$--$100$ (Fig.~\ref{fig:flux_ratio}a).
For a secondary with flux fraction $\mathcal{S}$, the depth of its
\ion{He}{i}\,$\lambda$4471 line in the composite spectrum is approximately
$\mathcal{S} \times d$, where $d$ is the intrinsic line depth. Requiring a
$3\sigma$ detection, the minimum detectable flux fraction is
\begin{equation}
\mathcal{S}_{\rm min} = \frac{3}{{\rm S/N} \times d}.
\label{eq:smin}
\end{equation}
For the sample median ${\rm S/N} \approx 54$ and a representative line
depth $d \approx 0.5$ (consistent with the TLUSTY BSTAR2006 non-LTE
atmosphere grid \citep{LanzHubeny2007} at SMC metallicity, which gives
intrinsic He\,\textsc{i}\,$\lambda$4471 line-centre depths of $0.50$--$0.57$
across our sample's dominant B0--B2 V/III range), this gives
$\mathcal{S}_{\rm min}^{\rm typ} \approx 11\%$ and
$q_{\rm crit}^{\rm typ} \approx 0.41$--$0.44$ depending on primary mass
(Fig.~\ref{fig:flux_ratio}b). An optimistic (best-case) lower bound uses the
highest-S/N observations (${\rm S/N} \approx 100$) with the deepest
\ion{He}{i}\,$\lambda$4471 profile ($d \approx 0.6$, reached near
${\sim}$B3\,V/III at the cool end of our sample's mass range per the
same grid), yielding $\mathcal{S}_{\rm min}^{\rm floor} \approx 5\%$ and
$q_{\rm crit}^{\rm floor} \approx 0.31$--$0.33$.

We note that this calibration is based on MW empirical data. At SMC
metallicity ($Z \approx 0.2\,Z_\odot$), the mass--magnitude relation may
differ, as stars of a given mass are more compact and hotter
\citep{Brott2011, Schootemeijer2019}. A dedicated calibration at SMC metallicity is
beyond the scope of this work. The MW relation provides a
first-order estimate of the flux ratio scaling.
Rotational broadening of the secondary raises these thresholds: at the sample-median secondary $\varv \sin i$ of ${\sim}\,87$\,\kms, $q_{\rm crit}^{\rm typ}$ rises to $0.44$--$0.48$ depending on the detection criterion, while the four $q < 0.31$ detections (Sect.~\ref{subsubsec:PMT}) have slowly rotating secondaries for which the values above hold.
The calibration is also age-dependent: as the primary evolves across the main sequence it brightens by up to ${\sim}1.5$ mag in the optical while a lower-mass secondary at the same age barely evolves, so the flux ratio at fixed $q$ decreases with age (by a factor of ${\sim}3$--$4$ at $q = 0.5$ across the full main-sequence lifetime). Recomputing the thresholds on the SMC evolutionary grid of \citet{Schootemeijer2019} raises $q_{\rm crit}^{\rm typ}$ from 0.43 to ${\sim}0.45$--$0.50$ at the sample's characteristic ${\sim}10$ Myr age (and towards ${\sim}0.6$ for primaries near core-hydrogen exhaustion), with $q_{\rm crit}^{\rm floor}$ shifting from 0.31 to ${\sim}0.35$. The detection limits quoted in the main text are therefore best read as lower bounds appropriate to the least-evolved systems. None of the conclusions drawn from them (twin excess, low-$q$ incompleteness) is sensitive to this shift.

\FloatBarrier
\section{Per-component \texorpdfstring{$\varv \sin i$}{v sin i} extraction}
\label{append:vsini}
\suppressfloats[t]

This appendix provides the methodological background and per-system table for the rotational analysis presented in Sect.~\ref{subsec:rotation_properties}. The sample is the 54 solved SB2 systems for which the Voigt line-shape parameters $(\sigma_{\rm AA}, \gamma_{\rm AA})$ for at least one of the three diagnostic \ion{He}{i} lines $\lambda\lambda 4026, 4388, 4471$ were available, after excluding the eleven higher-order multiples (Sect.~\ref{subsec:higher_order_discussion}) and BLOeM~6-042 and 6-038, whose line fits do not support the three-line analysis (unconstrained Lorentzian components and singlet-only coverage, respectively).

\subsection{Multi-line non-LTE synthetic calibration}
\label{subsec:vsini_methodology}

For each component and each \ion{He}{i} line we computed the total Voigt FWHM in \AA\ from the non-linear least-squares fit with \texttt{lmfit} $(\sigma_{\rm AA},\gamma_{\rm AA})$ using the closed-form expression of \citet{OliveroLongbothum1977},
\begin{equation}
 \label{eq:voigt_fwhm}
 \Delta\lambda_{1/2}^V = 0.5346\,(2\gamma_{\rm AA}) + \sqrt{0.2166\,(2\gamma_{\rm AA})^2 + (2.3548\,\sigma_{\rm AA})^2}\,,
\end{equation}
converted to velocity units via $\mathrm{FWHM}_v = c\,\Delta\lambda_{1/2}^V/\lambda_0$, subtracted our $R\simeq 6200$ instrumental contribution ($\mathrm{FWHM}_{\rm inst}=c/R = 48.4$\,\kms) and added the $R = 50{,}000$ instrumental contribution of \citeauthor{Daflon2007}'s non-LTE synthetic grid, both in quadrature. The resulting FWHM is interpolated against the $T_{\rm eff}=25$\,kK column of \citeauthor{Daflon2007}'s Table 2 to recover $\varv \sin i$ per line. The per-component value reported in Table~\ref{tab:vsini} is the mean of the available per-line values. The associated uncertainty is the per-line dispersion across the three diagnostic lines, which empirically dominates over the formal \texttt{lmfit} propagated uncertainty. The \ion{He}{i} thermal contribution at $T_{\rm eff}=25$\,kK ($\mathrm{FWHM}_{\rm th}\simeq 17$\,\kms) is \emph{not} subtracted, since \citeauthor{Daflon2007}'s synthetic FWHMs are computed from non-LTE synthetic profiles at the same $T_{\rm eff}$ and already carry the thermal contribution.

\subsection{Comparison with \citet{Lennon2026}}
\label{subsec:vsini_crossval}

Our values sit systematically below the published single-line measurements of \citet{Lennon2026} by ${\sim}\,33$\,\kms\ (median). The offset is dominated by the intrinsic line broadening that the per-line calibration removes and the single-line prescription of \citeauthor{Lennon2026} carries through. The instrumental contribution accounts for only ${\sim}\,4$\,\kms. Implementing their single-line prescription on our Voigt line fits reproduces the published catalogue within the mutual uncertainties, once the component labels are reconciled, since \citeauthor{Lennon2026} designate A as the component with the stronger lines and our primary is the more massive. For 17 of the 54 systems, the present analysis provides the first published per-component $\varv \sin i$.

\subsection{Caveats}
\label{append:vsini_caveats}

The $\varv \sin i$ values reported here carry several known limitations. The \citet{Daflon2007} calibration assumes solar composition, $T_{\rm eff}=25$\,kK, $\log g = 4.0$, and microturbulence $\xi = 5$\,\kms. Systems with significantly different atmospheric parameters can be biased by 5--10\% per $\sim$5\,kK shift in $T_{\rm eff}$. In addition, the \citet{Daflon2007} calibration grid does not include macroturbulent broadening, so it is not separated from rotation: the reported $\varv \sin i$ values absorb any macroturbulent contribution. The instrumental broadening is removed in quadrature, which is exact only for purely Gaussian profiles and is an approximation for the Voigt diagnostic lines. The \citet{Daflon2007} calibration is least reliable at $\varv \sin i \gtrsim 200$\,\kms, where rotational broadening dominates the line profile. The two extreme rotators in our sample (BLOeM~4-056 and 8-079) sit in this regime but are excluded from the headline statistics in Sect.~\ref{subsec:rotation_properties}. The reported uncertainties are the line-to-line scatter. They do not include the systematic floor from the calibration assumptions. For the primary of BLOeM~4-056 and both components of BLOeM~6-012, only one diagnostic line yields a calibrated value, and no line-to-line scatter is quoted (``--'' in Table~\ref{tab:vsini}). For BLOeM~5-111 and 8-039, \ion{He}{i}~4471 was not fitted, and the tabulated values and scatters rest on the remaining two lines. The remaining zero entry, the primary of BLOeM~6-026, reflects three lines agreeing to within $0.5$\,\kms. Six tabulated values are consistent with zero at the 95\% level and should be treated as unresolved rather than as measurements: the secondaries of BLOeM~3-034, 8-104, and 6-036, the primary of BLOeM~8-039, and both components of BLOeM~7-016. For the narrowest of these, the residual left after removing the $48.4$\,\kms\ instrumental contribution in quadrature is smaller than the measurement precision, which is also the regime in which the Gaussian approximation noted above is least accurate. Per-system inclination cannot be recovered, so the population-level synchronisation argument in Sect.~\ref{subsec:rotation_properties} relies on the inclination-spread framing under $\cos i$ uniform on $[0,1]$, which the SB2-detection bias towards edge-on orientations may slightly skew for our sample.

The super-synchronicity statement for BLOeM~1-055 and 2-023 (Sect.~\ref{subsec:rotation_properties}) requires no radius or inclination: for a synchronously rotating component filling a fraction $f \leq 1$ of its Roche lobe, the projected rotational velocity is bounded by $\varv \sin i \leq f_{\rm RL}\,(K_1+K_2)\sqrt{1-e^2}$, where $f_{\rm RL}$ is the \citet{Eggleton1983} Roche-lobe fraction. This follows from $\varv_{\rm rot} \sin i = 2\pi R_\star \sin i / P$ with $R_\star \leq f_{\rm RL}\,a$ and $2\pi a \sin i / P = (K_1+K_2)\sqrt{1-e^2}$. The measured primary $\varv \sin i$ values of $181$ and $244$\,\kms\ exceed the corresponding bounds of $122$ and $137$\,\kms.

Table~\ref{tab:vsini} lists the per-component $\varv \sin i$ values for the 54 systems. A machine-readable copy of the table is included in the CDS deposit alongside the orbital-solution tables (Sect.~``Data availability'').

\begin{table}[!t]
\caption{Per-component projected rotational velocity for the 54 BLOeM SB2 systems with available Voigt line-shape parameters. Columns from left to right: BLOeM system identifier; orbital period $P$ (d); mass ratio $q$ (dimensionless); primary and secondary $\varv \sin i$ from the multi-line \citet{Daflon2007} calibration with the instrumental broadening removed ($v_1$, $v_2$, in \kms), with their per-line scatter across the available diagnostic \ion{He}{i} lines as the associated uncertainty ($\sigma(v_1)$, $\sigma(v_2)$, in \kms; ``--'': single-line value, see Appendix~\ref{append:vsini_caveats}).}
\label{tab:vsini}
\centering
\scriptsize
\renewcommand{\arraystretch}{0.95}
\setlength{\tabcolsep}{2.5pt}
\begin{tabular}{lrrrrrr}
\hline\hline
\multicolumn{1}{c}{\rule{0pt}{2.6ex}BLOeM} & \multicolumn{1}{c}{$P$} & \multicolumn{1}{c}{$q$} & \multicolumn{1}{c}{$\varv_1$} & \multicolumn{1}{c}{$\sigma(\varv_1)$} & \multicolumn{1}{c}{$\varv_2$} & \multicolumn{1}{c}{$\sigma(\varv_2)$} \\
 & \multicolumn{1}{c}{(d)} & & \multicolumn{1}{c}{(\kms)} & \multicolumn{1}{c}{(\kms)} & \multicolumn{1}{c}{(\kms)} & \multicolumn{1}{c}{(\kms)} \\
\hline
1-037 & 4.99 & 0.840 & 111 & 9 & 100 & 22 \\
1-055 & 3.03 & 0.309 & 181 & 4 & 74 & 5 \\
1-069 & 2.12 & 0.947 & 91 & 8 & 86 & 8 \\
1-088 & 1.79 & 0.494 & 113 & 9 & 94 & 10 \\
2-023 & 4.67 & 0.136 & 244 & 19 & 78 & 4 \\
2-052 & 3.82 & 0.192 & 134 & 4 & 86 & 6 \\
2-064 & 2.58 & 0.441 & 152 & 5 & 103 & 6 \\
2-103 & 3.34 & 0.479 & 161 & 3 & 75 & 5 \\
3-020 & 3.36 & 0.682 & 54 & 11 & 76 & 15 \\
3-034 & 69.39 & 0.582 & 72 & 3 & 2 & 2 \\
3-048 & 6.85 & 0.918 & 61 & 7 & 77 & 6 \\
3-067 & 2.00 & 0.525 & 169 & 12 & 128 & 10 \\
3-079 & 2.94 & 0.923 & 50 & 14 & 49 & 4 \\
4-005 & 31.21 & 0.975 & 36 & 4 & 65 & 7 \\
4-029 & 1.52 & 0.346 & 188 & 8 & 121 & 18 \\
4-056 & 41.48 & 0.395 & 394 & -- & 74 & 17 \\
4-059 & 1.95 & 0.532 & 200 & 8 & 147 & 9 \\
4-062 & 2.71 & 0.384 & 91 & 8 & 92 & 8 \\
4-081 & 1.46 & 0.575 & 86 & 10 & 78 & 8 \\
4-092 & 16.79 & 0.893 & 64 & 5 & 84 & 18 \\
5-013 & 3.51 & 0.414 & 99 & 4 & 85 & 10 \\
5-027 & 1.46 & 0.367 & 110 & 5 & 87 & 11 \\
5-030 & 2.64 & 0.297 & 92 & 6 & 34 & 12 \\
5-037 & 2.72 & 0.482 & 41 & 5 & 63 & 9 \\
5-063 & 1.94 & 0.808 & 106 & 7 & 90 & 3 \\
5-080 & 1.44 & 0.595 & 120 & 10 & 107 & 13 \\
5-111 & 1.02 & 0.570 & 167 & 10 & 135 & 11 \\
6-010 & 1.21 & 0.672 & 186 & 8 & 128 & 9 \\
6-012 & 4.11 & 0.911 & 41 & -- & 82 & -- \\
6-016 & 1.08 & 0.966 & 166 & 11 & 170 & 23 \\
6-026 & 73.08 & 0.854 & 63 & 0 & 84 & 16 \\
6-036 & 45.20 & 0.925 & 57 & 12 & 19 & 10 \\
6-037 & 0.69 & 0.895 & 135 & 8 & 117 & 9 \\
6-045 & 5.02 & 0.927 & 63 & 4 & 44 & 9 \\
6-049 & 1.09 & 0.739 & 146 & 13 & 144 & 18 \\
6-055 & 1.54 & 0.515 & 103 & 12 & 120 & 14 \\
6-081 & 2.54 & 0.988 & 113 & 10 & 110 & 14 \\
6-101 & 61.86 & 0.942 & 75 & 6 & 98 & 14 \\
6-115 & 2.73 & 0.393 & 128 & 7 & 114 & 4 \\
7-016 & 78.78 & 0.600 & 83 & 60 & 48 & 36 \\
7-023 & 1.38 & 0.470 & 152 & 16 & 117 & 17 \\
7-032 & 0.94 & 0.995 & 155 & 14 & 197 & 22 \\
7-060 & 2.72 & 0.747 & 138 & 7 & 140 & 17 \\
7-095 & 25.63 & 0.726 & 52 & 1 & 61 & 26 \\
7-104 & 1.06 & 0.721 & 114 & 12 & 106 & 12 \\
8-025 & 4.28 & 0.978 & 138 & 10 & 157 & 10 \\
8-038 & 1.21 & 0.534 & 149 & 9 & 85 & 29 \\
8-039 & 5.83 & 0.884 & 11 & 7 & 50 & 20 \\
8-079 & 271.53 & 0.829 & 83 & 9 & 299 & 13 \\
8-080 & 6.81 & 0.783 & 126 & 9 & 99 & 12 \\
8-093 & 2.69 & 0.493 & 57 & 7 & 60 & 10 \\
8-095 & 9.45 & 0.944 & 76 & 23 & 72 & 22 \\
8-104 & 3.20 & 0.807 & 52 & 7 & 41 & 32 \\
8-110 & 1.65 & 0.995 & 111 & 17 & 99 & 7 \\\hline

\end{tabular}
\end{table}

\FloatBarrier
\section{MCMC sampling and estimator details}
\label{append:mcmc_est}

This appendix collects the MCMC sampling and estimator settings summarised in Sect.~\ref{subsubsec:mcmc}. The jitter term $s$ absorbs excess scatter beyond the formal measurement uncertainties, e.g.\ from profile mismatch due to rapid rotation, pulsations, tidal distortions, mutual irradiation, eclipses, continuum placement uncertainties, or unresolved companions. We adopted a Jeffreys (log-uniform) prior on $s$, appropriate for a scale parameter because it is scale-invariant, weighting all magnitudes of $s$ equally, with a minimum value of 0.01\kms\ to ensure numerical stability, and an adaptive upper bound set to half the peak-to-peak RV range of each system (minimum 10\kms), chosen so that the jitter contribution does not dominate the orbital signal in quadrature.

The estimator choice of Sect.~\ref{subsubsec:mcmc} is classified automatically: a posterior is treated as approximately Gaussian when it is nearly symmetric ($|$skewness$| < 0.5$), has no heavy tails ($|$excess kurtosis$| < 1.0$), and does not pile up against a prior boundary (fewer than 15\% of samples in the outermost 5\% of the prior range). Here the sample skewness and excess kurtosis are the standardised moments of the marginal posterior samples, $g_1 = m_3/m_2^{3/2}$ and $g_2 = m_4/m_2^{2} - 3$ with $m_k = \langle (x - \langle x \rangle)^k \rangle$, and the boundary criterion is evaluated at each prior edge separately: for a prior range $[a, b]$, a posterior is flagged as boundary-concentrated when more than 15\% of its samples lie within $0.05\,(b - a)$ of either $a$ or $b$.

For the five systems classified as consistent with circularity via the Savage--Dickey density ratio (Sect.~\ref{subsubsec:lucy_sweeney}), the Bayes factor was evaluated as the posterior-to-prior probability ratio of the near-circular region ($e < 0.01$), a numerically robust estimate of the density ratio at $e = 0$. The sampling adopts a uniform prior on the eccentricity over $[0, 1)$, equivalent to the uniform prior over the unit disk in $(\sqrt{e}\cos\omega, \sqrt{e}\sin\omega)$ used for these five systems, so the prior probability of the near-circular region is $0.01$. The resulting $2\ln B_{01}$ values are $+3.0$ (BLOeM~5-030), $+2.4$ (6-037), $+0.9$ (6-055), $+4.4$ (7-023), and $+5.6$ (8-038). On the scale of \citet{KassRaftery1995}, values above $+2$ constitute positive evidence for circularity, while $|2\ln B_{01}| < 2$ is inconclusive. BLOeM~6-055 is classified as consistent with circularity on the joint basis of its inconclusive Savage--Dickey result and its small fitted eccentricity.

\onecolumn
\section{Orbital solutions for individual systems}
\label{append:indiv_sys}
\renewcommand{\topfraction}{.95}
\renewcommand{\bottomfraction}{.95}
\renewcommand{\textfraction}{.05}
\setlength{\floatsep}{4pt plus 1pt minus 1pt}
\setlength{\abovecaptionskip}{3pt}

This appendix presents the orbital solution of every solved system. Sect.~\ref{append:tertiary_solutions} covers the three systems with a resolved outer orbit, whose inner and outer solutions are shown together, and Sect.~\ref{append:atlas} gives the phase-folded atlas of the remaining systems.

\subsection{Systems with a resolved outer orbit}
\label{append:tertiary_solutions}

For the three systems in which the systemic velocity is modulated by a bound third component (Table~\ref{tab:tertiary}), the inner orbit is shown together with the outer orbit that drives it. In each figure the upper panel gives the RV time series with the full inner$+$outer model, the dashed curve traces the tertiary-modulated systemic velocity, and the lower panel gives the inner orbit phase-folded after that modulation has been subtracted. O$-$C residuals are shown beneath each panel.

\begin{figure}[!htb]
 \centering
 \includegraphics[width=0.86\columnwidth]{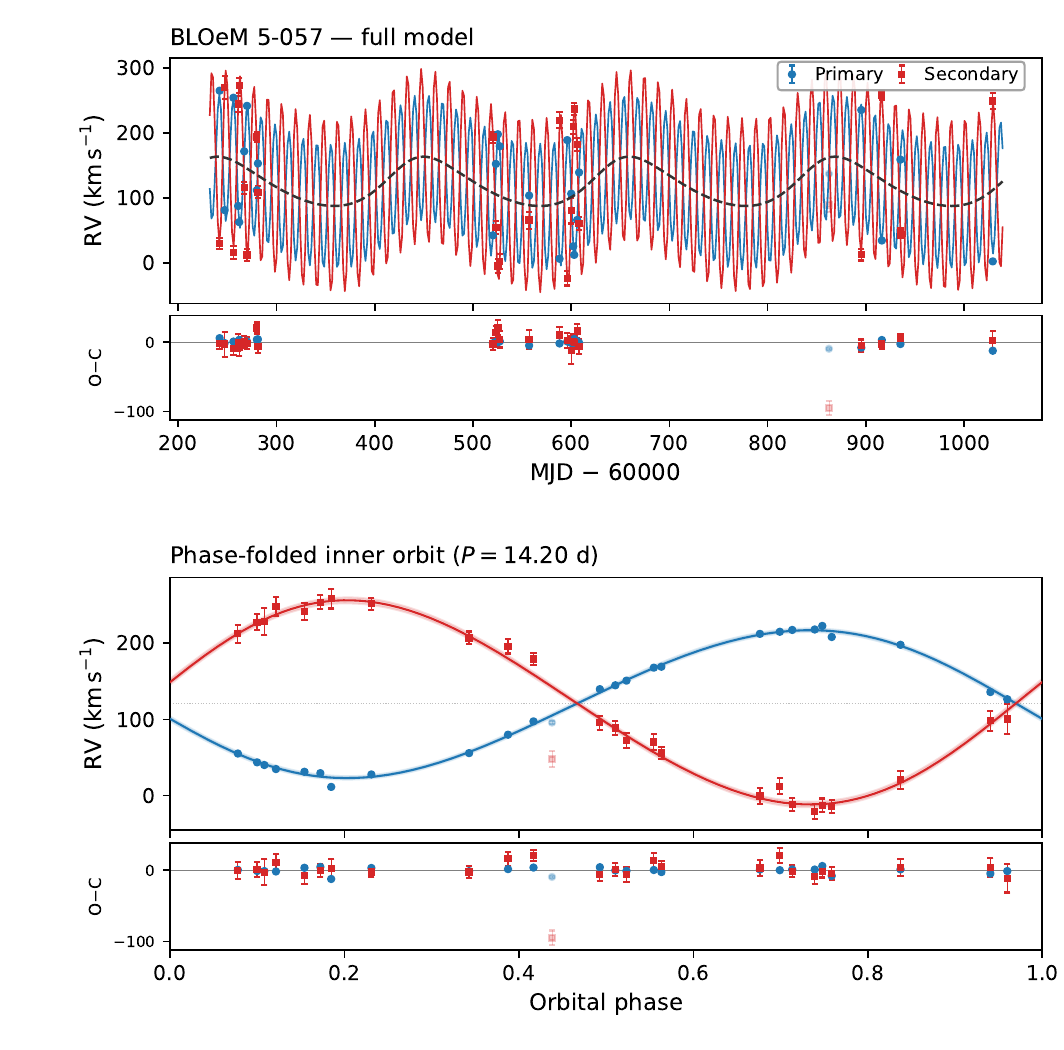}
 \caption{Joint inner$+$outer orbital solution for BLOeM~5-057 ($P_{\rm in} = 14.20$\,d, $P_{\rm out} = 209$\,d, $s = 4.4$\kms), repeated from Fig.~\ref{fig:tertiary_orbit} so that the three systems can be compared side by side.}
 \label{fig:tertiary_5057_app}
\end{figure}

\begin{figure}[!htb]
 \centering
 \includegraphics[width=0.86\columnwidth]{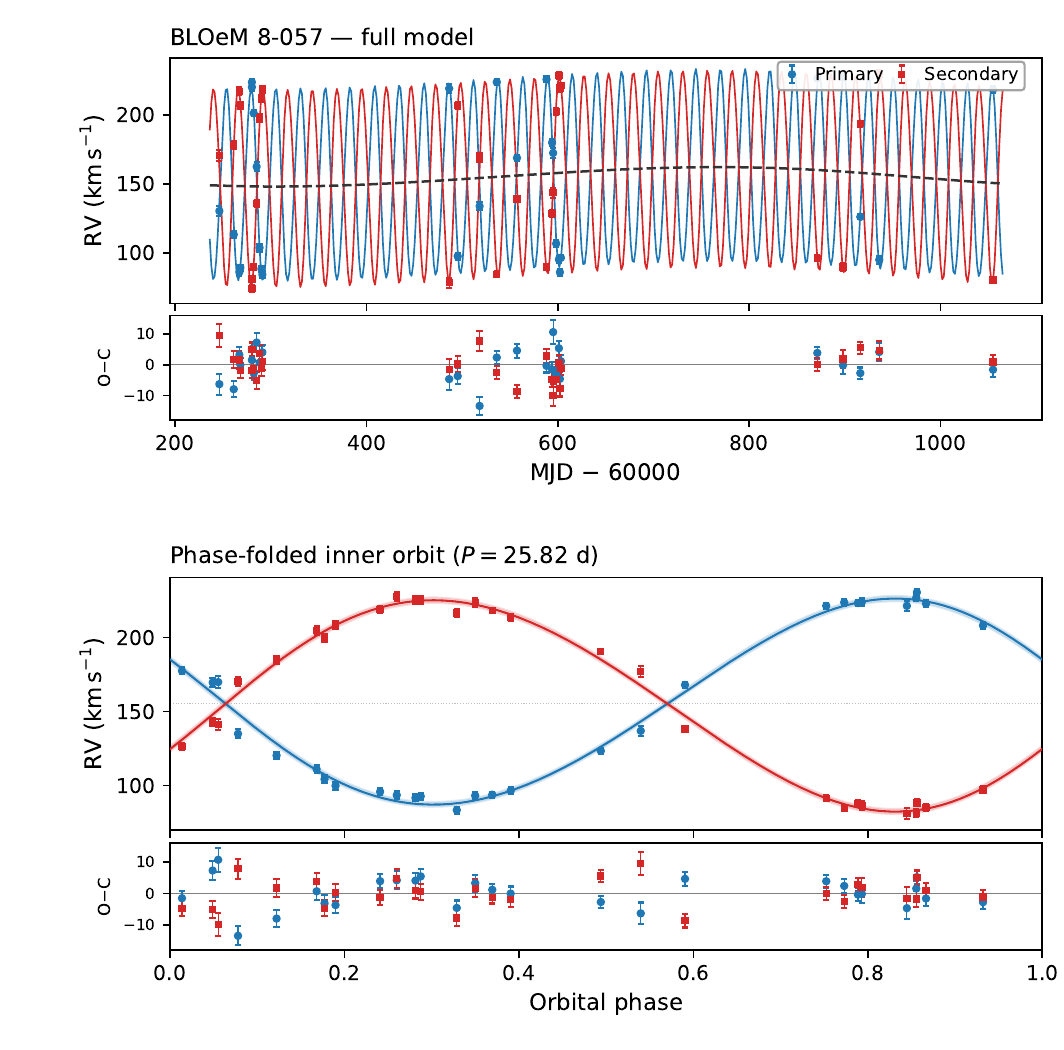}
 \caption{Joint inner$+$outer orbital solution for BLOeM~8-057 ($P_{\rm in} = 25.82$\,d, $P_{\rm out} \gtrsim 700$\,d, best fit $858$\,d, $s = 4.0$\kms). Panels and symbols as in Fig.~\ref{fig:tertiary_orbit}. The dashed curve completes less than one outer cycle over the observing baseline, so the outer period is a lower limit.}
 \label{fig:tertiary_8057}
\end{figure}

BLOeM~5-057 (Fig.~\ref{fig:tertiary_5057_app}, repeated here from Fig.~\ref{fig:tertiary_orbit}) and BLOeM~8-057 (Fig.~\ref{fig:tertiary_8057}) have double-lined inner binaries. Their outer orbits differ in how completely they are sampled: BLOeM~5-057 covers several outer cycles, whereas the dashed curve for BLOeM~8-057 rises and falls only once across the full baseline, which is the $0.94$ outer cycles quoted in Sect.~\ref{subsec:higher_order} shown directly.

\begin{figure}[!htb]
 \centering
 \includegraphics[width=0.86\columnwidth]{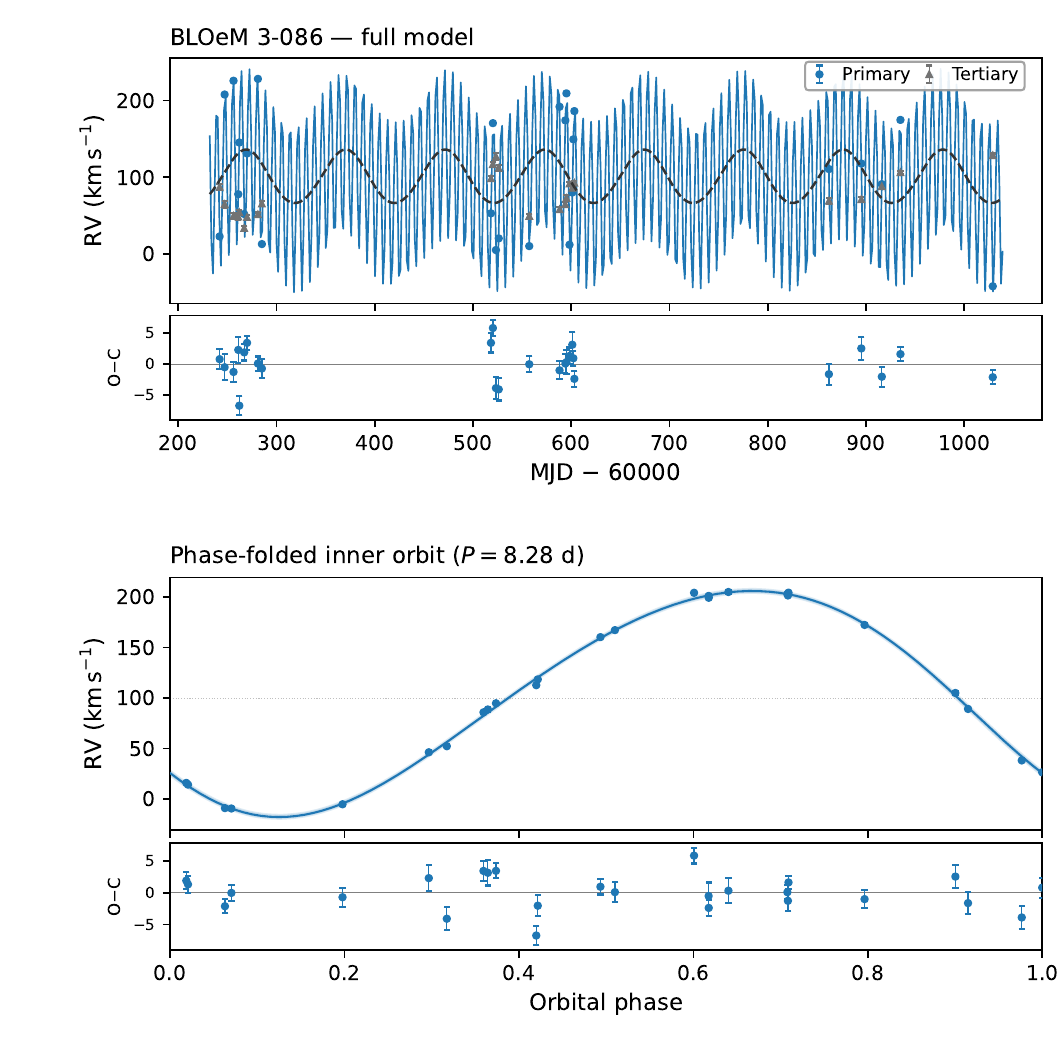}
 \caption{Joint inner$+$outer orbital solution for BLOeM~3-086 ($P_{\rm in} = 8.279$\,d, $P_{\rm out} = 101.30$\,d, $s = 3.0$\kms). The inner pair is single-lined. Blue circles are the inner primary and grey triangles the tertiary, which is plotted as data only. Panels otherwise as in Fig.~\ref{fig:tertiary_orbit}.}
 \label{fig:tertiary_3086}
\end{figure}

BLOeM~3-086 (Fig.~\ref{fig:tertiary_3086}) is the one solved system whose inner pair is single-lined, so it does not appear in the atlas below. Its second absorption component is the tertiary itself, and the tertiary is plotted as data only, since it is not part of the inner-orbit model. Its radial velocities vary in antiphase with the systemic modulation of the inner pair, as expected for a bound outer orbit.

\FloatBarrier

\subsection{Phase-folded atlas}
\label{append:atlas}

Phase-folded RV curves and best-fit Keplerian models for the 66 solved SB2 systems with a double-lined inner orbit, i.e.\ all except BLOeM~3-086 (Fig.~\ref{fig:tertiary_3086}), are shown below. For each system, the top panel displays the primary (blue circles) and secondary (red squares) RVs as a function of orbital phase, with the best-fit model curves and $1\sigma$ MCMC confidence envelopes. The bottom panel shows the residuals. Epochs excluded from the fit are shown faded, per component where only one component's RV was rejected. For the two systems fitted with separate per-component systemic velocities, BLOeM~4-056 and 8-079 (Sect.~\ref{subsec:orbital}), the dotted horizontal lines mark $\gamma_1$ and $\gamma_2$. Throughout the captions, NC / ELL / C indicate the OGLE-IV eclipsing-binary subtype (see Table~\ref{tab:sb2_list}), and non-eclipsing marks systems without an OGLE-IV counterpart. The plotted error bars are the per-epoch formal uncertainties (Sect.~\ref{subsec:rv_extraction}) and vary both between systems and between epochs of a single system. Components with rotationally broadened lines carry systematically larger uncertainties throughout, e.g.\ the primary of BLOeM~4-056 and the secondary of BLOeM~8-079, the two fastest rotators in the sample (Appendix~\ref{append:vsini}). Uncertainties also inflate at epochs where the two components are heavily blended near conjunction, most visibly for BLOeM~6-042 and 6-049. The scatter of the RVs about the model can exceed these formal error bars. The fit absorbs this excess in the RV jitter $s$ (Sect.~\ref{subsubsec:mcmc}), given in each caption. The jitter is large, for example, for BLOeM~4-095 (a probable 2+2 quadruple), 6-012 and 6-016 (near-equal components with nebular contamination, 6-012 also a possible triple), and 6-042 (an unreliable line decomposition, Appendix~\ref{append:vsini}).

\begin{figure}[!htb]
 \centering
 \includegraphics[width=\textwidth]{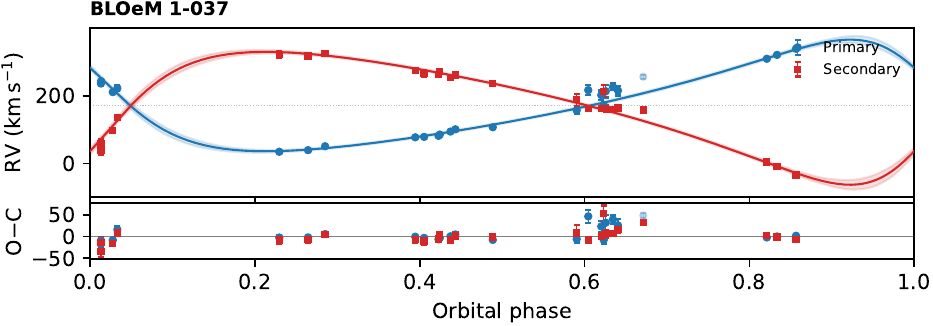}
 \caption{Phase-folded radial velocity solution for BLOeM~1-037, NC, $P = 4.9875$\,d, $e = 0.378$, $q = 0.840$, $s = 7.6$\kms. Symbols and shading as in Fig.~\ref{fig:example_orbit}. The RVs near phase 0.6 are less reliable: the two RV curves cross there, and the spectra at these phases were taken during the partial secondary eclipse.}
 \label{fig:orbit_1_037}
\end{figure}

\begin{figure}[!htb]
 \centering
 \includegraphics[width=\textwidth]{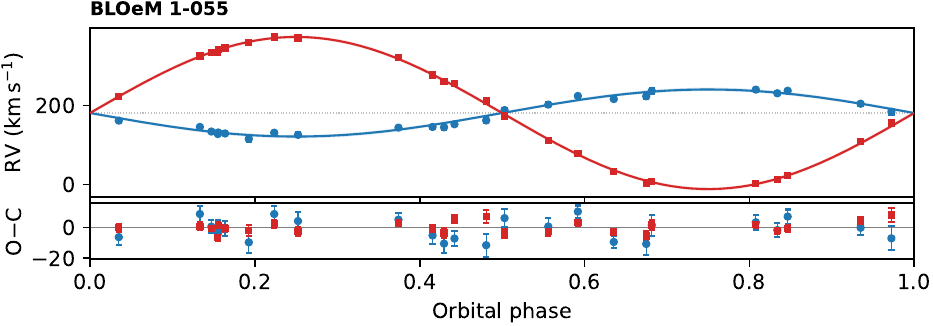}
 \caption{Phase-folded radial velocity solution for BLOeM~1-055, ELL, $P = 3.0343$\,d, $e \leq 0.020$, $q = 0.309$, $s = 2.8$\kms. Symbols and shading as in Fig.~\ref{fig:example_orbit}.}
 \label{fig:orbit_1_055}
\end{figure}

\clearpage

\begin{figure}[p]
 \centering
 \includegraphics[width=\textwidth]{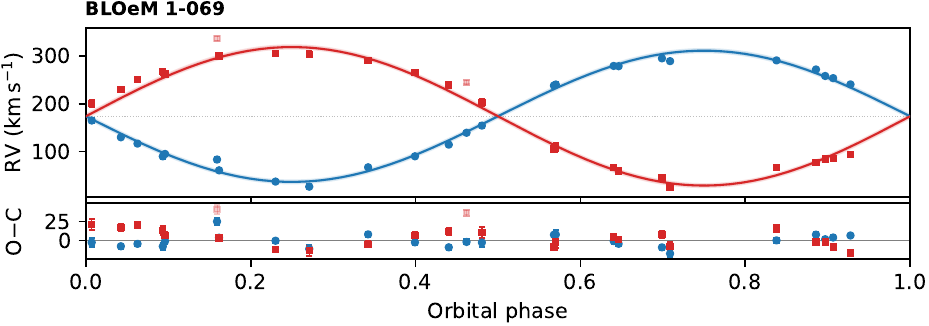}
 \caption{Phase-folded radial velocity solution for BLOeM~1-069, ELL, $P = 2.1245$\,d, $e \leq 0.050$, $q = 0.947$, $s = 8.2$\kms. Symbols and shading as in Fig.~\ref{fig:example_orbit}.}
 \label{fig:orbit_1_069}
\end{figure}

\begin{figure}[p]
 \centering
 \includegraphics[width=\textwidth]{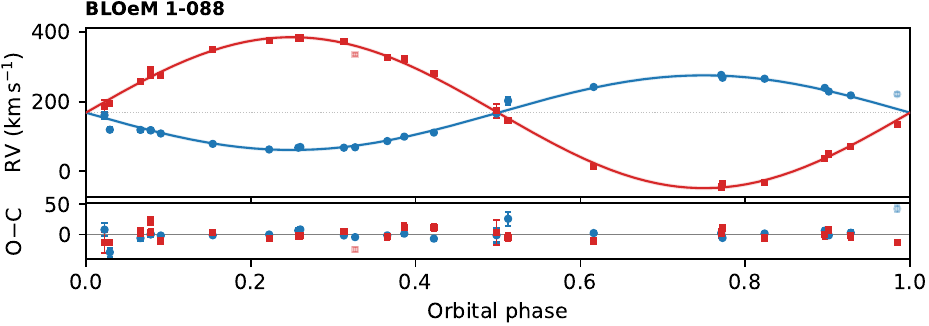}
 \caption{Phase-folded radial velocity solution for BLOeM~1-088, ELL, $P = 1.7920$\,d, $e \leq 0.031$, $q = 0.494$, $s = 6.0$\kms. Symbols and shading as in Fig.~\ref{fig:example_orbit}.}
 \label{fig:orbit_1_088}
\end{figure}

\begin{figure}[p]
 \centering
 \includegraphics[width=\textwidth]{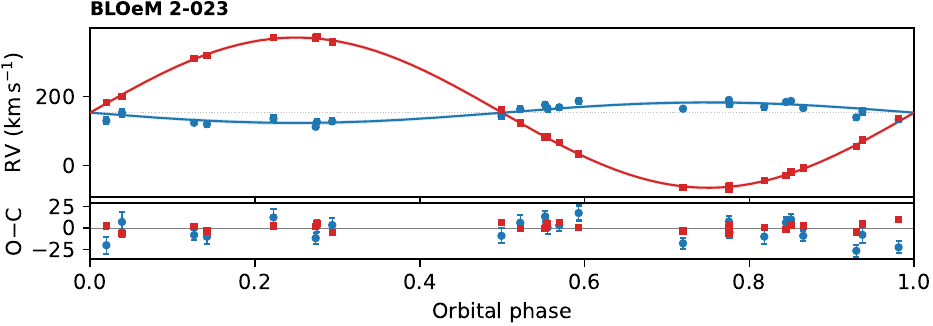}
 \caption{Phase-folded radial velocity solution for BLOeM~2-023, ELL, $P = 4.6726$\,d, $e \leq 0.025$, $q = 0.136$, $s = 5.3$\kms. Symbols and shading as in Fig.~\ref{fig:example_orbit}.}
 \label{fig:orbit_2_023}
\end{figure}

\clearpage

\begin{figure}[p]
 \centering
 \includegraphics[width=\textwidth]{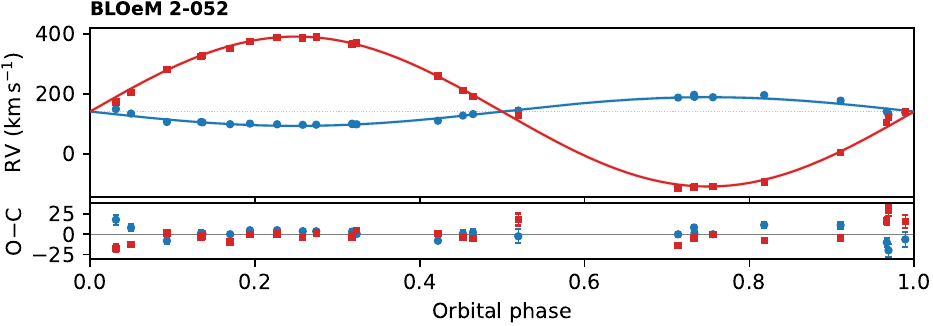}
 \caption{Phase-folded radial velocity solution for BLOeM~2-052, NC, $P = 3.8209$\,d, $e \leq 0.033$, $q = 0.192$, $s = 6.9$\kms. Symbols and shading as in Fig.~\ref{fig:example_orbit}.}
 \label{fig:orbit_2_052}
\end{figure}

\begin{figure}[p]
 \centering
 \includegraphics[width=\textwidth]{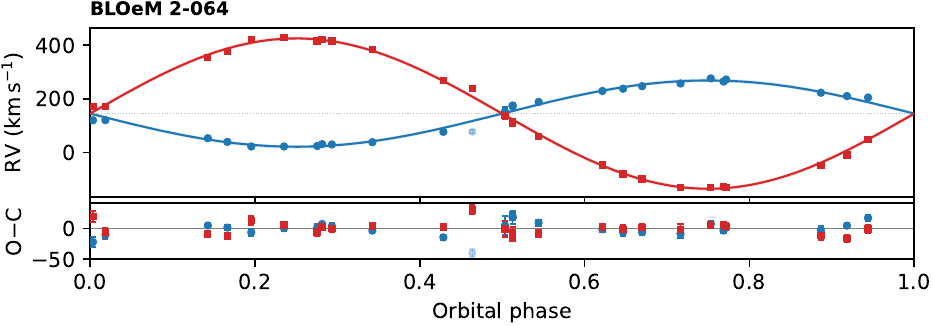}
 \caption{Phase-folded radial velocity solution for BLOeM~2-064, NC, $P = 2.5783$\,d, $e \leq 0.012$, $q = 0.441$, $s = 6.9$\kms. Symbols and shading as in Fig.~\ref{fig:example_orbit}.}
 \label{fig:orbit_2_064}
\end{figure}

\begin{figure}[p]
 \centering
 \includegraphics[width=\textwidth]{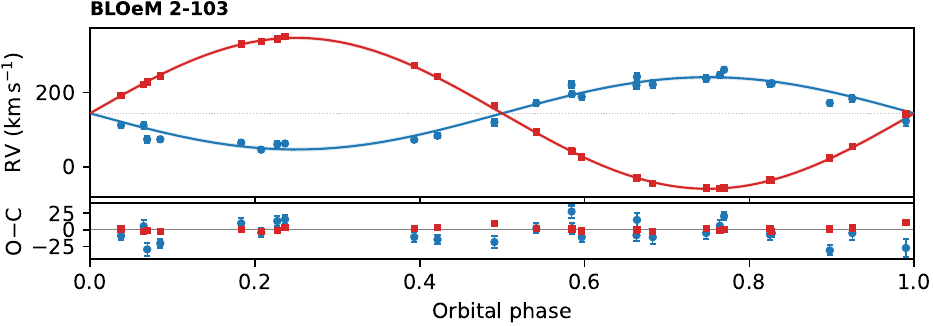}
 \caption{Phase-folded radial velocity solution for BLOeM~2-103, ELL, $P = 3.3449$\,d, $e \leq 0.030$, $q = 0.479$, $s = 5.5$\kms. Symbols and shading as in Fig.~\ref{fig:example_orbit}.}
 \label{fig:orbit_2_103}
\end{figure}

\clearpage

\begin{figure}[p]
 \centering
 \includegraphics[width=\textwidth]{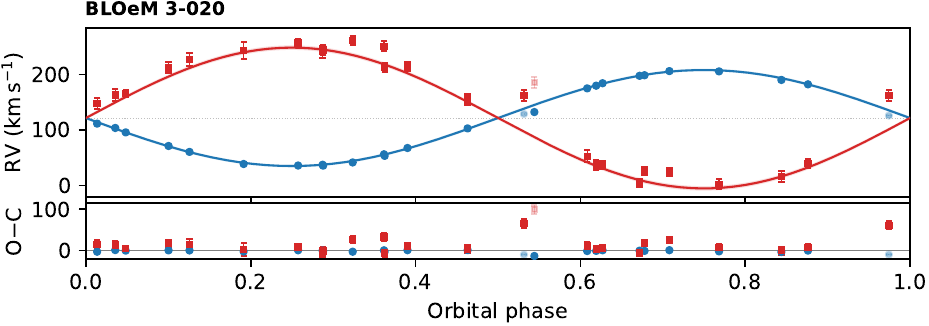}
 \caption{Phase-folded radial velocity solution for BLOeM~3-020, non-eclipsing, $P = 3.3641$\,d, $e \leq 0.023$, $q = 0.682$, $s = 0.7$\kms. Symbols and shading as in Fig.~\ref{fig:example_orbit}.}
 \label{fig:orbit_3_020}
\end{figure}

\begin{figure}[p]
 \centering
 \includegraphics[width=\textwidth]{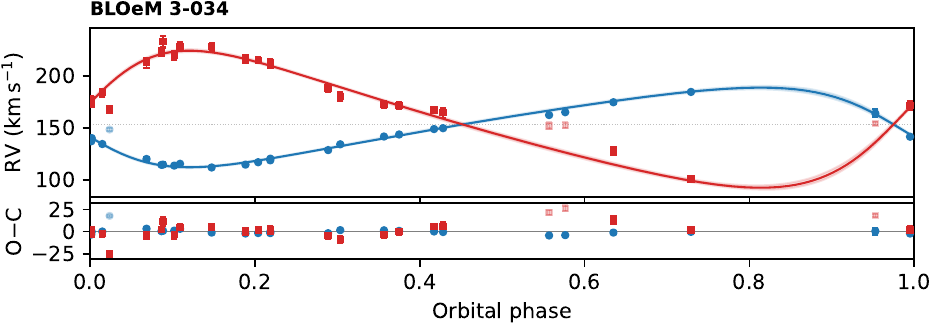}
 \caption{Phase-folded radial velocity solution for BLOeM~3-034, non-eclipsing, $P = 69.39$\,d, $e = 0.317$, $q = 0.582$, $s = 1.0$\kms. Symbols and shading as in Fig.~\ref{fig:example_orbit}.}
 \label{fig:orbit_3_034}
\end{figure}

\begin{figure}[p]
 \centering
 \includegraphics[width=\textwidth]{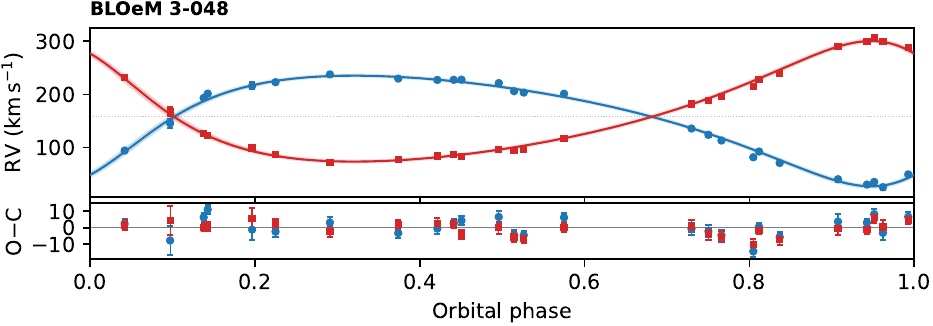}
 \caption{Phase-folded radial velocity solution for BLOeM~3-048, non-eclipsing, $P = 6.8531$\,d, $e = 0.323$, $q = 0.918$, $s = 4.4$\kms. Symbols and shading as in Fig.~\ref{fig:example_orbit}.}
 \label{fig:orbit_3_048}
\end{figure}

\clearpage

\begin{figure}[p]
 \centering
 \includegraphics[width=\textwidth]{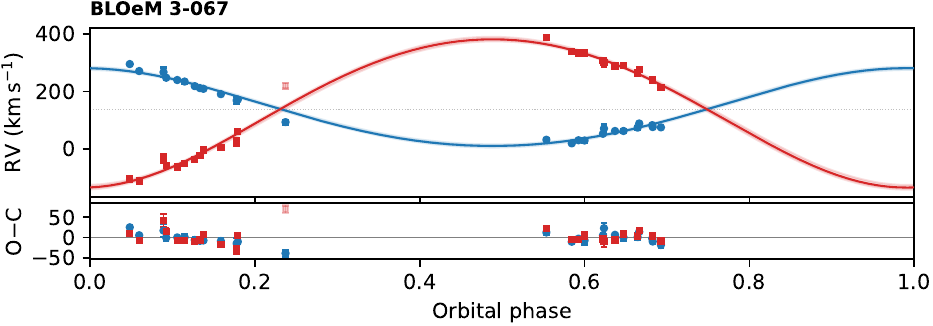}
 \caption{Phase-folded radial velocity solution for BLOeM~3-067, NC, $P = 2.0004$\,d, $e = 0.057$, $q = 0.525$, $s = 9.6$\kms. Symbols and shading as in Fig.~\ref{fig:example_orbit}.}
 \label{fig:orbit_3_067}
\end{figure}

\begin{figure}[p]
 \centering
 \includegraphics[width=\textwidth]{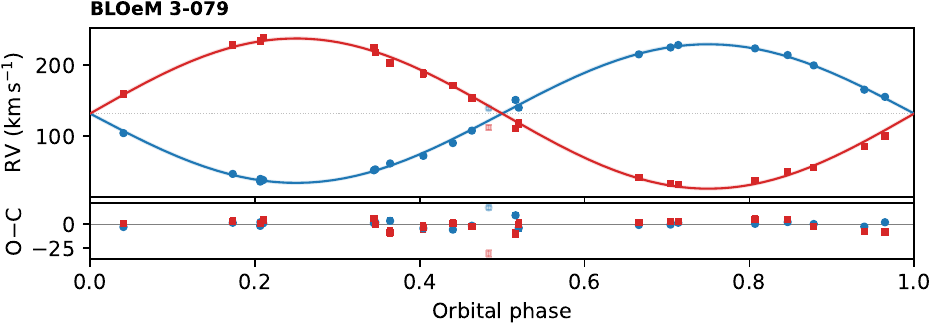}
 \caption{Phase-folded radial velocity solution for BLOeM~3-079, ELL, $P = 2.9393$\,d, $e \leq 0.024$, $q = 0.923$, $s = 3.0$\kms. Symbols and shading as in Fig.~\ref{fig:example_orbit}.}
 \label{fig:orbit_3_079}
\end{figure}

\begin{figure}[p]
 \centering
 \includegraphics[width=\textwidth]{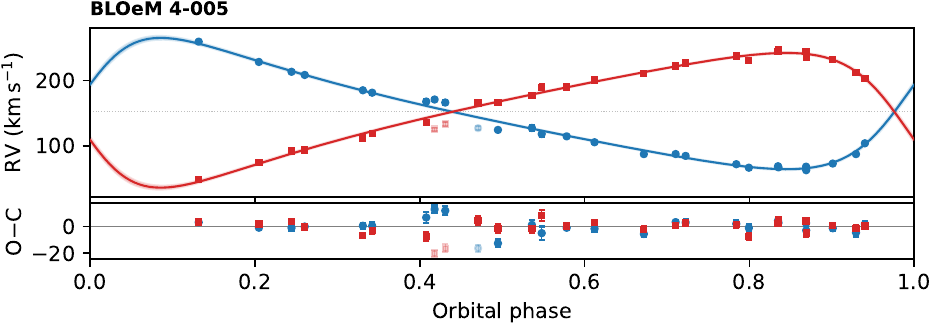}
 \caption{Phase-folded radial velocity solution for BLOeM~4-005, non-eclipsing, $P = 31.21$\,d, $e = 0.435$, $q = 0.975$, $s = 3.1$\kms. Symbols and shading as in Fig.~\ref{fig:example_orbit}.}
 \label{fig:orbit_4_005}
\end{figure}

\clearpage

\begin{figure}[p]
 \centering
 \includegraphics[width=\textwidth]{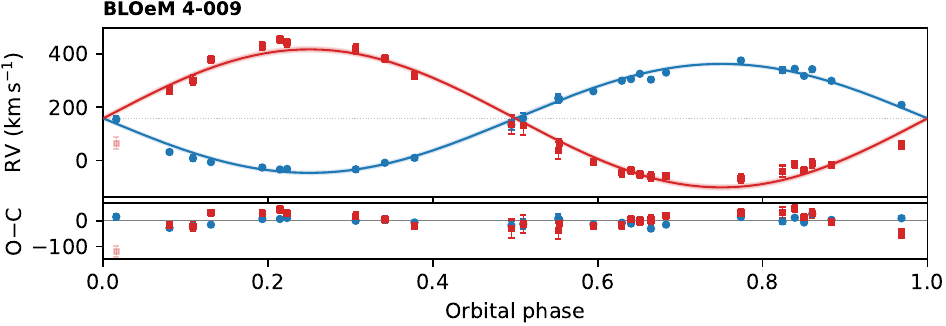}
 \caption{Phase-folded radial velocity solution for BLOeM~4-009, NC, $P = 1.4172$\,d, $e \leq 0.091$, $q = 0.789$, $s_1 = 12.4$ and $s_2 = 23.3$\kms. Symbols and shading as in Fig.~\ref{fig:example_orbit}.}
 \label{fig:orbit_4_009}
\end{figure}

\begin{figure}[p]
 \centering
 \includegraphics[width=\textwidth]{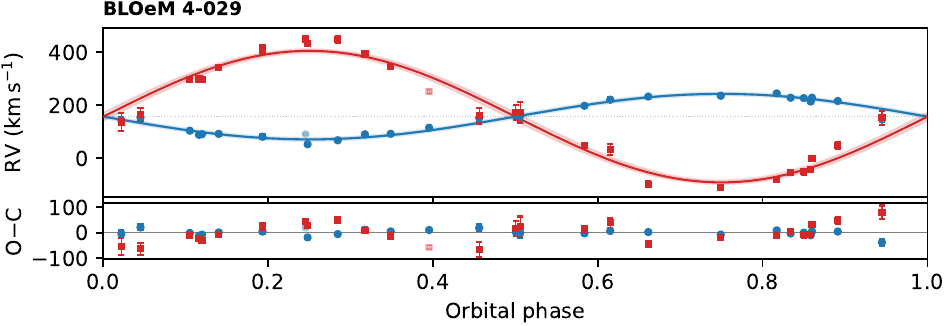}
 \caption{Phase-folded radial velocity solution for BLOeM~4-029, NC, $P = 1.5229$\,d, $e \leq 0.096$, $q = 0.346$, $s = 17.5$\kms. Symbols and shading as in Fig.~\ref{fig:example_orbit}.}
 \label{fig:orbit_4_029}
\end{figure}

\begin{figure}[p]
 \centering
 \includegraphics[width=\textwidth]{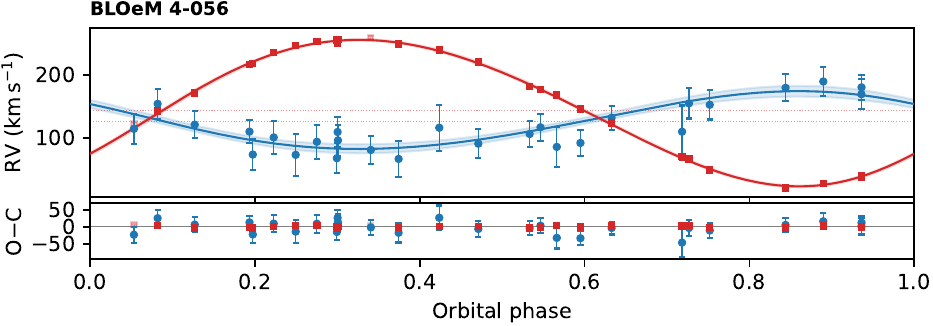}
 \caption{Phase-folded radial velocity solution for BLOeM~4-056, NC, $P = 41.48$\,d, $e = 0.064$, $q = 0.395$, $s = 1.2$\kms. Symbols and shading as in Fig.~\ref{fig:example_orbit}.}
 \label{fig:orbit_4_056}
\end{figure}

\clearpage

\begin{figure}[p]
 \centering
 \includegraphics[width=\textwidth]{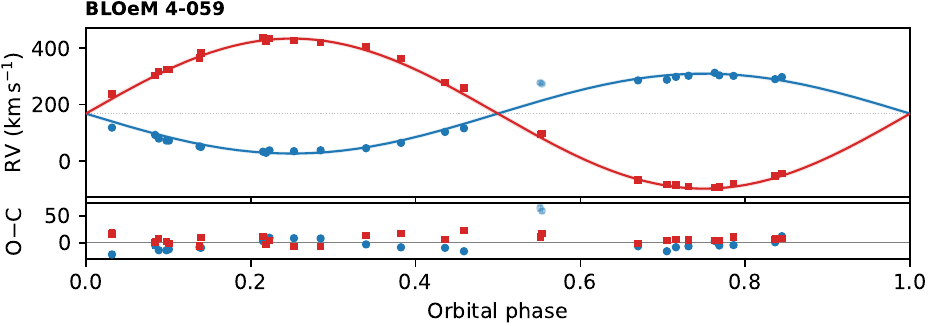}
 \caption{Phase-folded radial velocity solution for BLOeM~4-059, NC, $P = 1.9486$\,d, $e \leq 0.029$, $q = 0.532$, $s = 9.4$\kms. Symbols and shading as in Fig.~\ref{fig:example_orbit}.}
 \label{fig:orbit_4_059}
\end{figure}

\begin{figure}[p]
 \centering
 \includegraphics[width=\textwidth]{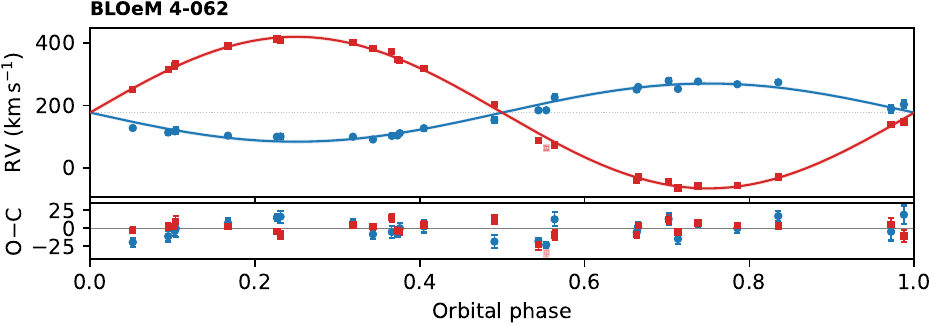}
 \caption{Phase-folded radial velocity solution for BLOeM~4-062, ELL, $P = 2.7065$\,d, $e \leq 0.030$, $q = 0.384$, $s = 7.9$\kms. Symbols and shading as in Fig.~\ref{fig:example_orbit}.}
 \label{fig:orbit_4_062}
\end{figure}

\begin{figure}[p]
 \centering
 \includegraphics[width=\textwidth]{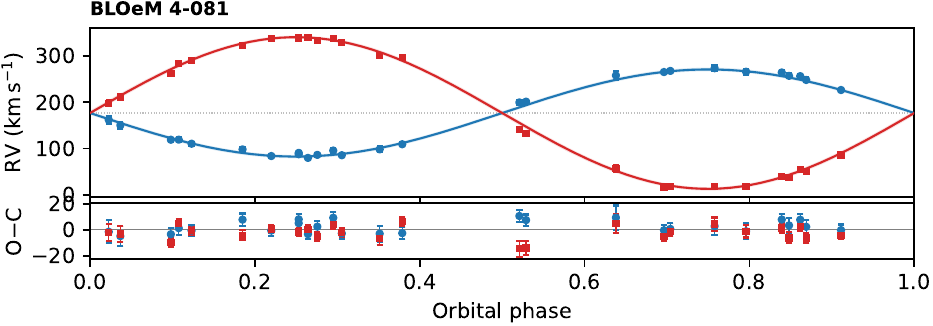}
 \caption{Phase-folded radial velocity solution for BLOeM~4-081, non-eclipsing, $P = 1.4555$\,d, $e \leq 0.016$, $q = 0.575$, $s = 3.0$\kms. Symbols and shading as in Fig.~\ref{fig:example_orbit}.}
 \label{fig:orbit_4_081}
\end{figure}

\clearpage

\begin{figure}[p]
 \centering
 \includegraphics[width=\textwidth]{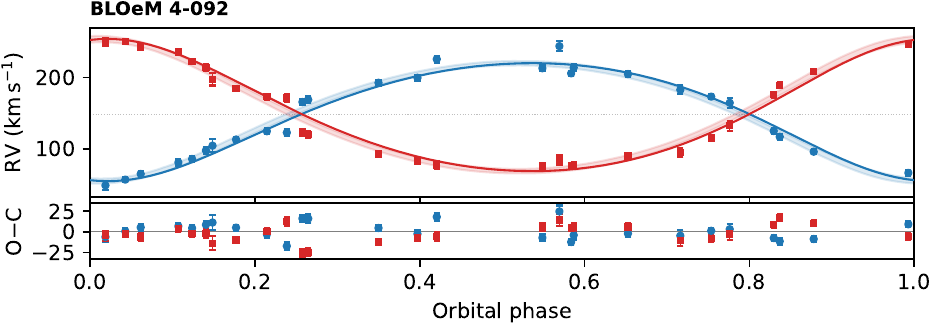}
 \caption{Phase-folded radial velocity solution for BLOeM~4-092, non-eclipsing, $P = 16.79$\,d, $e = 0.139$, $q = 0.893$, $s = 8.2$\kms. Symbols and shading as in Fig.~\ref{fig:example_orbit}.}
 \label{fig:orbit_4_092}
\end{figure}

\begin{figure}[p]
 \centering
 \includegraphics[width=\textwidth]{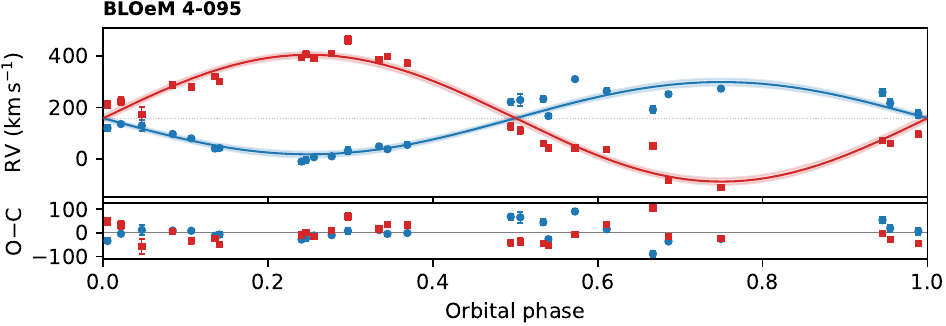}
 \caption{Phase-folded radial velocity solution for BLOeM~4-095, NC, SB3, $P = 1.5739$\,d, $e \leq 0.202$, $q = 0.570$, $s = 38.5$\kms, probable 2+2 quadruple. Symbols and shading as in Fig.~\ref{fig:example_orbit}.}
 \label{fig:orbit_4_095}
\end{figure}

\begin{figure}[p]
 \centering
 \includegraphics[width=\textwidth]{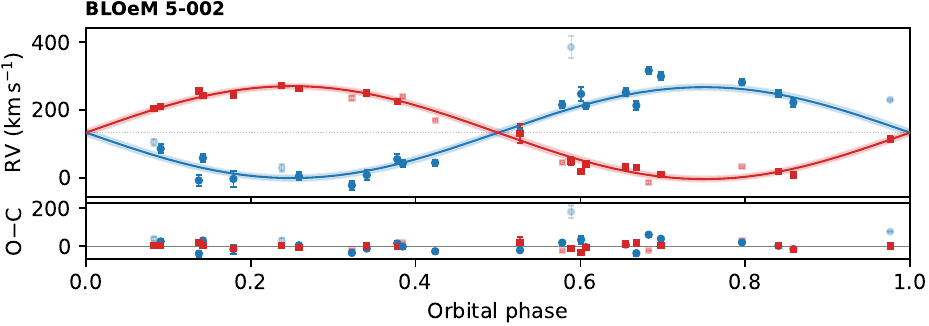}
 \caption{Phase-folded radial velocity solution for BLOeM~5-002, NC, $P = 2.0608$\,d, $e \leq 0.100$, $q = 0.978$, $s = 17.0$\kms, probable 2+2 quadruple. Symbols and shading as in Fig.~\ref{fig:example_orbit}.}
 \label{fig:orbit_5_002}
\end{figure}

\clearpage

\begin{figure}[p]
 \centering
 \includegraphics[width=\textwidth]{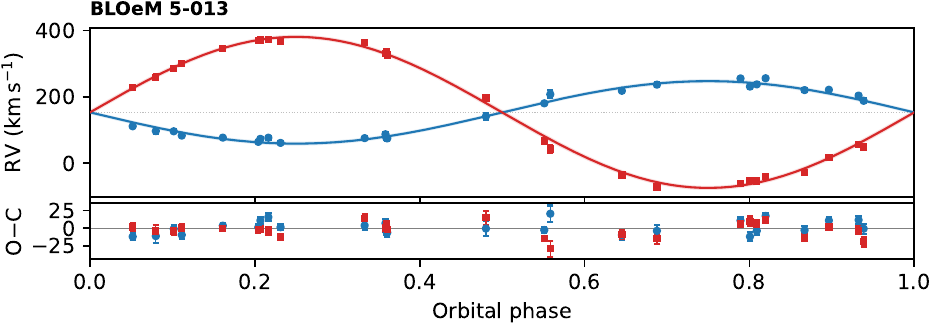}
 \caption{Phase-folded radial velocity solution for BLOeM~5-013, NC, $P = 3.5099$\,d, $e \leq 0.029$, $q = 0.414$, $s = 7.6$\kms. Symbols and shading as in Fig.~\ref{fig:example_orbit}.}
 \label{fig:orbit_5_013}
\end{figure}

\begin{figure}[p]
 \centering
 \includegraphics[width=\textwidth]{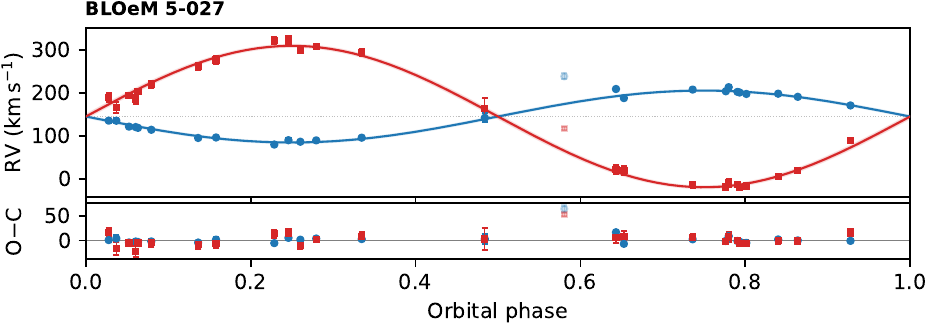}
 \caption{Phase-folded radial velocity solution for BLOeM~5-027, ELL, $P = 1.4632$\,d, $e \leq 0.037$, $q = 0.367$, $s = 2.5$\kms. Symbols and shading as in Fig.~\ref{fig:example_orbit}.}
 \label{fig:orbit_5_027}
\end{figure}

\begin{figure}[p]
 \centering
 \includegraphics[width=\textwidth]{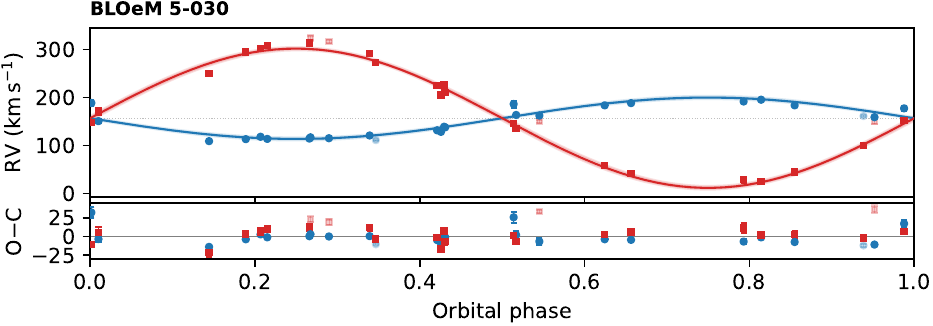}
 \caption{Phase-folded radial velocity solution for BLOeM~5-030, ELL, $P = 2.6384$\,d, $e \leq 0.087$, $q = 0.297$, $s = 8.7$\kms. Symbols and shading as in Fig.~\ref{fig:example_orbit}.}
 \label{fig:orbit_5_030}
\end{figure}

\clearpage

\begin{figure}[p]
 \centering
 \includegraphics[width=\textwidth]{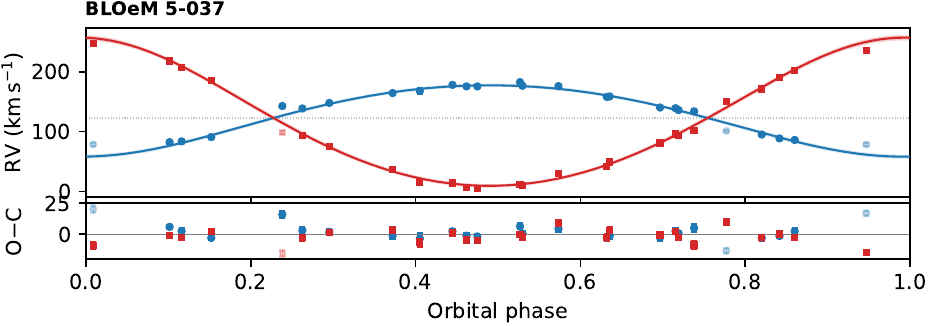}
 \caption{Phase-folded radial velocity solution for BLOeM~5-037, ELL, $P = 2.7223$\,d, $e = 0.085$, $q = 0.482$, $s = 2.7$\kms. Symbols and shading as in Fig.~\ref{fig:example_orbit}.}
 \label{fig:orbit_5_037}
\end{figure}

\begin{figure}[p]
 \centering
 \includegraphics[width=\textwidth]{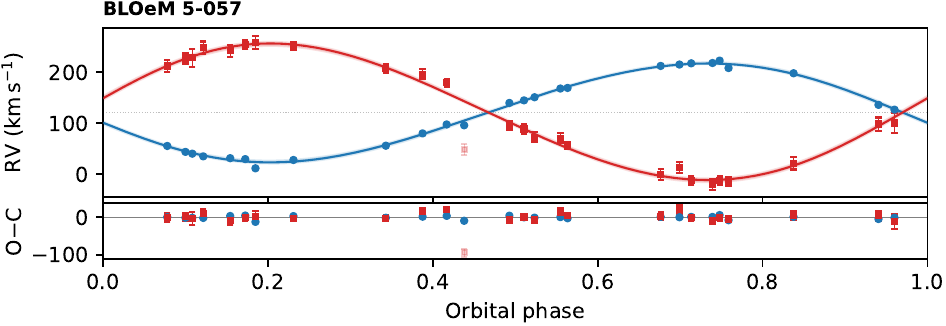}
 \caption{Phase-folded radial velocity solution for BLOeM~5-057, non-eclipsing, $P = 14.20$\,d, $e = 0.051$, $q = 0.724$, $s = 4.4$\kms, tertiary detected. Symbols and shading as in Fig.~\ref{fig:example_orbit}.}
 \label{fig:orbit_5_057}
\end{figure}

\begin{figure}[p]
 \centering
 \includegraphics[width=\textwidth]{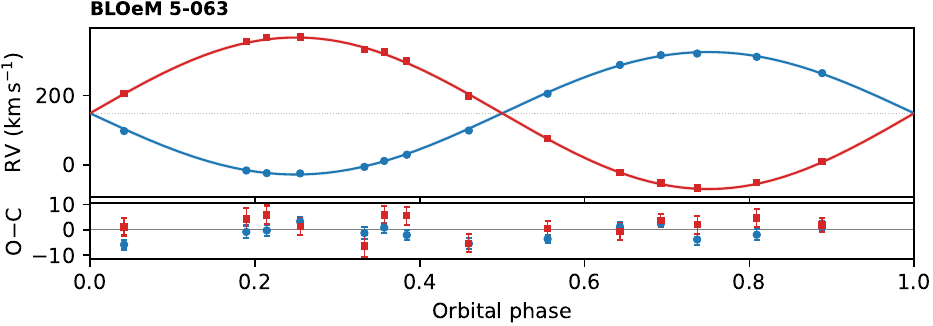}
 \caption{Phase-folded radial velocity solution for BLOeM~5-063, ELL, $P = 1.9380$\,d, $e \leq 0.011$, $q = 0.808$, $s = 2.7$\kms. Symbols and shading as in Fig.~\ref{fig:example_orbit}.}
 \label{fig:orbit_5_063}
\end{figure}

\clearpage

\begin{figure}[p]
 \centering
 \includegraphics[width=\textwidth]{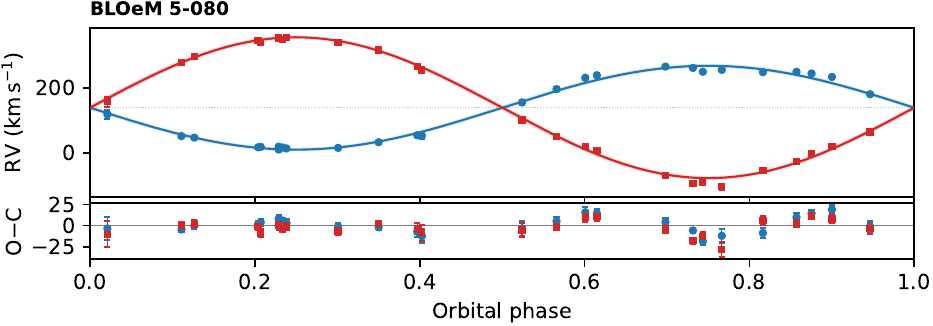}
 \caption{Phase-folded radial velocity solution for BLOeM~5-080, ELL, $P = 1.4423$\,d, $e \leq 0.033$, $q = 0.595$, $s = 7.6$\kms. Symbols and shading as in Fig.~\ref{fig:example_orbit}.}
 \label{fig:orbit_5_080}
\end{figure}

\begin{figure}[p]
 \centering
 \includegraphics[width=\textwidth]{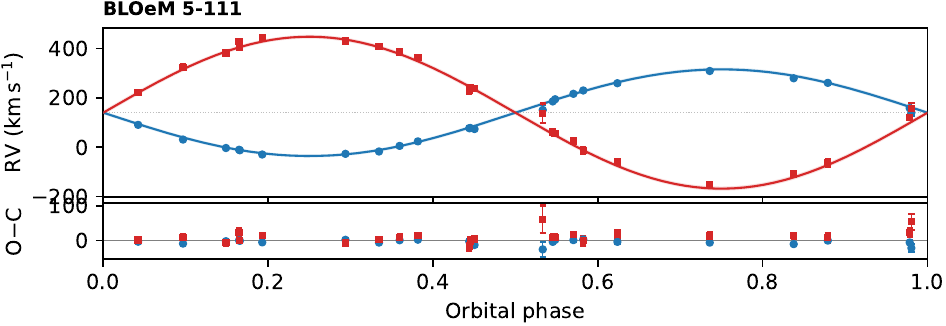}
 \caption{Phase-folded radial velocity solution for BLOeM~5-111, NC, $P = 1.0173$\,d, $e \leq 0.025$, $q = 0.570$, $s = 4.0$\kms. Symbols and shading as in Fig.~\ref{fig:example_orbit}.}
 \label{fig:orbit_5_111}
\end{figure}

\begin{figure}[p]
 \centering
 \includegraphics[width=\textwidth]{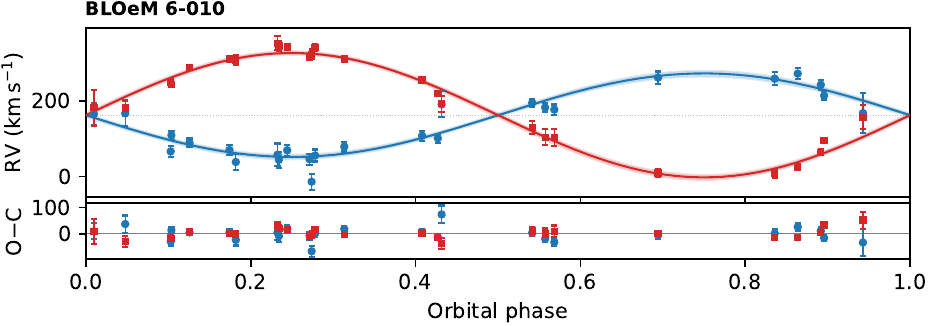}
 \caption{Phase-folded radial velocity solution for BLOeM~6-010, NC, $P = 1.2112$\,d, $e \leq 0.050$, $q = 0.672$, $s = 13.1$\kms. Symbols and shading as in Fig.~\ref{fig:example_orbit}.}
 \label{fig:orbit_6_010}
\end{figure}

\clearpage

\begin{figure}[p]
 \centering
 \includegraphics[width=\textwidth]{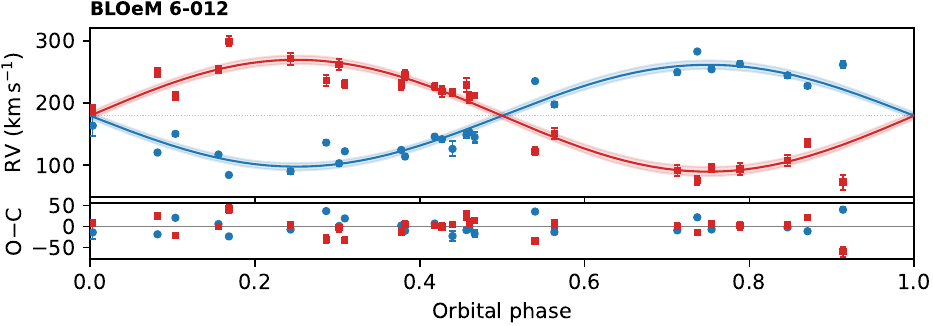}
 \caption{Phase-folded radial velocity solution for BLOeM~6-012, non-eclipsing, SB3?, $P = 4.1137$\,d, $e \leq 0.128$, $q = 0.911$, $s = 19.2$\kms. Symbols and shading as in Fig.~\ref{fig:example_orbit}.}
 \label{fig:orbit_6_012}
\end{figure}

\begin{figure}[p]
 \centering
 \includegraphics[width=\textwidth]{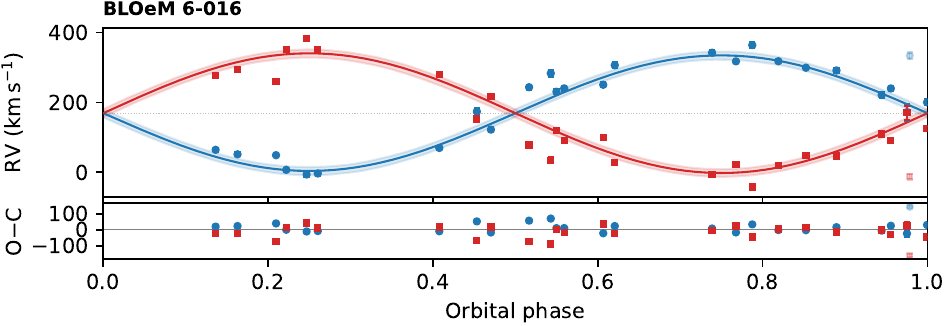}
 \caption{Phase-folded radial velocity solution for BLOeM~6-016, NC, $P = 1.0770$\,d, $e \leq 0.225$, $q = 0.966$, $s = 34.3$\kms. Symbols and shading as in Fig.~\ref{fig:example_orbit}.}
 \label{fig:orbit_6_016}
\end{figure}

\begin{figure}[p]
 \centering
 \includegraphics[width=\textwidth]{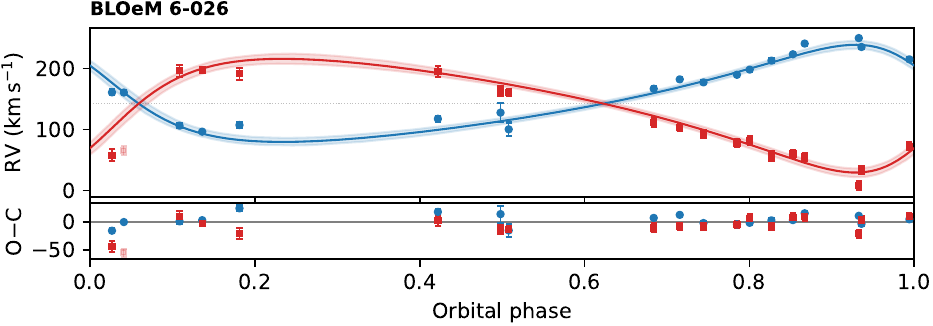}
 \caption{Phase-folded radial velocity solution for BLOeM~6-026, non-eclipsing, $P = 73.08$\,d, $e = 0.372$, $q = 0.854$, $s = 12.1$\kms. Symbols and shading as in Fig.~\ref{fig:example_orbit}.}
 \label{fig:orbit_6_026}
\end{figure}

\clearpage

\begin{figure}[p]
 \centering
 \includegraphics[width=\textwidth]{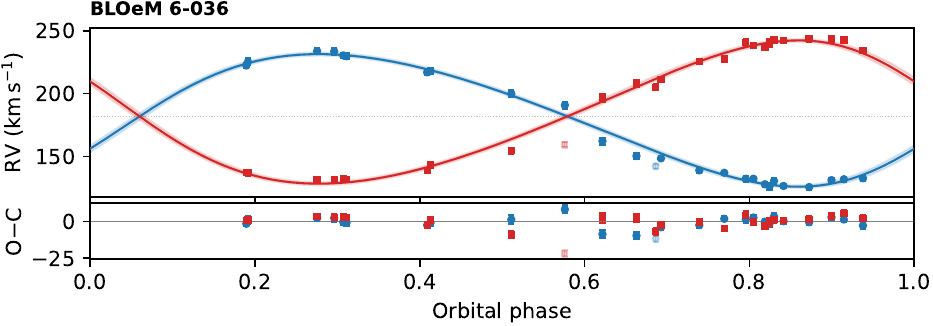}
 \caption{Phase-folded radial velocity solution for BLOeM~6-036, non-eclipsing, $P = 45.20$\,d, $e = 0.142$, $q = 0.925$, $s = 2.7$\kms. Symbols and shading as in Fig.~\ref{fig:example_orbit}.}
 \label{fig:orbit_6_036}
\end{figure}

\begin{figure}[p]
 \centering
 \includegraphics[width=\textwidth]{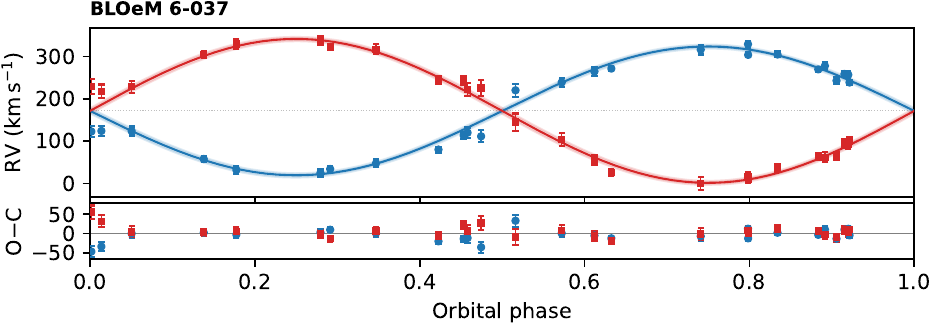}
 \caption{Phase-folded radial velocity solution for BLOeM~6-037, ELL, $P = 0.6872$\,d, $e \leq 0.073$, $q = 0.895$, $s = 12.6$\kms. Symbols and shading as in Fig.~\ref{fig:example_orbit}.}
 \label{fig:orbit_6_037}
\end{figure}

\begin{figure}[p]
 \centering
 \includegraphics[width=\textwidth]{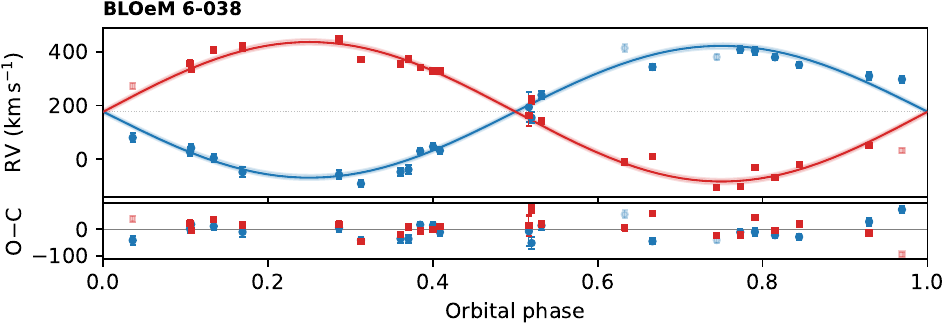}
 \caption{Phase-folded radial velocity solution for BLOeM~6-038, NC, $P = 1.2141$\,d, $e \leq 0.123$, $q = 0.945$, $s = 26.8$\kms. Symbols and shading as in Fig.~\ref{fig:example_orbit}.}
 \label{fig:orbit_6_038}
\end{figure}

\clearpage

\begin{figure}[p]
 \centering
 \includegraphics[width=\textwidth]{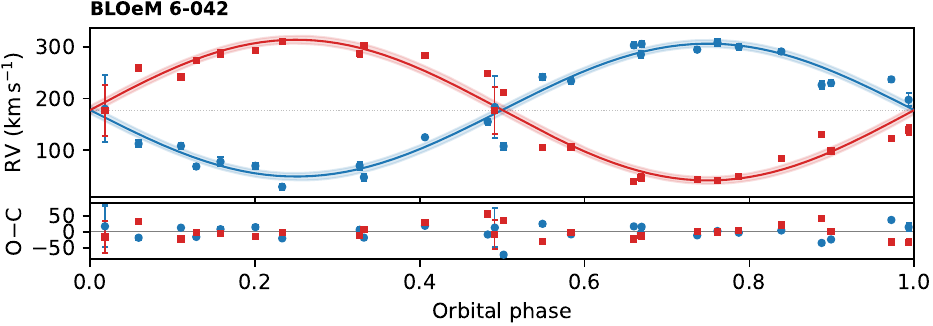}
 \caption{Phase-folded radial velocity solution for BLOeM~6-042, non-eclipsing, $P = 11.37$\,d, $e \leq 0.148$, $q = 0.944$, $s = 21.2$\kms. Symbols and shading as in Fig.~\ref{fig:example_orbit}.}
 \label{fig:orbit_6_042}
\end{figure}

\begin{figure}[p]
 \centering
 \includegraphics[width=\textwidth]{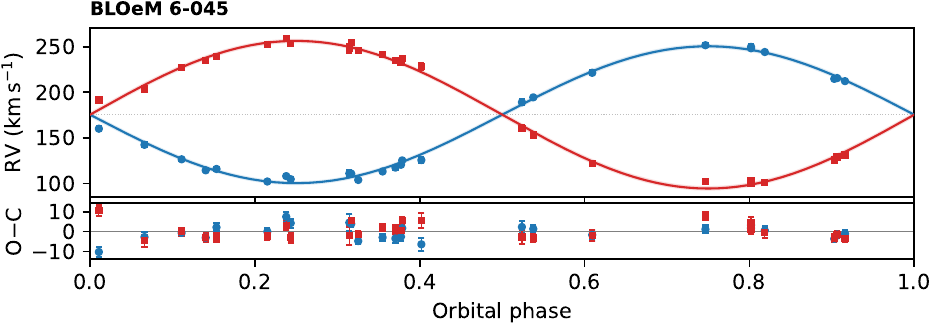}
 \caption{Phase-folded radial velocity solution for BLOeM~6-045, non-eclipsing, $P = 5.0245$\,d, $e \leq 0.040$, $q = 0.927$, $s = 3.3$\kms. Symbols and shading as in Fig.~\ref{fig:example_orbit}.}
 \label{fig:orbit_6_045}
\end{figure}

\begin{figure}[p]
 \centering
 \includegraphics[width=\textwidth]{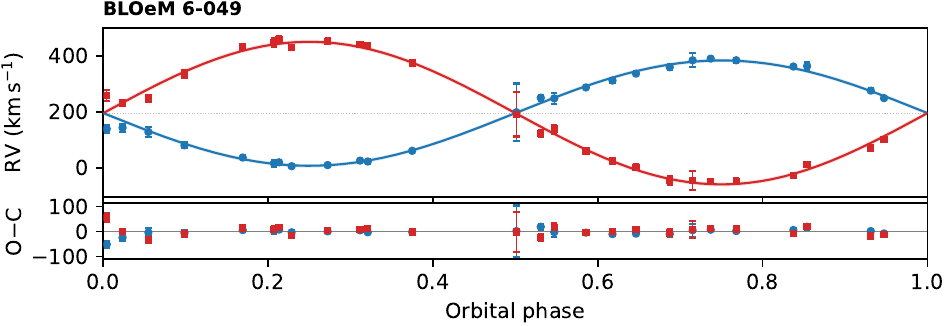}
 \caption{Phase-folded radial velocity solution for BLOeM~6-049, NC, $P = 1.0935$\,d, $e \leq 0.031$, $q = 0.739$, $s = 5.3$\kms. Symbols and shading as in Fig.~\ref{fig:example_orbit}.}
 \label{fig:orbit_6_049}
\end{figure}

\clearpage

\begin{figure}[p]
 \centering
 \includegraphics[width=\textwidth]{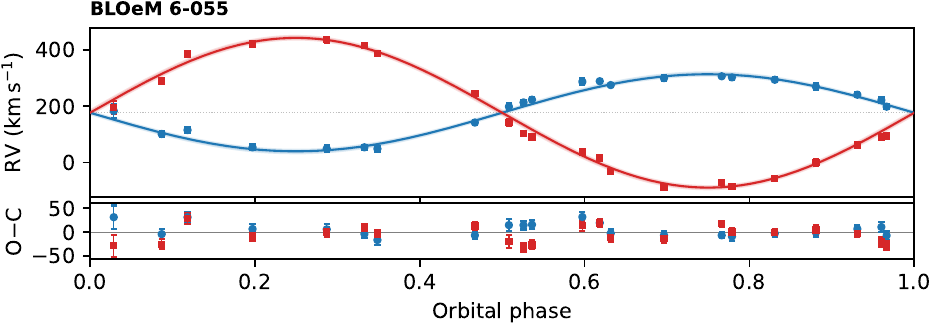}
 \caption{Phase-folded radial velocity solution for BLOeM~6-055, NC, $P = 1.5438$\,d, $e \leq 0.071$, $q = 0.515$, $s = 13.6$\kms. Symbols and shading as in Fig.~\ref{fig:example_orbit}.}
 \label{fig:orbit_6_055}
\end{figure}

\begin{figure}[p]
 \centering
 \includegraphics[width=\textwidth]{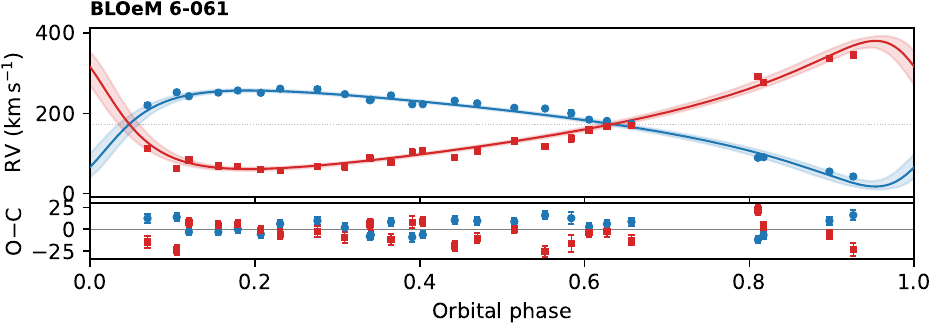}
 \caption{Phase-folded radial velocity solution for BLOeM~6-061, NC, $P = 6.5267$\,d, $e = 0.502$, $q = 0.745$, $s = 10.1$\kms. Symbols and shading as in Fig.~\ref{fig:example_orbit}.}
 \label{fig:orbit_6_061}
\end{figure}

\begin{figure}[p]
 \centering
 \includegraphics[width=\textwidth]{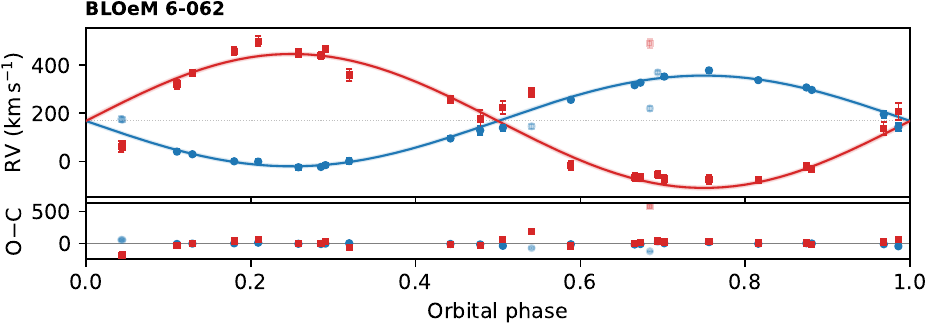}
 \caption{Phase-folded radial velocity solution for BLOeM~6-062, NC, SB3, $P = 1.1335$\,d, $e \leq 0.042$, $q = 0.677$, $s = 12.3$\kms. Symbols and shading as in Fig.~\ref{fig:example_orbit}.}
 \label{fig:orbit_6_062}
\end{figure}

\clearpage

\begin{figure}[p]
 \centering
 \includegraphics[width=\textwidth]{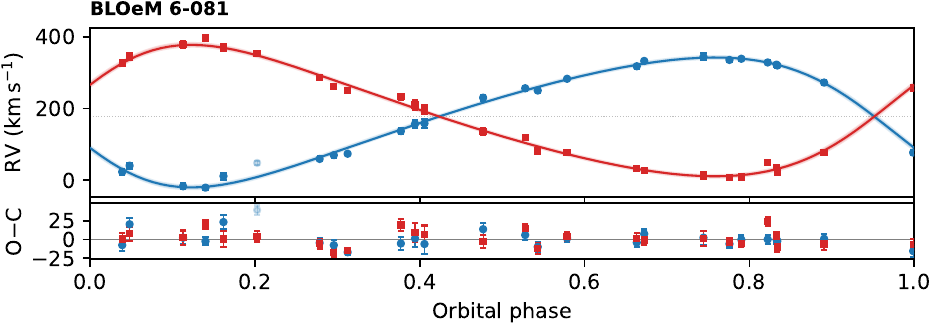}
 \caption{Phase-folded radial velocity solution for BLOeM~6-081, non-eclipsing, $P = 2.5350$\,d, $e = 0.232$, $q = 0.988$, $s = 8.7$\kms. Symbols and shading as in Fig.~\ref{fig:example_orbit}.}
 \label{fig:orbit_6_081}
\end{figure}

\begin{figure}[p]
 \centering
 \includegraphics[width=\textwidth]{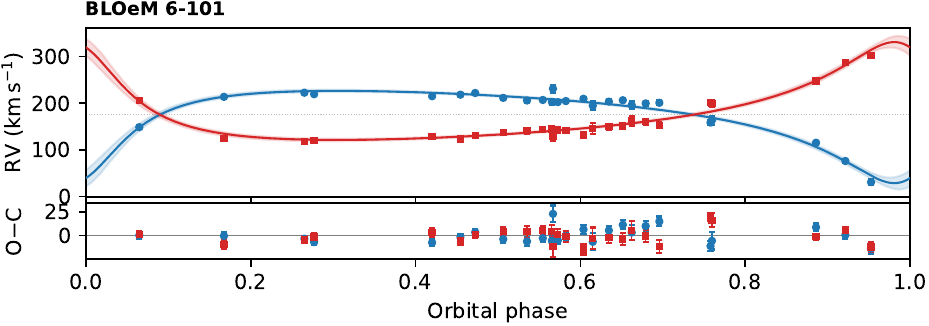}
 \caption{Phase-folded radial velocity solution for BLOeM~6-101, non-eclipsing, $P = 61.86$\,d, $e = 0.542$, $q = 0.942$, $s = 6.4$\kms. Symbols and shading as in Fig.~\ref{fig:example_orbit}.}
 \label{fig:orbit_6_101}
\end{figure}

\begin{figure}[p]
 \centering
 \includegraphics[width=\textwidth]{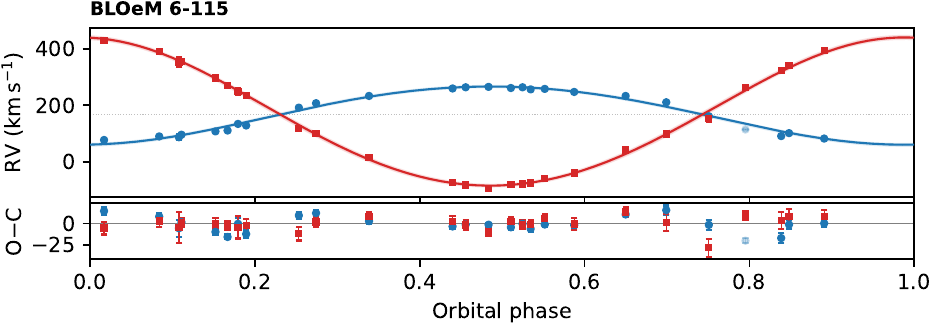}
 \caption{Phase-folded radial velocity solution for BLOeM~6-115, NC, $P = 2.7344$\,d, $e = 0.039$, $q = 0.393$, $s = 6.9$\kms. Symbols and shading as in Fig.~\ref{fig:example_orbit}.}
 \label{fig:orbit_6_115}
\end{figure}

\clearpage

\begin{figure}[p]
 \centering
 \includegraphics[width=\textwidth]{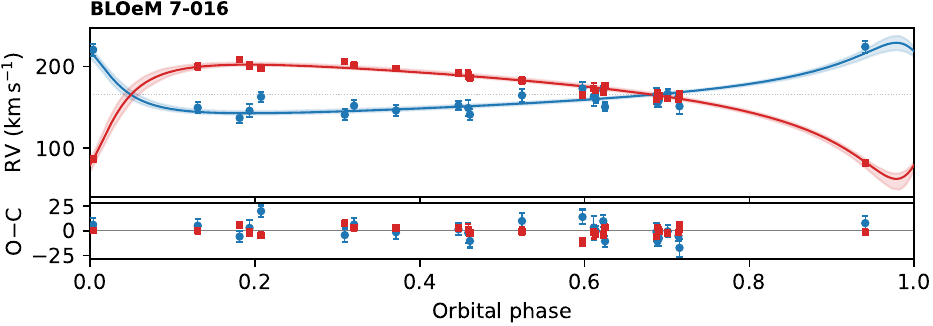}
 \caption{Phase-folded radial velocity solution for BLOeM~7-016, non-eclipsing, $P = 78.78$\,d, $e = 0.628$, $q = 0.600$, $s = 3.9$\kms. Symbols and shading as in Fig.~\ref{fig:example_orbit}.}
 \label{fig:orbit_7_016}
\end{figure}

\begin{figure}[p]
 \centering
 \includegraphics[width=\textwidth]{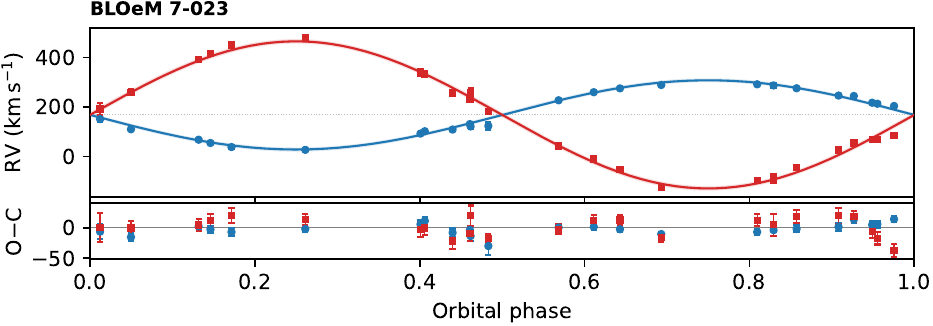}
 \caption{Phase-folded radial velocity solution for BLOeM~7-023, NC, $P = 1.3801$\,d, $e \leq 0.046$, $q = 0.470$, $s = 8.6$\kms. Symbols and shading as in Fig.~\ref{fig:example_orbit}.}
 \label{fig:orbit_7_023}
\end{figure}

\begin{figure}[p]
 \centering
 \includegraphics[width=\textwidth]{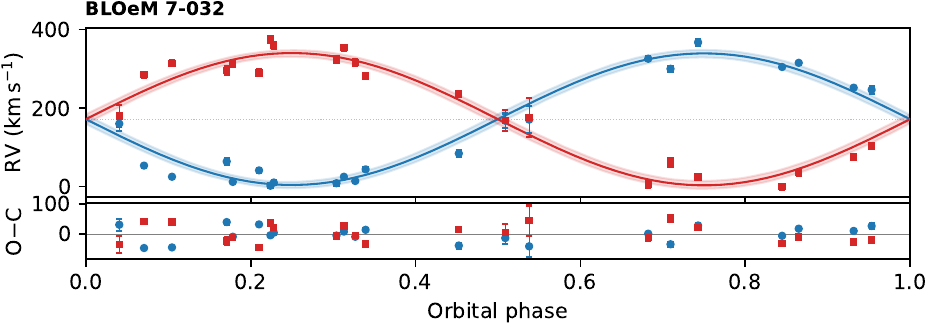}
 \caption{Phase-folded radial velocity solution for BLOeM~7-032, NC, SB3?, $P = 0.9449$\,d, $e \leq 0.151$, $q = 0.995$, $s = 27.1$\kms. Symbols and shading as in Fig.~\ref{fig:example_orbit}.}
 \label{fig:orbit_7_032}
\end{figure}

\clearpage

\begin{figure}[p]
 \centering
 \includegraphics[width=\textwidth]{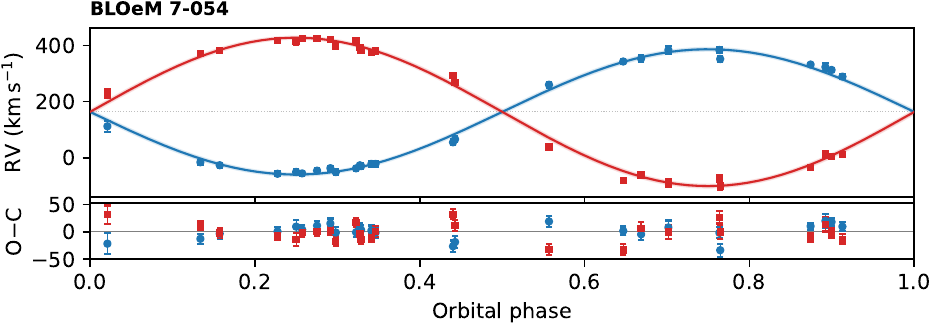}
 \caption{Phase-folded radial velocity solution for BLOeM~7-054, NC, SB3, $P = 1.0988$\,d, $e \leq 0.036$, $q = 0.845$, $s = 11.2$\kms. Symbols and shading as in Fig.~\ref{fig:example_orbit}.}
 \label{fig:orbit_7_054}
\end{figure}

\begin{figure}[p]
 \centering
 \includegraphics[width=\textwidth]{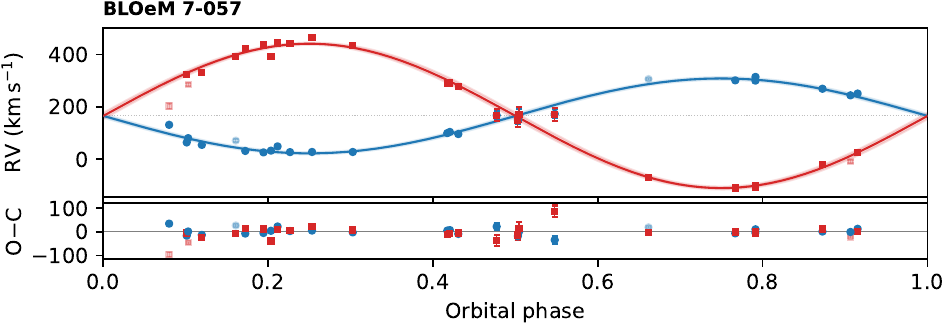}
 \caption{Phase-folded radial velocity solution for BLOeM~7-057, NC, $P = 1.1230$\,d, $e \leq 0.052$, $q = 0.519$, $s = 11.9$\kms. Symbols and shading as in Fig.~\ref{fig:example_orbit}.}
 \label{fig:orbit_7_057}
\end{figure}

\begin{figure}[p]
 \centering
 \includegraphics[width=\textwidth]{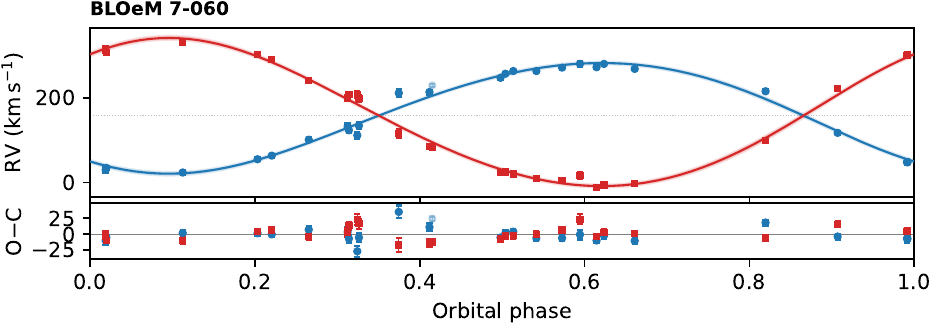}
 \caption{Phase-folded radial velocity solution for BLOeM~7-060, NC, $P = 2.7221$\,d, $e = 0.063$, $q = 0.747$, $s = 8.3$\kms. Symbols and shading as in Fig.~\ref{fig:example_orbit}.}
 \label{fig:orbit_7_060}
\end{figure}

\clearpage

\begin{figure}[p]
 \centering
 \includegraphics[width=\textwidth]{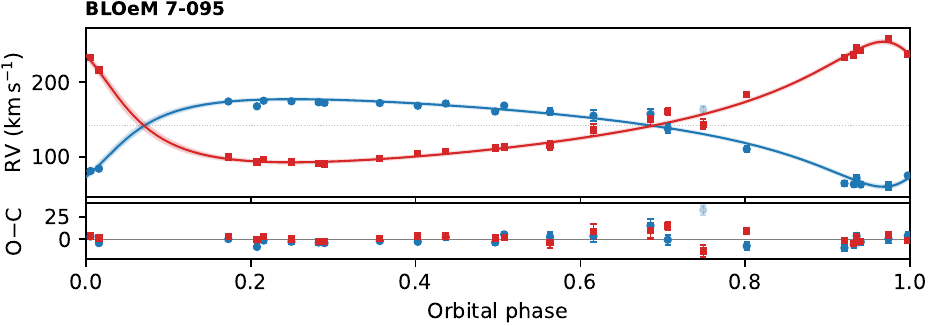}
 \caption{Phase-folded radial velocity solution for BLOeM~7-095, non-eclipsing, $P = 25.63$\,d, $e = 0.508$, $q = 0.726$, $s = 3.4$\kms. Symbols and shading as in Fig.~\ref{fig:example_orbit}.}
 \label{fig:orbit_7_095}
\end{figure}

\begin{figure}[p]
 \centering
 \includegraphics[width=\textwidth]{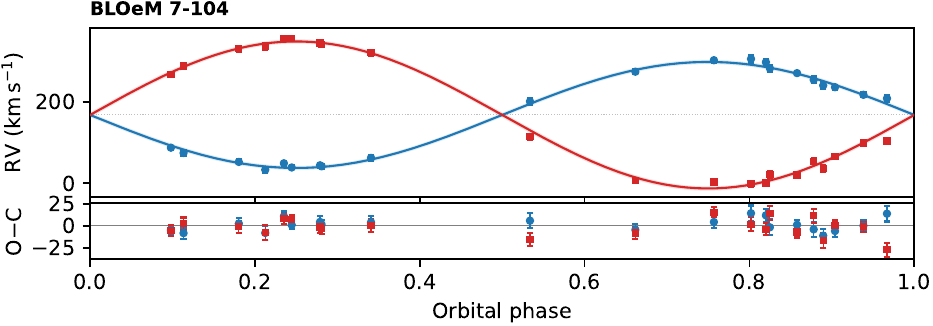}
 \caption{Phase-folded radial velocity solution for BLOeM~7-104, ELL, $P = 1.0605$\,d, $e \leq 0.018$, $q = 0.721$, $s = 5.2$\kms. Symbols and shading as in Fig.~\ref{fig:example_orbit}.}
 \label{fig:orbit_7_104}
\end{figure}

\begin{figure}[p]
 \centering
 \includegraphics[width=\textwidth]{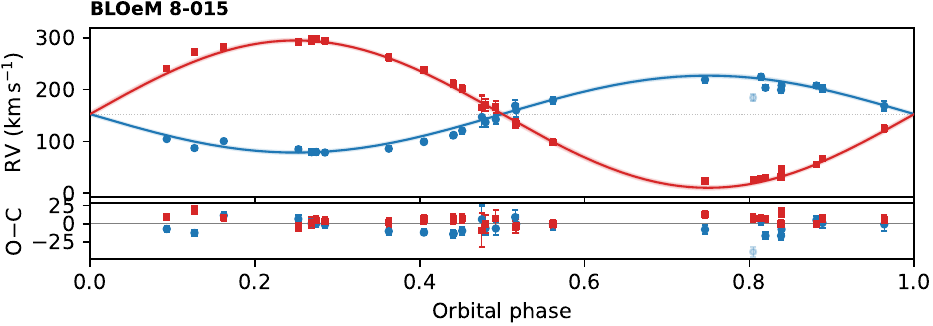}
 \caption{Phase-folded radial velocity solution for BLOeM~8-015, non-eclipsing, SB3, $P = 1.7483$\,d, $e \leq 0.068$, $q = 0.522$, $s = 7.5$\kms. Symbols and shading as in Fig.~\ref{fig:example_orbit}.}
 \label{fig:orbit_8_015}
\end{figure}

\clearpage

\begin{figure}[p]
 \centering
 \includegraphics[width=\textwidth]{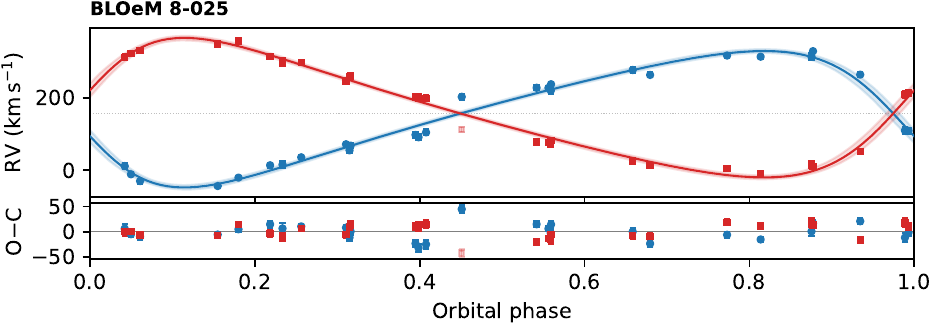}
 \caption{Phase-folded radial velocity solution for BLOeM~8-025, NC, $P = 4.2760$\,d, $e = 0.335$, $q = 0.978$, $s = 12.3$\kms. Symbols and shading as in Fig.~\ref{fig:example_orbit}.}
 \label{fig:orbit_8_025}
\end{figure}

\begin{figure}[p]
 \centering
 \includegraphics[width=\textwidth]{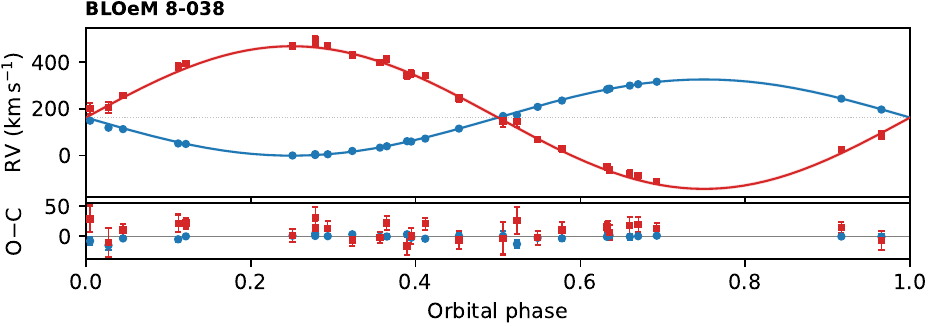}
 \caption{Phase-folded radial velocity solution for BLOeM~8-038, NC, $P = 1.2064$\,d, $e \leq 0.030$, $q = 0.534$, $s = 0.9$\kms. Symbols and shading as in Fig.~\ref{fig:example_orbit}.}
 \label{fig:orbit_8_038}
\end{figure}

\begin{figure}[p]
 \centering
 \includegraphics[width=\textwidth]{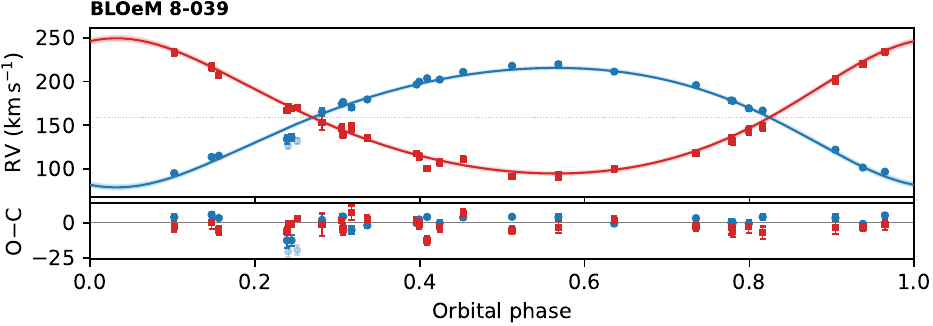}
 \caption{Phase-folded radial velocity solution for BLOeM~8-039, non-eclipsing, $P = 5.8305$\,d, $e = 0.178$, $q = 0.884$, $s = 3.7$\kms. Symbols and shading as in Fig.~\ref{fig:example_orbit}.}
 \label{fig:orbit_8_039}
\end{figure}

\clearpage

\begin{figure}[p]
 \centering
 \includegraphics[width=\textwidth]{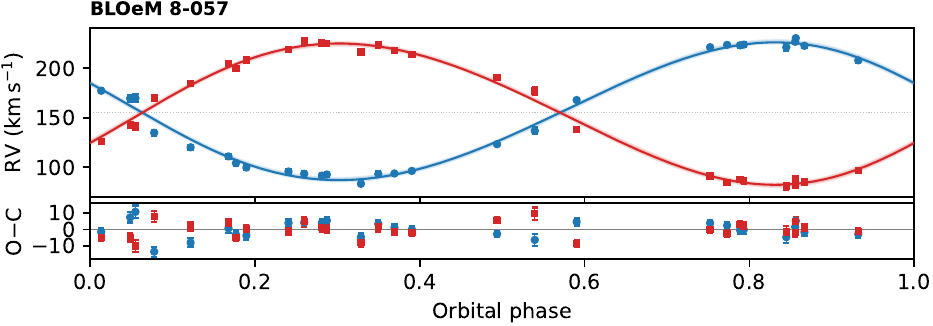}
 \caption{Phase-folded radial velocity solution for BLOeM~8-057, non-eclipsing, $P = 25.82$\,d, $e = 0.051$, $q = 0.975$, $s = 4.0$\kms, tertiary detected. Symbols and shading as in Fig.~\ref{fig:example_orbit}.}
 \label{fig:orbit_8_057}
\end{figure}

\begin{figure}[p]
 \centering
 \includegraphics[width=\textwidth]{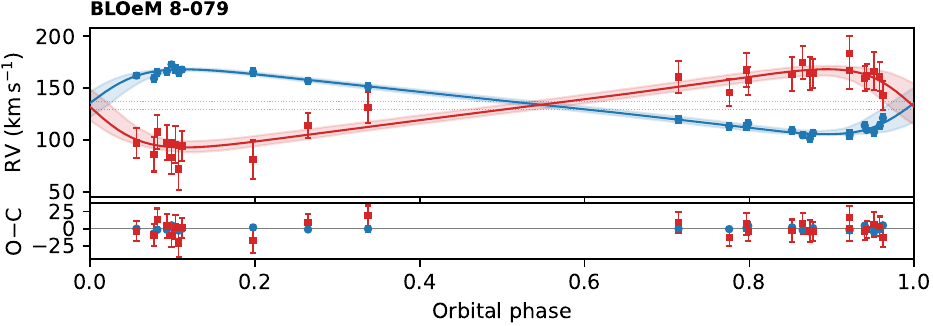}
 \caption{Phase-folded radial velocity solution for BLOeM~8-079, non-eclipsing, $P = 271.5$\,d, $e = 0.456$, $q = 0.829$, $s = 1.4$\kms. Symbols and shading as in Fig.~\ref{fig:example_orbit}.}
 \label{fig:orbit_8_079}
\end{figure}

\begin{figure}[p]
 \centering
 \includegraphics[width=\textwidth]{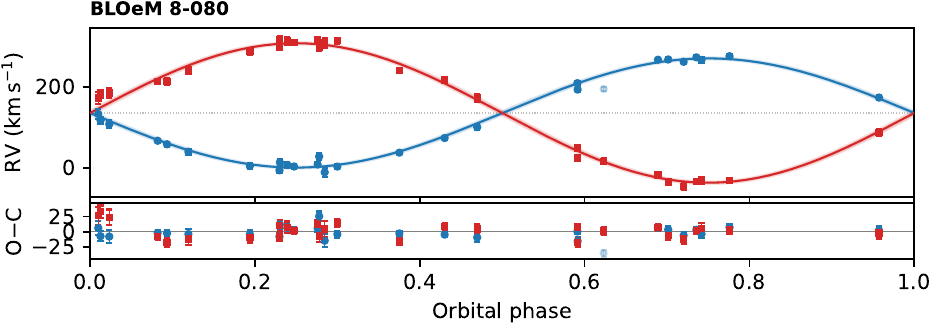}
 \caption{Phase-folded radial velocity solution for BLOeM~8-080, NC, $P = 6.8141$\,d, $e \leq 0.015$, $q = 0.783$, $s = 6.8$\kms. Symbols and shading as in Fig.~\ref{fig:example_orbit}.}
 \label{fig:orbit_8_080}
\end{figure}

\clearpage

\begin{figure}[p]
 \centering
 \includegraphics[width=\textwidth]{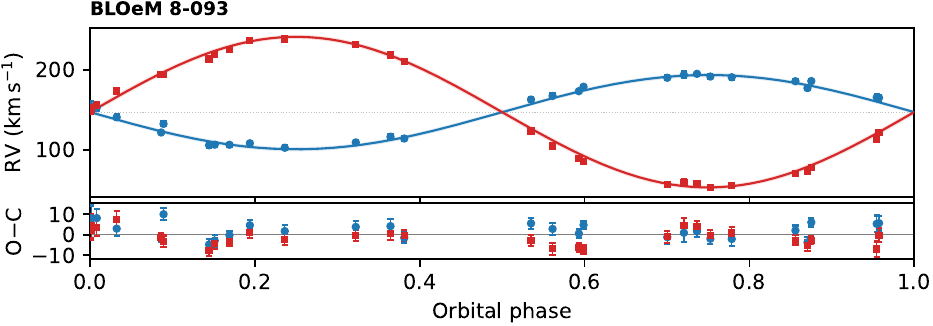}
 \caption{Phase-folded radial velocity solution for BLOeM~8-093, non-eclipsing, $P = 2.6890$\,d, $e \leq 0.041$, $q = 0.493$, $s = 3.3$\kms. Symbols and shading as in Fig.~\ref{fig:example_orbit}.}
 \label{fig:orbit_8_093}
\end{figure}

\begin{figure}[p]
 \centering
 \includegraphics[width=\textwidth]{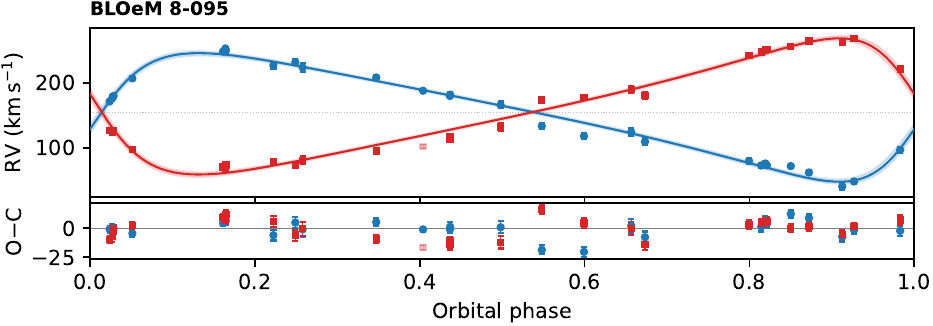}
 \caption{Phase-folded radial velocity solution for BLOeM~8-095, non-eclipsing, $P = 9.4469$\,d, $e = 0.458$, $q = 0.944$, $s = 7.4$\kms. Symbols and shading as in Fig.~\ref{fig:example_orbit}.}
 \label{fig:orbit_8_095}
\end{figure}

\begin{figure}[p]
 \centering
 \includegraphics[width=\textwidth]{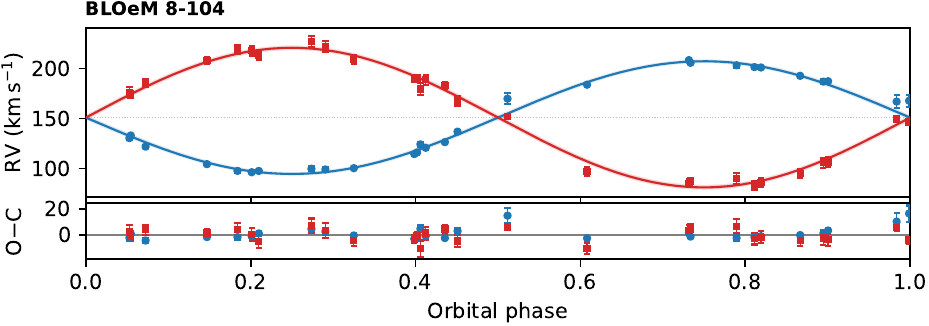}
 \caption{Phase-folded radial velocity solution for BLOeM~8-104, non-eclipsing, $P = 3.2044$\,d, $e \leq 0.027$, $q = 0.807$, $s = 2.2$\kms. Symbols and shading as in Fig.~\ref{fig:example_orbit}.}
 \label{fig:orbit_8_104}
\end{figure}

\clearpage

\begin{figure}[p]
 \centering
 \includegraphics[width=\textwidth]{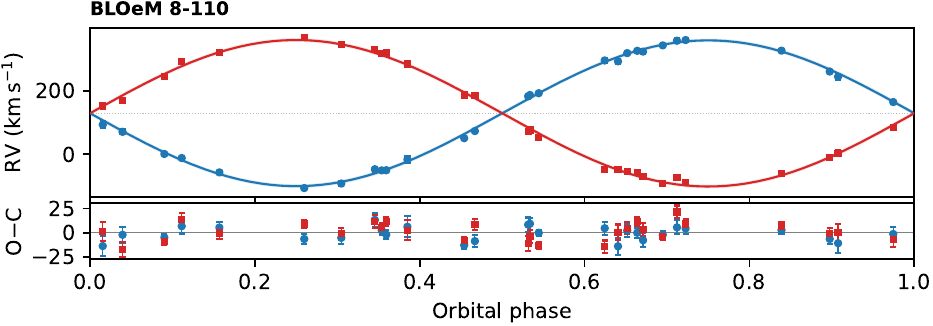}
 \caption{Phase-folded radial velocity solution for BLOeM~8-110, NC, $P = 1.6494$\,d, $e \leq 0.028$, $q = 0.995$, $s = 6.4$\kms. Symbols and shading as in Fig.~\ref{fig:example_orbit}.}
 \label{fig:orbit_8_110}
\end{figure}

\twocolumn

\section{OGLE-IV photometric versus spectroscopic periods}
\label{append:eb_comparison}
\suppressfloats[t]

This appendix presents the cross-match between the spectroscopic orbital periods derived in this work and the photometric periods from the OGLE-IV catalogue of eclipsing and ellipsoidal binary systems \citep{Glowacki2024}.

Excluding the two outliers BLOeM~5-002 and 8-025 (discussed in Sect.~\ref{subsec:eclipsing}), the period agreement is excellent across both classes. For the 14 ellipsoidal variables, all systems match to within $3.7 \times 10^{-5}$ in relative deviation, with a median of $1.3 \times 10^{-5}$. For the 27 remaining eclipsing systems (subtype NC), 26/27 match to within $5 \times 10^{-4}$ (median $2.8 \times 10^{-5}$). The largest deviation is $1.0 \times 10^{-3}$ for BLOeM~6-061. The combined 41-system median relative deviation is $|P_{\rm spec} - P_{\rm phot}|/P_{\rm spec} = 1.5 \times 10^{-5}$.

\begin{figure}[!hb]
 \centering
 \includegraphics[width=\columnwidth]{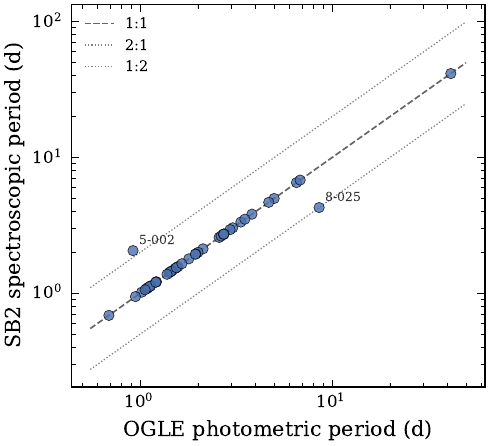}
 \caption{Comparison of spectroscopic orbital periods from this work with photometric periods from the OGLE-IV eclipsing and ellipsoidal binary catalogue \citep{Glowacki2024} for the 43 cross-matched systems. The dashed line indicates the 1:1 relation, and dotted lines show the 2:1 and 1:2 harmonics. Systems deviating by more than 10\% are labelled. Cross-matching was performed by positional coincidence within $2''$ using coordinates from the OGLE-IV catalogue. Period uncertainties are smaller than the markers for all systems ($P_{\rm spec}$ from the MCMC posterior, typically ${\sim}\,10^{-5}$ relative with a maximum of ${\sim}\,2.5\times 10^{-4}$ for BLOeM~4-056; $P_{\rm phot}$ from the 7-decimal-precision OGLE-IV catalogue, which does not publish per-system $\sigma_P$).}
 \label{fig:eb_comparison}
\end{figure}

\end{document}